\documentclass[12pt]{article}
\usepackage{amsmath,amssymb,amsthm}
\usepackage{geometry}
\usepackage{amsmath,amssymb,amsthm}

\usepackage{physics}
\usepackage{xcolor}

\newcommand{\localFillerDensity}{{(Kg)\ll {\rm loc}}}
\newcommand{\asymptoticErrorConstant}{{C\ll {\rm asymp}}}
\usepackage{slashed}
\def\emm#1{\textbf{\color{purple}#1}}
\definecolor{Blue}{rgb}{0,0,1}
\definecolor{Green}{rgb}{0,1,0}
\definecolor{Red}{rgb}{1,0,0}
\definecolor{Black}{rgb}{0,0,0}
 \definecolor{FrenchRose}{rgb}{0.96875, 0.292969, 0.5625}
\definecolor{Sorbus}{rgb}{0.996094, 0.429688, 0.0273438}

\newcommand{\bbd}[1]{{\color{Blue}$#1$}}

\usepackage{mdframed}
\def\ebds{}
\newcommand{\bbb}{\BegBlEq
\begin{aligned}\color{Blue}}
\newcommand{\eee}{\end{aligned}\StopBlEq
}

\def\ll{_}
\def\uu{^}
\def\hh{{1\over 2}}
\newcommand{\ii}{\mathrm{i}}
\renewcommand{\dd}{\mathrm{d}}

\newcommand{\heading}[1]{\needspace{6\baselineskip}\begin{center} {\normalfont\itshape\color{blue}#1} \end{center}}
\newmdenv[
  backgroundcolor=blue!5,
  linecolor=blue!50,
  linewidth=2pt,
  innertopmargin=10pt,
  innerbottommargin=10pt,
  innerrightmargin=10pt,
  innerleftmargin=10pt
]{finalanswerbox}

\newcommand{\BegBlEq}{\begin{equation}\color{Blue}} %
\newcommand{\StopBlEq}{\end{equation}} %
\def\BeginBlueDisplayUnnumbered{\begin{equation*}\color{Blue}}
\def\EndBlueDisplayUnnumbered{\end{equation*}}

\def\emm#1{\textbf{\color{purple}#1}}
\renewcommand{\bbb}{\BegBlEq\begin{aligned}}
\def\BeginBlueDisplayUnnumbered{\begin{equation*}}

\usepackage{mathtools}
\usepackage{tikz}
\usetikzlibrary{positioning,calc}
\usepackage[hidelinks]{hyperref}
\hypersetup{pdftitle={Existential Modular Bootstrap},pdfauthor={Simeon Hellerman and Sage Xu}}
\newcommand{\AlienEquation}[2]{\hyperlink{cite.#2}{#1}}
\newcommand{\AlienSection}[2]{\hyperlink{cite.#2}{#1}}

\usepackage{microtype}
\numberwithin{equation}{section}
\newcommand{\central}{c}
\newcommand{\ashift}{a}
\newcommand{\dimn}{\Delta}
\newcommand{\lightdim}{\dimn\ll *}
\newcommand{\leftwt}{{h\ll {\textsc{L}}}}
\newcommand{\rightwt}{{h\ll {\textsc{R}}}}
\newcommand{\shiftedEnergyGlyph}{E}
\newcommand{\energy}{{\widehat \shiftedEnergyGlyph}}
\newcommand{\cylinderenergy}{E}
\newcommand{\spin}{J}

\newcommand{\integers}{\mathbb Z}
\newcommand{\reals}{\mathbb R}
\newcommand{\charh}{\chi}
\newcommand{\modtau}{\tau}
\newcommand{\qnome}{q}
\newcommand{\etaf}{\eta}
\newcommand{\redF}{F}
\newcommand{\partZ}{Z}
\newcommand{\retau}{x}
\newcommand{\imtau}{y}

\newcommand{\seed}{\sigma}

\newcommand{\threshold}{t}

\newcommand{\vacdens}{{\rho\ll {\rm vac}}}
\newcommand{\vacfactor}{{F\ll {\rm vac}}}
\newcommand{\argx}{z}
\newcommand{\thresholdcoord}{u}
\newcommand{\pop}{p}
\newcommand{\reldens}{\rho}

\newcommand{\bandresponse}{r}

\newcommand{\interval}{I}
\newcommand{\intervalindex}{n}

\newcommand{\width}{\ell}
\newcommand{\bary}{b}
\newcommand{\spectralModification}{\nu}

\newcommand{\kloosum}{S}
\newcommand{\denom}{m}

\newcommand{\radialfun}{{u\ll {\rm rad}}}

\newcommand{\responseenv}{W}
\newcommand{\fixedDiscreteSpectrum}{\mu}
\newcommand{\refpop}{\pop\ll 0}

\newcommand{\abundanceparam}{\epsilon\ll {\reservoirfactor}}
\newcommand{\discretize}{\mathcal A}
\newcommand{\restoration}{\mathcal R}
\newcommand{\perturb}{f}
\newcommand{\lowerdens}{L}
\newcommand{\invtemp}{\beta}

\newcommand{\lightb}{{\growthsymbol\ll {\textsc{min}}}}
\newcommand{\BigGrowth}{{\growthsymbol\ll {\textsc{max}}}}
\newcommand{\growthvar}{\mathcal L}

\newcommand{\bosonradius}{R}

\newcommand{\stringalpha}{\alpha'}
\newcommand{\bosonleftmomentum}{p\ll L}
\newcommand{\bosonrightmomentum}{p\ll R}
\newcommand{\radparam}{\varrho}
\newcommand{\thetafun}{\Theta}
\newcommand{\latticeone}{m}
\newcommand{\latticetwo}{n}
\newcommand{\radiusweight}{w}

\newcommand{\radiusmin}{r\ll 0}

\newcommand{\reservoirfactor}{K}
\newcommand{\initialreservoir}{\reservoirfactor\ll 0}\newcommand{\homdensity}{g}\newcommand{\mintwist}{\threshold\ll {\min}}\newcommand{\presdeg}{{N\ll {\rm pres}}}
\newcommand{\basepop}{{\mu\ll {\rm seed}}}
\newcommand{\growthrate}{\kappa}

\newcommand{\refpopIndexed}[1]{\pop\ll {0,#1}}

\newcommand{\gapfraction}{\kappa}
\newcommand{\shiftgap}{\delta}

\newcommand{\presindex}{i}

\newcommand{\bulkMass}{M}\newcommand{\adsRadius}{\ell}

\newcommand{\poprank}{N}

\newcommand{\outputcoord}{v}

\newcommand{\rankdummy}{{\zeta}}
\newcommand{\rowindex}{j}
\newcommand{\responseconstant}{C}

\newcommand{\fixedpop}{\pop\ll *}
\newcommand{\seedordinary}{s}

\newcommand{\modtrans}{\gamma}

\newcommand{\subtractedkernel}{{\mathcal K\ll {\rm sub}}}
\newcommand{\subtractedcompletion}{\mathcal P}

\newcommand{\compdens}{{s\ll {\rm sub}}}

\newcommand{\poincareintegrand}{{H\ll {\rm Poinc}}}
\newcommand{\fourierintegrand}{\widehat H}
\newcommand{\cosbracket}{{P\ll {\rm sub}}}
\newcommand{\censoredbound}{{C\ll {\rm chiral}}}

\newcommand{\cosetheight}{y\ll \gamma}
\newcommand{\cosetreal}{x\ll \gamma}
\newcommand{\cosetcoord}{{x\ll {\rm unf}}}
\newcommand{\gausscoordA}{X}
\newcommand{\gausscoordB}{Y}
\usepackage{placeins}
\usepackage{fancyhdr}
\usepackage{needspace}
\theoremstyle{definition}
\newcommand{\principalresult}{\hyperlink{emb-principal-result}{principal result}}
\newtheorem{proposition}{Proposition}[section]

\newcommand{\upperdens}{U}

\newcommand{\normalizedMap}{\Phi}

\newcommand{\abundanceError}{\epsilon}
\newcommand{\responseKernel}{{\mathcal K\ll {\rm resp}}}
\newcommand{\physicalmult}{n}
\newcommand{\leftmin}{\leftwt\ll {\min}}
\newcommand{\rightmin}{\rightwt\ll {\min}}
\newcommand{\auxdim}{\dimn\ll {\rm aux}}

\newcommand{\smallChiralWeight}{{h\ll {\rm small}}}
\newcommand{\oppositePrimarySpin}{{J\ll {\rm pair}}}

\newcommand{\minimumNormalization}{\reservoirfactor\ll {\min}}

\newcommand{\channelOffset}{{a\ll {\rm ray}}}

\newcommand{\residueClass}{{k\ll {\rm res}}}
\newcommand{\modGroup}{\Gamma}

\newcommand{\largeCoord}{{X\ll {\rm out}}}
\newcommand{\growthsymbol}{b}
\newcommand{\leftGrowth}{\growthsymbol\ll L}
\newcommand{\rightGrowth}{\growthsymbol\ll R}

\newcommand{\vacGrowthRate}{{\lambda\ll {\rm vac}}}
\newcommand{\lightPrimaryGrowthRate}{\lambda}
\newcommand{\stripWidth}{\delta}
\newcommand{\seedBound}{{C\ll {\rm seed}}}
\newcommand{\physicalImage}{{P\ll {\rm seed}}}

\newcommand{\outsideCut}{\energy\ll 0}
\newcommand{\outsidePrefactor}{A}

\newcommand{\continuityTest}{{f\ll {\rm test}}}

\newcommand{\latticeGaussianRate}{b}
\newcommand{\scalarThresholdLog}{{x\ll {\rm log}}}

\newcommand{\boundConstant}{C}

\newcommand{\reciprocalRoot}{{C\ll {\rm rec}}}

\newcommand{\outrow}{i}
\newcommand{\diracDelta}{\delta}

\newcommand{\cosineBracketIndexed}{\cosbracket\ll \denom}

\newcommand{\orthogonalRank}{N}

\newcommand{\integerLimitIndex}{k}

\newcommand{\totient}{\varphi}
\newcommand{\spectralGap}{\dimn\ll {\rm gap}}
\newcommand{\twistGap}{\threshold\ll {\rm gap}}

\newcommand{\populationIntegrationCoord}{{\zeta\prime}}

\colorlet{DefinitionMauve}{Blue}
\newcommand{\DefLink}[2]{{\hyperref[#1]{\textcolor{DefinitionMauve}{#2}}}}
\newcommand{\DefAnchorLink}[2]{{\hyperlink{#1}{\textcolor{DefinitionMauve}{#2}}}}

\newcommand{\inverseIntegratedDensity}{{u\ll {\rm inv}}}
\newcommand{\HilbertInner}[2]{\langle #1\mid #2\rangle\ll {\weightedHilbert}}
\newcommand{\weightedHilbert}{\mathcal H}
\newcommand{\hilbertTemperature}{\beta\ll 0}
\newcommand{\primaryTrace}{Z}

\newcommand{\remainingSlop}{s\ll p}
\newcommand{\totalCompensation}{r}
\newcommand{\evaluateAt}[2]{#1\big|\ll {#2}}

\newcommand{\allowedRegion}{\mathcal X}
\newcommand{\radialFrequency}{k\ll r}
\newcommand{\inputFrequency}{k\ll u}
\newcommand{\consistencyFunctional}{\mathcal L}
\newcommand{\consistencyBound}{{C\ll {\rm cons}}}
\newcommand{\consistencyTemperature}{\beta}

\providecommand{\NavAshift}[1]{\DefLink{eq:conventions}{#1}}

\providecommand{\NavSpin}[1]{\DefLink{eq:conventions}{#1}}

\providecommand{\NavReduced}[1]{\DefLink{eq:reduced}{#1}}

\providecommand{\NavTrial}[1]{\DefAnchorLink{nav:trial}{#1}}
\providecommand{\NavRef}[1]{\DefLink{eq:e02:referenceinvariant}{#1}}
\providecommand{\NavFixedSpectrum}[1]{\DefLink{eq:e02:decomposition}{#1}}
\providecommand{\NavDiscreteSpectrum}[1]{\DefAnchorLink{nav:trial}{#1}}
\providecommand{\NavChange}[1]{\DefLink{eq:completedchange}{#1}}

\providecommand{\NavBound}[1]{\DefLink{eq:generalsecondderivative}{#1}}
\providecommand{\NavSecondDerivative}[1]{\DefLink{eq:generalsecondderivative}{#1}}
\providecommand{\NavKernel}[1]{\DefAnchorLink{nav:ordinary-kernel}{#1}}
\providecommand{\NavIntervalComp}[1]{\DefLink{eq:e03:absoluteresponse}{#1}}
\providecommand{\NavLower}[1]{\DefLink{eq:generalband}{#1}}
\providecommand{\NavUpper}[1]{\DefAnchorLink{nav:upper}{#1}}

\providecommand{\NavAbundance}[1]{\DefLink{eq:generalbudget}{#1}}
\providecommand{\NavBudget}[1]{\DefAnchorLink{nav:root}{#1}}
\providecommand{\NavInterval}[1]{\DefLink{eq:interval}{#1}}
\providecommand{\NavMean}[1]{\DefLink{eq:interval}{#1}}
\providecommand{\NavWidth}[1]{\DefLink{eq:interval}{#1}}
\providecommand{\NavIntegrated}[1]{\DefLink{eq:populationrank}{#1}}

\providecommand{\NavPositiveAddition}[1]{\DefAnchorLink{nav:normalization}{#1}}

\providecommand{\NavInverse}[1]{\DefAnchorLink{nav:inverse}{#1}}
\providecommand{\NavDeviation}[1]{\DefLink{eq:e04:band}{#1}}
\providecommand{\NavDomain}[1]{\DefLink{eq:e04:space}{#1}}
\providecommand{\NavHilbert}[1]{\DefLink{eq:lc14-inner-product}{#1}}
\providecommand{\NavBetaZero}[1]{\DefLink{eq:lc14-inner-product}{#1}}
\providecommand{\NavMap}[1]{\DefLink{eq:e04:map}{#1}}
\providecommand{\NavTrace}[1]{\DefLink{eq:sb:primarytrace}{#1}}

\providecommand{\NavKloosterman}[1]{\DefAnchorLink{nav:kloosterman}{#1}}
\providecommand{\NavSpinBound}[1]{\DefLink{eq:envelope}{#1}}

\providecommand{\NavSlop}[1]{\DefLink{eq:sb:mixed}{#1}}
\providecommand{\NavTotalComp}[1]{\DefAnchorLink{nav:total-comp}{#1}}

\providecommand{\NavGridRank}[1]{\DefLink{eq:sb:rank}{#1}}

\providecommand{\NavCert}[1]{\DefLink{eq:sb:cert}{#1}}

\renewcommand{\DefLink}[2]{#2}
\renewcommand{\DefAnchorLink}[2]{#2}
\renewcommand{\NavAbundance}[1]{{\hyperref[eq:generalbudget]{\textcolor{DefinitionMauve}{#1}}}}%
\renewcommand{\NavAshift}[1]{{\hyperlink{enav:conventions}{\textcolor{DefinitionMauve}{#1}}}}%
\renewcommand{\NavDiscreteSpectrum}[1]{{\hyperlink{enav:discrete-spectrum}{\textcolor{DefinitionMauve}{#1}}}}%
\renewcommand{\NavBetaZero}[1]{{\hyperref[eq:lc14-inner-product]{\textcolor{DefinitionMauve}{#1}}}}%
\renewcommand{\NavBound}[1]{{\hyperlink{enav:secondderivative}{\textcolor{DefinitionMauve}{#1}}}}%
\renewcommand{\NavBudget}[1]{{\hyperref[eq:generalbudget]{\textcolor{DefinitionMauve}{#1}}}}%
\renewcommand{\NavInterval}[1]{{\hyperref[eq:interval]{\textcolor{DefinitionMauve}{#1}}}}%
\renewcommand{\NavIntervalComp}[1]{{\hyperlink{enav:kernel}{\textcolor{DefinitionMauve}{#1}}}}%
\renewcommand{\NavCert}[1]{{\hyperref[eq:sb:cert]{\textcolor{DefinitionMauve}{#1}}}}%
\renewcommand{\NavChange}[1]{{\hyperref[eq:interval]{\textcolor{DefinitionMauve}{#1}}}}%
\providecommand{\NavComparison}[1]{{\hyperref[eq:scalebounds]{\textcolor{DefinitionMauve}{#1}}}}%
\renewcommand{\NavSecondDerivative}[1]{{\hyperlink{enav:secondderivative}{\textcolor{DefinitionMauve}{#1}}}}%
\renewcommand{\NavDeviation}[1]{{\hyperlink{enav:normalized}{\textcolor{DefinitionMauve}{#1}}}}%
\providecommand{\NavJacobian}[1]{{\hyperlink{enav:variance}{\textcolor{DefinitionMauve}{#1}}}}%
\renewcommand{\NavDomain}[1]{{\hyperref[eq:e04:space]{\textcolor{DefinitionMauve}{#1}}}}%
\providecommand{\NavExterior}[1]{{\hyperref[eq:e08margin]{\textcolor{DefinitionMauve}{#1}}}}%
\renewcommand{\NavFixedSpectrum}[1]{{\hyperlink{enav:reference}{\textcolor{DefinitionMauve}{#1}}}}%
\renewcommand{\NavGridRank}[1]{{\hyperref[eq:sb:uniformslop]{\textcolor{DefinitionMauve}{#1}}}}%
\renewcommand{\NavHilbert}[1]{{\hyperref[eq:lc14-inner-product]{\textcolor{DefinitionMauve}{#1}}}}%
\renewcommand{\NavIntegrated}[1]{{\hyperlink{enav:interval}{\textcolor{DefinitionMauve}{#1}}}}%
\renewcommand{\NavInverse}[1]{{\hyperlink{enav:interval}{\textcolor{DefinitionMauve}{#1}}}}%
\renewcommand{\NavKernel}[1]{{\hyperlink{enav:kernel}{\textcolor{DefinitionMauve}{#1}}}}%
\renewcommand{\NavKloosterman}[1]{{\hyperlink{enav:kloosterman}{\textcolor{DefinitionMauve}{#1}}}}%
\providecommand{\NavLipschitz}[1]{{\hyperref[eq:sb:lipschitz]{\textcolor{DefinitionMauve}{#1}}}}%
\renewcommand{\NavLower}[1]{{\hyperlink{enav:range}{\textcolor{DefinitionMauve}{#1}}}}%
\renewcommand{\NavMap}[1]{{\hyperlink{enav:normalized}{\textcolor{DefinitionMauve}{#1}}}}%
\renewcommand{\NavMean}[1]{{\hyperref[eq:interval]{\textcolor{DefinitionMauve}{#1}}}}%
\providecommand{\NavNormKernel}[1]{{\hyperref[eq:sb:normkernel]{\textcolor{DefinitionMauve}{#1}}}}%
\providecommand{\NavPhase}[1]{{\hyperref[eq:ext:phase]{\textcolor{DefinitionMauve}{#1}}}}%
\renewcommand{\NavPositiveAddition}[1]{{\hyperlink{enav:addition}{\textcolor{DefinitionMauve}{#1}}}}%
\renewcommand{\NavReduced}[1]{{\hyperref[eq:reducedspectral]{\textcolor{DefinitionMauve}{#1}}}}%
\renewcommand{\NavRef}[1]{{\hyperlink{enav:reference}{\textcolor{DefinitionMauve}{#1}}}}%
\providecommand{\NavScalarMinimum}[1]{{\hyperref[eq:warm:Kmin]{\textcolor{DefinitionMauve}{#1}}}}%
\providecommand{\NavScalarSeed}[1]{{\hyperref[eq:warm:seed]{\textcolor{DefinitionMauve}{#1}}}}%
\providecommand{\NavSeed}[1]{{\hyperref[eq:subtracteddensity]{\textcolor{DefinitionMauve}{#1}}}}%
\renewcommand{\NavSlop}[1]{{\hyperref[eq:sb:mixed]{\textcolor{DefinitionMauve}{#1}}}}%
\providecommand{\NavSlope}[1]{{\hyperref[eq:ext:slopes]{\textcolor{DefinitionMauve}{#1}}}}%
\renewcommand{\NavSpin}[1]{{\hyperlink{enav:conventions}{\textcolor{DefinitionMauve}{#1}}}}%
\renewcommand{\NavSpinBound}[1]{{\hyperref[eq:envelope]{\textcolor{DefinitionMauve}{#1}}}}%
\providecommand{\NavSpinSecondDerivative}[1]{{\hyperref[eq:uniformQ]{\textcolor{DefinitionMauve}{#1}}}}%
\providecommand{\NavSpinIntegral}[1]{{\hyperref[eq:e08sum]{\textcolor{DefinitionMauve}{#1}}}}%
\providecommand{\NavSpinKernel}[1]{{\hyperref[eq:envelope]{\textcolor{DefinitionMauve}{#1}}}}%
\providecommand{\NavSpinLower}[1]{{\hyperref[eq:budget]{\textcolor{DefinitionMauve}{#1}}}}%
\providecommand{\NavSpinNormalization}[1]{{\hyperlink{enav:spinfamily}{\textcolor{DefinitionMauve}{#1}}}}%
\renewcommand{\NavTotalComp}[1]{{\hyperlink{enav:compensation}{\textcolor{DefinitionMauve}{#1}}}}%
\renewcommand{\NavTrace}[1]{{\hyperlink{enav:trace}{\textcolor{DefinitionMauve}{#1}}}}%
\renewcommand{\NavTrial}[1]{{\hyperlink{enav:interval}{\textcolor{DefinitionMauve}{#1}}}}%
\renewcommand{\NavUpper}[1]{{\hyperlink{enav:range}{\textcolor{DefinitionMauve}{#1}}}}%
\providecommand{\NavVacuumImage}[1]{{\hyperref[eq:vacfirst]{\textcolor{DefinitionMauve}{#1}}}}%
\providecommand{\NavVariance}[1]{{\hyperlink{enav:variance}{\textcolor{DefinitionMauve}{#1}}}}%
\renewcommand{\NavWidth}[1]{{\hyperlink{enav:variance}{\textcolor{DefinitionMauve}{#1}}}}%

\renewcommand{\NavScalarSeed}[1]{\DefLink{eq:warm:seed}{#1}}

\renewcommand{\NavSpinNormalization}[1]{\DefLink{eq:generalreference}{#1}}

\def\lrm#1{\ll {\text{#1}}}

\newcommand{\generalSpectralDistribution}{\xi}
\newcommand{\densityPerturbation}{\delta\pop}
\newcommand{\intervalIndicator}{\mathbf1}
\newcommand{\intervalVarianceFor}[1]{V\ll {#1}}
\newcommand{\intervalVariance}{\intervalVarianceFor{\interval}}
\newcommand{\intervalReciprocalIntegral}{\intervalReciprocalIntegralFor{\interval}}
\newcommand{\spectralProbe}{G}
\newcommand{\thermalNorm}[2]{\|#1\|\ll {#2}}
\newcommand{\thresholdBox}{{\mathcal B\ll \central}}
\newcommand{\auxiliaryWingWeight}{\leftwt\ll *}
\newcommand{\optionalGapDimension}{\dimn\ll g}
\newcommand{\liouvilleBackgroundCharge}{Q}
\newcommand{\liouvilleMomentum}{\alpha}
\newcommand{\continuousFourierSpin}{{J\ll {\rm cont}}}
\newcommand{\fourierLaplaceTransform}{G}
\newcommand{\radiusBranchDistance}{{\delta\varrho}}
\newcommand{\fillerLowerA}{{C\ll {\rm filler}}}

\newcommand{\abundanceCutoff}{{\energy\ll {\rm cut}}}
\newcommand{\reciprocalTailTolerance}{\alpha}
\newcommand{\spectralProbeKernel}{\mathcal K}

\newcommand{\leftCentral}{\central\lrm{L}}
\newcommand{\rightCentral}{\central\lrm{R}}
\newcommand{\modularSL}{SL(2,Z)}
\newcommand{\intervalCollection}{A}
\newcommand{\intervalReciprocalIntegralFor}[1]{{\mathcal I\ll {#1}}}
\newcommand{\raySegmentLimit}{t}
\newcommand{\primedSpin}{\spin'}
\newcommand{\spinKronecker}{\delta}
\newcommand{\translationSubgroup}{\modGroup\ll \infty}
\newcommand{\projectiveModularGroup}{\mathrm{PSL}(2,\integers)}
\newcommand{\integratedRowDensity}{{M\ll {\rm signed}}}
\newcommand{\vacuumFactorArgument}{x}
\newcommand{\inputCosineProduct}{{P\ll {\cos}}}
\newcommand{\seedPrimaryIndex}{k}
\newcommand{\relativeMarginConstant}{{C\ll +}}
\newcommand{\bosonMomentumPair}{p\ll {L,R}}
\newcommand{\divisorCount}{{N\ll {\rm div}}}
\newcommand{\fillerRayCutoff}{T}
\newcommand{\normalizationLower}[1]{\lowerdens\ll {#1,\spin}}
\newcommand{\scalingTolerance}{\eta}
\newcommand{\optionalPrimaryCount}{{N\ll {\rm opt}}}
\newcommand{\optionalPatternBits}{\mathbf b}
\newcommand{\consistencyIndex}{\alpha}
\newcommand{\inverseIntegrationDummy}{\zeta\ll {\rm int}}
\newcommand{\boltzmannProbe}{{f\ll {\rm th}}}
\newcommand{\thermalDummy}{x}
\newcommand{\thermalIntervalSubset}{A}
\newcommand{\commonIntervalExtent}{{u\ll {\rm max}}}
\newcommand{\compactSequenceIndex}{k}
\newcommand{\fixedNormalizedPerturbation}{\perturb\ll *}
\newcommand{\remainingSlopFor}[1]{s\ll {#1}}
\newcommand{\lcResidueInverse}{{k\ll {\rm inv}}}
\newcommand{\lcExponentialArgument}{w}
\newcommand{\lcModularTailStart}{\denom \ll 0}
\newcommand{\lcFourierTemperatureBound}{\boundConstant \ll \imtau}
\newcommand{\lcVacSubRate}{{\lambda\ll {\rm vac,sub}}}
\newcommand{\lcHigherImageBound}{{C\ll {\rm higher}}}
\newcommand{\lcVacLowerFactor}{{C\ll {\rm vac}}}
\newcommand{\lcGrowthGap}{\gamma}

\definecolor{Purple}{rgb}{0.808594, 0.242188, 0.46875}
\newcommand{\purple}[1]{{\color{Purple} {#1}}}
\def\cc{\,}

\begin{document}
\begin{titlepage}
\begin{center}
{\LARGE\bfseries Existential Modular Bootstrap\par}
\vspace{6mm}
{\large Simeon Hellerman\bbd{\uu {1,2,3}\ebds} and Sage Xu\bbd{\uu {1,2,4}}
\par}
\vspace{5mm}
{\itshape \bbd{\uu 1\ebds}Kavli Institute for the Physics and Mathematics of the Universe\\
The University of Tokyo, Kashiwa Campus\\
5-ch\={o}me-1-5 Kashiwanoha, Kashiwa, Chiba 277-8583, Japan\par}
\vspace{4mm}
{\itshape \bbd{\uu 2\ebds}Department of Physics\\
The University of Tokyo\\
Bunkyo-ku, Tokyo 113-0033, Japan\par}
\bbd{\uu 3\ebds}\texttt{simeon.hellerman.1@gmail.com}\\
\bbd{\uu 4\ebds}\texttt{sage.xu.114514@gmail.com}\\
\end{center}
\vspace{2mm}
\begingroup
\renewenvironment{abstract}{\small\centerline{\bfseries\abstractname}\smallskip}{\par}
\begin{abstract}
We consider the two-dimensional modular bootstrap, asking how freely the low-lying primary spectrum can be prescribed subject to modular invariance alone, together with discreteness of the spectrum and unitarity of the Virasoro representation theory. Fix equal (for convenience rather than fundamental necessity) real central charges \bbd{\leftCentral=\rightCentral\equiv \central>1\ebds} and set the twist threshold \bbd{\ashift={{\central-1}\over{12}}\ebds}. We prove that any finite collection of nonvacuum Virasoro primaries in the low-weight box \bbd{0<\leftwt,\rightwt<{{\ashift}\over{2}}\ebds}, with integer spins and positive integer multiplicities, admits an exactly modular-invariant completion with a unique vacuum, a positive twist gap, and a discrete spectrum with positive integer multiplicities. Every unlisted primary weight in the box is absent; in particular, the box may be empty.

The key intermediate tool in our construction is the continuous part of a generalized spectral distribution, which we call spectral slop. Starting with a modular-invariant distribution, we discretize its continuous spectral density and restore modular invariance by Poincar\'e-series group averaging \cite{MW, KM}, at the cost of introducing compensating spectral slop outside the low-weight box. Our strategy is to vary the density to be discretized so that the residual slop cancels exactly.  The condition for cancellation is expressed by a fixed-point equation for a map from the space of slop distributions to itself.   The technical content of this paper is showing that a subregion of the space of slop distributions can be chosen such that the region and map satisfy the hypotheses of Schauder's fixed-point theorem \cite{SB-Schauder1930} from functional analysis; with the hypotheses satisfied, the map is guaranteed to have a fixed point.

To establish the conditions for the theorem, we endow the space of slop distributions with an auxiliary Hilbert space structure defined by a Boltzmann factor.  A sufficiently abundant continuous background density allows discretization on narrow intervals, thereby limiting the compensation required to restore modular invariance.  Uniform estimates on this compensation allow us to construct a nonlinear self-map of a closed bounded convex set of normalized density perturbations in the auxiliary Hilbert space of slop distributions. The compensation map converts weak convergence into strong convergence, giving it a compact image. The fixed-point theorem then establishes exact cancellation of the residual slop at finite normalization, simultaneously at all spins and energies. The existence of the fixed point establishes the existence of a discrete spectrum of Virasoro primaries with exactly the prescribed content inside the low-weight box, whose corresponding partition function is \bbd{SL(2,Z)\ebds}-invariant under modular transformations. \end{abstract}
\endgroup
\vfill
\noindent 30 December 2026
\end{titlepage}
\setcounter{page}{2}

\section{Introduction}\label{sec:question}
The subject of the \emm{bootstrap} in physics is that of specifying a physical system completely by imposing general consistency conditions (such as quantum mechanical unitarity, exact symmetries, exact locality and so forth) along with a small amount of theory-specific data (such as specific ranges of values that some small number of energies or interaction amplitudes might occupy).  A consistency equation can be used to ask three different questions. Does a specified part of the physical data admit a consistent completion satisfying the consistency conditions? What collective properties must the remaining data have? And can we determine those data individually? We are interested in the first question even when the third is difficult. One might use the term \emm{existential bootstrap} for the problem of proving sufficient conditions for consistency, to distinguish it from the more demanding problem of constructing an explicit solution.  It is valuable, even without an explicit solution, to know whether a theory with certain parameters in a given range may even logically exist while satisfying exact consistency conditions; it is valuable to know even whether or not such an object might exist mathematically in the Platonic realm, even when we have limited knowledge of the unknown outputs of the theory that we have \emm{not} specified.

By far the simplest bootstrap problem commonly considered in physics concerns the consistency condition of \bbd{\modularSL\ebds} modular invariance of the torus partition function in a conformal field theory in two dimensions.  One of the earliest and most beautiful illustrations of the power of modular invariance is Cardy's formula \cite{Cardy1986}: the leading growth of the number of states at high energies can be deduced from the vacuum contribution at low temperatures.   Some time later the modern modular bootstrap era began with the observation \cite{Hellerman2009} that modular invariance could also tell us a great deal about individual states among the low-energy states of the spectrum. One could bound the number of marginal operators under suitable hypotheses \cite{HSC2010}, constrain the spectra of Calabi--Yau compactifications \cite{KO2013}, and use linear functionals to obtain increasingly systematic bounds \cite{FK2013,QS2014,QGeneral2015}. The development of semidefinite programming \cite{SDPB2015} made it possible to distinguish the bounds on scalar primaries from those on primaries of arbitrary spin, and to investigate the degeneracies and spectra at the extremal points of these bounds \cite{CLY,AHT2019}. The other elliptic fixed point of the modular group also gives useful constraints \cite{QEven2015,Gliozzi2020}.

Apart from information about specific states, Cardy's original question about the \emm{asymptotics} of the high-energy spectrum has itself acquired a much richer meaning. In the large-central-charge limit, a sufficiently sparse light spectrum determines the thermodynamics over an extensive range of temperatures \cite{HKS,DPQ2025}. At fixed central charge, Tauberian methods allow us to ask how many states must lie in a finite energy window, and how small that window can be \cite{MZ2019,GP2020,MP2020}; analogous questions can be asked about the two chiral weights separately \cite{PS2020}. Of particular relevance for the present work is the light-cone limit: the vacuum in the dual channel controls the spectrum at large spin \cite{BOSW}, and in the presence of a positive twist gap there must be primaries whose twists accumulate at \bbd{{{\central-1}\over{12}}\ebds} \cite{PQR2023}. One can even estimate the number of primaries in a shrinking window about this accumulation point \cite{PQ2025}.

The mathematics of these constraints has transcended its origins in the arid business-school subject of linear programming into realms of mathematics offering genuine beauty and surprise, or at least, we personally have found some of these results surprisingly beautiful.  The study of spectra with abelian current algebras leads to the linear-programming problem for sphere packing, and analytic bootstrap functionals reproduce the special functions that solve the packing problems in eight and twenty-four dimensions \cite{HMR2019,ACHTL2020}. Perhaps even more surprising is the relevance to number theory: In \cite{BC2022} the authors observed that a previously obscure mathematical conjecture known as the ``Riemann hypothesis'' can be reformulated as a statement about the asymptotic density of scalar operators in certain two-dimensional conformal field theories.  Its adjacency to modular bootstrap re-invigorated the investigation into its truth or falsehood, which was previously of little interest to mathematicians, culminating in a presumably-modular-bootstrap-inspired proof by Levent Alp\"oge \cite{Alpoge2026} settling the conjecture as true in 2026 \cite{LeanRH2026,Banks2026}. {}

With additional symmetries one can obtain information about the spectrum in individual symmetry sectors \cite{BDFK2016,BLS,Apolo2017,BL2020,PSDef2020} and investigate the implications of symmetry anomalies \cite{LS2019,LS2021}. By considering torus correlation functions \cite{KrausMaloney2017,CKLY2018} and partition functions at higher genus \cite{CMMax2017}, one can also obtain information about interaction amplitudes.

The problem of finding spectra has developed alongside the problem of bounding them. Sums over modular images give explicit invariant functions and reveal some of the difficulties of obtaining positive discrete spectra \cite{MW,KM,AB,BCM}; averaging over families of toroidal theories gives another setting in which continuous spectral densities arise naturally \cite{ACHT2021,MWNarain2020}. Quantum codes provide a source of explicit discrete modular spectra \cite{DS2021,DK2023}. The study of conformal spectra has also led to questions about their reflection properties \cite{KKO2016} and the possibility of deforming numerical solutions \cite{AJ2022}. The geometry of the space of allowed partition functions changes in an interesting way when one requires the multiplicities to be integers \cite{KP,CHHLRW2024,FL}. Recent numerical searches for spectra near \bbd{\central=1\ebds} \cite{BFLT2026}, neural-network approaches to partition functions \cite{GKNS2026}, and exact constructions of discrete modular spectra at large central charge \cite{CLM} give quite different ways of approaching the question of what spectra can exist.  

An important development for the existential modular bootstrap is the work of Chang, Liu and Ma \cite{CLM}\footnote{Further related developments since then include \cite{MZ2026,Zheng2026,FRvR2026,BLLT2026,Perlmutter2026,BCM2026,TY2026,KPV2026,Nakayama2026,Mazac2026,JT2026,Dey2026}.}, who construct discrete modular-invariant spectra at sufficiently large real central charge, with no nonvacuum primaries below the twist threshold and with considerable freedom to prescribe the first occupied primary level. Inspired by their results, we shall investigate a complementary kind of prescriptive freedom, extending the range of central charges to all real values greater than one and exploring the freedom to specify primary populations below the twist threshold.  Specifically we will prove that, at any fixed real central charge greater than one, we may prescribe the entire population of nonvacuum primaries in the box \bbd{0<\leftwt,\rightwt<{{\ashift}\over{2}}\ebds}, where \bbd{\ashift={{\central-1}\over{12}}\ebds} is the twist threshold. We may specify both the weights and their positive integer multiplicities, or require that the box be empty. The freedom to choose the spectrum outside this box is considerable, and we shall use it to construct a modular-invariant completion whose entire spectrum is discrete and organized into unitary Virasoro characters.

\subsection{A brief history of slop}\label{subsec:slop-history}\hypertarget{subsec:slop-history}{}
We first explain this threshold and the role of continuous spectral density.  We do this with the aim of preempting the reader's otherwise inevitable bafflement about why the bulk of the algebraic, group-theoretic and functional-analytic manipulations in this paper concern a quantity that not only must vanish, but lacks any consistent physical interpretation of any kind.  The entity we call \emm{spectral slop} plays no role in a consistent unitary quantum theory of any kind and is not physically interpretable at all.\footnote{The reader might wonder whether spectral slop
could admit a physical interpretation of the kind
ordinarily associated with continuous spectra in
noncompact quantum theories. The distinction is that
in a genuinely continuous part of a quantum-mechanical
spectrum there are infinitely many mutually orthogonal
states in any energy interval carrying nonzero spectral
weight, however small the interval, and hence an
infinite contribution to the Boltzmann sum. The finite
continuous densities familiar from noncompact theories
are obtained by dividing out an infinite volume factor.
Spectral slop, by contrast, assigns a finite nonzero
weight to an interval of a continuous spectrum in the
partition function itself. We thank Edward Witten for
explaining this distinction to us in 2007.  We also note that the view in quantum gravity has evolved more indulgently since then towards spectral slop by interpreting it in terms of an ensemble average of individual quantum theories rather than a specific one~\cite{SY1993,MS2016,MSY2016,SW2017,SB-Cotler2017,SSS2019,SW2019,ACHT2021,MWNarain2020,BDJNS2024}.} It is worse than a mathematical abstraction: It does \emm{not even live in the Platonic realm}.  It is an anti-idea, an expression of inconsistency of a quantum theory, or perhaps an expression of a mathematical object's ineligibility to play a role in a quantum theory.   So why should we study it so closely? 

Spectral slop may be an expression of ineligibility,
yes, but it is a quantifiable one. And in the present
case our good fortune is such that the expression of
ineligibility takes the form of a measure in the
literal mathematical sense. And once measure theory
enters the picture, so may all the artillery of norms,
Hilbert spaces, functional analysis, and fixed-point
theorems.  The realm of \emm{inconsistent hypotheses}, in other
words, has a geometry and topology of its own, in which
the locus of consistency sits as an excised locus of its closure. It is in its capacity as a kind of
normal coordinate to the space of consistent spectra
that spectral slop shall take center stage in our
bootstrap studies.

The most salient property of spectral slop is its support, which in all cases of interest to us will be entirely at or above the twist threshold. The threshold has a simple origin in the Virasoro
characters. The character of a nondegenerate Virasoro
representation of highest weight \bbd{\leftwt\ebds} is
\bbd{\qnome\uu {\leftwt-(\central-1)/24}/\etaf(\modtau)\ebds}, so that
on factoring out the universal eta-function dependence,
the natural variables in which to describe the primary
spectrum are the shifted weights
\bbd{\leftwt-(\central-1)/24\ebds} and
\bbd{\rightwt-(\central-1)/24\ebds}.  The shifted weights are of interest because it is these,
rather than the bare weights, that govern the high-energy
behavior of the spectral slop with which one may complete
a conformal family to obtain a modular invariant
contribution to the partition function. The explicit kernel for the modular completion of spectral distributions with vanishing integral of the spectral density at each spin is given in equation~\ref{eq:kernel}. In particular, the signs of the shifted weights determine whether the respective chiral factors in the density of spectral slop grow exponentially in Cardy-like fashion or oscillate. A vanishing shifted weight marks the boundary between these two behaviors.  

For weights \bbd{(\leftwt,\rightwt)\ebds}, both shifted chiral
weights are nonnegative precisely when the twist
\bbd{2\min(\leftwt,\rightwt)\ebds} is at least
\bbd{\ashift={{\central-1}\over{12}}\ebds}. What is particularly fortunate
for our purposes is that this same threshold also
marks the lower boundary of the support of the
spectral slop produced by summing over nonidentity
modular images. We may therefore manipulate the
spectrum above the threshold, and restore modular
invariance after such manipulations, without thereby
introducing any new primaries below it.

The idea of constructing a partition function from a sum over modular images has a distinguished history in three-dimensional quantum gravity. In 2007 Witten \cite{Witten2007} proposed extremal conformal field theories with holomorphically factorized partition functions as candidates for the dual of pure gravity. The notion of extremality in this context has its antecedents in H\"ohn's work on self-dual vertex operator algebras \cite{Hoehn1995}. A holomorphic modular function defined on the entire upper half-plane is determined by its exponentially growing terms up to an additive constant, and its Fourier expansion is discrete. Manschot \cite{Manschot2007} showed how Witten's holomorphic partition functions could be reconstructed by modular sums; Yin \cite{Yin2007} investigated the corresponding sums over geometries at higher genus. In this setting there is no need to introduce a continuous spectrum in the holomorphic genus-one construction.

Something rather different happens if we sum the nonholomorphic partition function of the vacuum representation over modular images. Maloney and Witten \cite{MW} computed the sum of the known gravitational saddle contributions, including their quantum corrections, and found that it did not admit the desired interpretation as a partition function of a discrete positive spectrum.  The regularized sum is modular invariant, but a continuous distribution of weights appears where one would have expected to find individual quantum states, if one until then had truly persisted in hoping that a functional integral over metrics would have produced a consistent theory of quantum gravity.

Keller and Maloney \cite{KM} investigated the Poincar\'e series obtained by summing the modular images of a prescribed primary contribution, not just that of the vacuum. They determined the continuous spectral contributions from these images and studied their support and positivity, including examples with positive densities (Sections 1.3 and 4.1--4.2 of arXiv:1407.6008v1). Remarkably, Keller and Maloney already foresaw the possibility of discretizing their continuous spectra while preserving modular invariance, though the pressing question of \emm{how} exactly to accomplish this was left unresolved for another decade.

From all this comes the logic of spectral slop itself into our central field of view.  Although its presence is impossible in a partition function intended to describe a discrete spectrum, spectral slop possesses a number of useful mathematical properties. It can be added and subtracted, its support can be determined, and its production under changes to a spectral distribution can be estimated. In this paper we study these properties with the objective: to use the mathematical logic of spectral slop to prove the existence of modular-invariant spectra in which there isn't any.  We introduce an auxiliary Hilbert space of normalized density perturbations, with a thermally weighted inner product defined in (\ref{eq:lc14-inner-product}). This choice of inner product allows us to establish the hypotheses of a fixed-point theorem, demonstrating 
the possibility of exact cancellation of the slop
while maintaining modular invariance and the prescribed
low-twist spectrum.

{}

\subsection{Exclusion and existence in the conformal bootstrap}\label{subsec:introexclusion}
{}
Why insist on eliminating slop and obtaining positive integer multiplicities? The answer lies in the kind of bootstrap question we wish to ask. The modern-conformal-bootstrap explosion that started with \cite{RRTV} used crossing symmetry and positivity of the conformal block expansion to exclude big open sets of the space of candidate conformal data rather than solving crossing equations in closed form or attempting to. The flagship early triumph of that approach was a procedure to bound the dimension of the lowest scalar appearing in an operator product as a function of the external dimension. This is a very different method for extracting quantitative information about strongly coupled quantum field theories compared with any method used previously. The kind of restrictions obtained with this method become much more informative when one has reason to expect a particular theory to lie near a distinguished point of the allowed region, as in the discovery of the Ising corner in \cite{EPPRSV}. By imposing additional spectral conditions motivated by knowledge of the theory from other numerical and analytical methods, and then increasing the number of correlators, one can exclude the surrounding region and eventually isolate a very small island of possible values for the data of interest \cite{KPS2014,KPSDV2016}.

That said, the logic of discovering theories in this way is oddly perverse. The main activity one actually does during a numerical bootstrap calculation of this kind consists in proving that theories do \emm{not} exist with certain data! Even if we were able to continue the process until the island were reduced to a single point, the fact that we had failed to exclude that point would not, in itself, be a proof of existence until \emm{all} necessary conditions of associativity of the OPE had been satisfied simultaneously. To draw that conclusion one would need, among other things, to establish that the successively more restrictive tests on the projected data admit a common realization by an entire spectrum and set of amplitudes satisfying the consistency conditions. There is also a question of complexity, quite apart from that of convergence, which we discuss in Section~\ref{subsec:introcomplexity}. The logical distinction between nonexclusion and existence is less of a practical impediment in many of the most successful applications, for which there is already excellent reason to believe the theory exists. In such a case exclusion is a powerful way of computing its properties.

We shall refer to this dominant strategy as the \emm{exclusionary bootstrap}. Its principal results are necessary conditions on the data. The remarkable effectiveness of this strategy for certain problems should not obscure the extent to which the problem of constructing theories from consistency conditions has been left open. 
We are interested here in the complementary task of proving that there is a consistent completion of specified data, without necessarily determining all of that completion.

\subsection{The complexity of generic conformal field theories}\label{subsec:introachievements}
The numerical and lightcone bootstraps give complementary kinds of information about the three-dimensional Ising CFT. They have determined a large number of low-lying dimensions and OPE coefficients and determined them very precisely too; they have also given systematic information on low-twist operators at large spin \cite{SD2017}. But even exact knowledge of these data would not directly prove the existence of a consistent operator algebra, because there are an infinite number of operators, an even more infinite number of operator products and an \emm{even} \emm{more} infinite number of associativity conditions controlling those operator products. That's a lot of powers of infinity. In that light, a finite list of operator dimensions and OPE coefficients is excellent \emm{inductive} evidence but as a genuine proof of consistency, it isn't one.

But how much data would we actually have to determine if we wanted to know the spectrum of a three-dimensional CFT in its entirety? We can get some idea of the magnitude of the problem from thermodynamics alone. In radial quantization we are counting states of the theory on a two-sphere. At high temperatures the energy goes as the cube of the temperature and the entropy goes as its square. So at large dimension \bbd{\dimn\ebds} the number of states in a suitably chosen interval of dimensions goes as the exponential of a constant times \bbd{\dimn\uu {2/3}\ebds}. The proliferation of states is also a proliferation of independent primaries in three dimensions: at a given dimension cutoff the number of conformal descendants generated by any one primary is at most polynomial in the cutoff, even after allowing for the polynomial number of spin components of a primary below the cutoff. The high-energy entropy therefore entails a huge population of primaries. In addition to this enormous spectrum there is the information contained in the OPE coefficients. A description of all the amplitudes involving the high-dimension operators individually would require vastly more information still.

In a generic nonintegrable theory we nevertheless expect an important kind of statistical order among high-energy states and amplitudes. The asymptotic growth of the spectrum is a thermodynamic question; indeed the thermal effective action gives information about the distribution of high-dimension states as a function of spin as well as dimension \cite{BLOS2024}. The eigenstate thermalization hypothesis (ETH) \cite{Deutsch1991,Srednicki1994} concerns the amplitudes themselves. Once the exact symmetry quantum numbers have been taken into account, the diagonal matrix elements of suitable simple observables in typical high-energy eigenstates are expected to be well described by smooth thermal functions; there is also a statistical description of the small off-diagonal matrix elements. Applied to a CFT, this is a statement about OPE coefficients involving heavy primaries and light probes by the state-operator correspondence. Lashkari, Dymarsky and Liu \cite{LDL2018,LDLQuantum2018} have studied local ETH in CFTs, showing how ETH for local probes leads to a thermal description of subsystems. The statistical order is of great physical interest in itself. Knowing the smooth thermal quantities and the statistics of the fluctuations tells us a great deal about a huge number of amplitudes, even though we do not know the value of any particular microscopic fluctuation.

A large dimension does not always mean a highly excited state. The large-charge expansion \cite{HORW2015,MPRS2017,ALOR2017} is a nice example: we can obtain a systematic description of the neighborhood of the ground state in a sector of very large charge, without knowing much about the individual highly excited states in that sector. A description of the boundary of the spectrum can be systematic without resolving its entire interior.

There are also beautiful examples in two dimensions where we can learn about infinitely many amplitudes individually, rather than statistically. In the original two-dimensional conformal bootstrap \cite{BPZ}, the existence of degenerate representations gave rise to differential equations for the correlation functions. Other striking examples of the power of special algebraic structure are the constraints on characters from modular differential equations \cite{MMS} and the saturation of modular bounds by theories with extended chiral symmetry \cite{BLS}. In holomorphic, rational and related theories, we can often determine infinitely many pieces of CFT data by solving a remarkably small system of equations.  When this happens it is natural to establish the consistency of the system by just.................... solving it. The general nonintegrable case poses a very different problem of complexity. We have little reason to expect a comparably economical description of the individual high-energy data of a typical interacting CFT, even though the statistical properties of those data may be rather simple.

\subsection{Existence and the resolution of microscopic data}\label{subsec:introcomplexity}

Even in a theory whose thermodynamics we understand perfectly well, we would have an enormous amount of work to do if we wanted to resolve the individual energy levels (recall that the entropy counts states, including degeneracies) and determine the corresponding amplitudes. Even if we had a convergence theorem for some procedure of successively enlarging the system of crossing equations, how practical would it be to obtain all these data? And why should we have to do anything of the sort to prove that a theory exists?
In addressing the existence question we would like to establish the consistency of the spectrum as a whole without having to enumerate it.

\subsection{The geometry of theory space}\label{subsec:introgeometry}

There is another reason to be interested in existence independently of the determination of individual operator data. The strategy of isolating a theory works well when we already have a good idea of where to look for it, and when some of its interesting data distinguish it from other theories satisfying the same auxiliary assumptions.

But why should we expect the space of theories to consist of a collection of well-separated islands? There may well be regions in which consistent theories are profusely distributed, with the differences between their data very small on scales of physical interest. Even a set of measure zero in some finite-dimensional parametrization could have this property.

In such a region it would still be worthwhile to obtain universal inequalities, but even a very elaborate map of the forbidden regions might tell us remarkably little about the theories that inhabit the allowed ones. It is precisely in regions where we have very little prior knowledge of the theories that an existence theorem would be interesting. In view of the proliferation of microscopic data discussed in Section~\ref{subsec:introcomplexity}, this is especially true of nonintegrable theories.

We therefore seek sufficient conditions for consistent completion of specified physical data. In particular, which finite sets of data can be prescribed independently? A method of doing so could give us a qualitatively new kind of understanding of theory space. The same question arises in bootstrap problems in quantum mechanics, in S-matrix theory and in conformal field theory.

\subsection{The existential modular bootstrap}\label{subsec:introhistory}
{}
We use the torus modular constraints as a test problem for this existence strategy. Although the modular equations are linear in the spectral distribution, requiring a unique vacuum, positive integer primary multiplicities and a discrete spectrum makes existence a nonlinear problem. An existence theorem supplies information complementary to exclusionary bounds: a whole class of finite prescriptions admits completion. Here the space in question is the space of genus-one spectra.

There are some instructive antecedents to this problem. The relation between solutions of modular constraints and quantum codes \cite{DS2021} allows exact constructions in the presence of a large abelian current algebra. The work on fake partition functions \cite{DK2023} shows that the construction of exact modular spectra can have a life of its own, distinct from that of the construction of a local CFT. These methods exploit exceptional algebraic properties. Here we are interested in spectra with only the Virasoro vacuum representation and nonvacuum primary representations with strictly positive left and right weights. In particular we exclude additional chiral primaries, which would have one of the two weights zero. The character formulas are given in Section~\ref{subsec:sharedconventions}. More recently Benjamin et al. \cite{BFLT2026} have directly searched for modular spectra by numerical minimization of the modular-invariance violation, obtaining candidates even near central charge one. These indicative calculations urge us to go further and establish full existence of a consistent spectrum without truncation or approximation, with as much prescriptive freedom as possible.

Kaidi and Perlmutter \cite{KP} asked to what extent the low-lying spectrum of a CFT determines the rest of its spectrum by modular invariance. They constructed modular-invariant combinations of characters with integer coefficients, involving only operators above dimension \bbd{{{\central}\over{12}}\ebds}. We can therefore add such a combination to a partition function without changing any of the low-lying data or spoiling modular invariance. The catch is that some of the coefficients are negative. To obtain another positive spectrum in this way, the original theory would have to contain sufficiently many operators at each of the weights where we are subtracting characters. This requires an infinite set of conditions on the original spectrum; Kaidi and Perlmutter formulate the corresponding conditions for the dimension-aggregated multiplicities in their equation~\AlienEquation{6.2}{KP} of \cite{KP}. Here again we are led to seek sufficient conditions for the existence of positive integer spectra.

An interesting result from our point of view is the recent work of Chang, Liu and Ma (CLM). Theorem 2.2 of \cite{CLM} establishes that for sufficiently large real central charge there exist discrete modular-invariant spectra with positive integer degeneracies, a unique vacuum and all nonvacuum primaries at or above the twist threshold. Writing \bbd{\ashift={{\central-1}\over{12}}\ebds} for the twist threshold (Section~\ref{subsec:introstatement}), CLM obtain primary dimension gaps of both \bbd{(1+\gapfraction)\ashift\ebds}, for fixed sufficiently small \bbd{\gapfraction>0\ebds}, and \bbd{\ashift+\shiftgap\ebds}, for fixed \bbd{\shiftgap\ge0\ebds}, when the central charge is sufficiently large. Their construction also controls the spins and multiplicities at the first occupied nonvacuum energy, with the input multiplicity bounds fixed before the central charge is taken sufficiently large \cite[Theorem~2.2]{CLM}. For the fixed-\bbd{\shiftgap\ebds} family, they further recover the smoothed perturbative BTZ entropy through every fixed order in inverse central charge at fixed positive cylinder energy divided by \bbd{\central\ebds}, including descendants and all spins \cite[Proposition~2.3]{CLM}.

CLM have provided a remarkable proof of concept for the existential bootstrap with Virasoro characters. Our aim is to find a common existence argument that can accommodate whole classes of prescribed spectral data. The linearity of the modular equations allows us to restore modular invariance separately for changes in a spectrum. But the resulting changes must ultimately fit together into a discrete spectrum with nonnegative integer multiplicities at every weight. CLM accomplish this by discretizing successive energy bands, restoring modular invariance without disturbing previously completed bands, and proving convergence of the resulting sequence. We instead seek to impose integrality on the entire spectrum at once, through a single existence argument.

The advantage of allowing spectral slop is that we can solve the linear equations of modular invariance first and worry about the integrality of the multiplicities afterwards. We supplement the primaries prescribed in the box with some auxiliary primaries in the wings, as in the deduction of our \principalresult{}, and refer to these two sets of primaries collectively as the seed. We construct a modular-invariant spectrum consisting of the vacuum, the seed, some scalars at threshold, and a continuum above threshold with density \bbd{\refpop\ebds}, which we call the \emm{background density}.

Now how are we going to get rid of the continuum? Suppose we simply discretize \bbd{\refpop\ebds}. We will have spoiled modular invariance, and in restoring modular invariance we will have introduced some more slop. So instead of discretizing \bbd{\refpop\ebds}, let us discretize some other density \bbd{\pop\ebds}, to be determined, which we shall call the \emm{discretisand}. We write the discretisand as a perturbation of the background density,
\BegBlEq\label{eq:intro-density-perturbation}
\underbrace{\refpop}\ll {\text{background density}}+
\underbrace{\densityPerturbation}\ll {\text{density perturbation}}=
\underbrace{\pop}\ll {\text{discretisand}}.
\StopBlEq

\begin{figure}[htbp]
\centering
\includegraphics[width=0.60\textwidth]{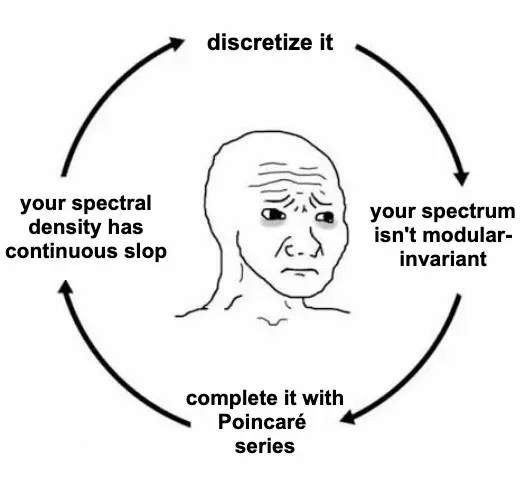}
\caption{tfw u try 2 implement the discretization method suggested in \cite{KM}}
\label{fig:modular-restoration-cycle}
\end{figure}

The discretization procedure is quite simple. At each spin we divide the continuum into intervals containing unit integrated density each, and replace the continuum in each interval by a primary at the center of ``mass'' (where the ``mass'' is the spectral density). We then restore modular invariance by adding a compensating density \bbd{\totalCompensation[\pop]\ebds}. How much slop do we have left? We started with \bbd{\refpop\ebds}, took away \bbd{\pop\ebds} and added \bbd{\totalCompensation[\pop]\ebds}. So what we would like to do is find a density \bbd{\pop\ebds} such that the slop \emm{remaining after} the discretization procedure vanishes:
\BegBlEq
\purple{\left [  \cc \texttt{slop remaining after discretization} \cc \right ]} = \refpop - \pop + \totalCompensation[\pop]= 0\ .
\label{PreFixedPointFormOfMainExistentialEquation}
\StopBlEq
We can now take a step that is trivial algebraically but 
consequential conceptually, rewriting eq. \ref{PreFixedPointFormOfMainExistentialEquation} in a form suggestive of a strategy to prove its satisfiability:
\BegBlEq\label{eq:intro-canintervalation}
\pop=\refpop+\totalCompensation[\pop].
\StopBlEq
The problem of eliminating the slop has thus become a fixed-point problem; specifically, if we define the ``background-dependent'' map on discretisands 
\BegBlEq
\pop\mapsto \refpop+\totalCompensation[\pop]\ ,
\label{FirstMentionOfTheBackgroundDependentMap}
\StopBlEq
then if \bbd{\pop\ebds} is a fixed point of the background-dependent map \ref{FirstMentionOfTheBackgroundDependentMap}, the discretization of \bbd{\pop\ebds}, together with the discrete spectrum outside the completion region, gives a modular-invariant discrete spectrum with the prescribed spectral data.

There is a very good reason for putting each primary at the barycenter of its interval. In a Taylor expansion of the modular response to the replacement, the constant and linear terms cancel, and the bound on the response goes as the square of the width of the interval (Section~\ref{subsec:generalcriterion}). Now the more slop we have to begin with, the smaller we can make these intervals! By making \bbd{\refpop\ebds} sufficiently large, we can arrange for the compensation to be small relative to the density we are discretizing. Under these circumstances we can use Schauder's fixed-point theorem to show that equation~\ref{eq:intro-canintervalation} has an exact solution.

In a sense the abundance of slop plays a role in our construction analogous to that played by large central charge in the construction of CLM. The nice thing about the abundance of slop is that it is something we can increase at will, even at a central charge very close to one.

{For our choice of filler, we can also determine the sharp large-normalization scaling of the compensation, in the weighted supremum norm. Rather than being strictly inverse-linear in the normalization \bbd{\reservoirfactor\ebds}, it has a subpower enhancement \bbd{(\log\reservoirfactor)\uu {\log\log\reservoirfactor+O(1)}\ebds} (Appendix~\ref{app:abundancescaling}).}

There are really three mathematical problems to solve here: how to make modular-invariant changes to a spectrum, how to estimate the amount of slop generated in making those changes, and how to establish the existence of the fixed point.

Our objectives are rather different from those of CLM. They construct spectra with no nonvacuum primaries below the twist threshold, and obtain control over the dimension gap and the semiclassical entropy at large central charge. We, on the other hand, want to fix the central charge at any real value \bbd{\central>1\ebds} and have as much freedom as possible to specify the spectrum below threshold. The freedom to introduce additional primaries outside the box is crucial here: the inequalities on the light chiral weights are conditions on primaries we get to choose ourselves! We are also free to make the positive integer multiplicity \bbd{\reservoirfactor\ebds} of the threshold scalar as large as we need.

\subsection{Exact prescription in the low-weight box}\label{subsec:introstatement}\label{subsec:intropicture}
{}
Let us now state precisely how much of the primary spectrum we are free to prescribe.

Fix equal left and right central charges \bbd{\central>1\ebds}, and write \bbd{\ashift={{\central-1}\over{12}}\ebds}. For a primary of left and right weights \bbd{(\leftwt,\rightwt)\ebds}, define its dimension \bbd{\dimn=\leftwt+\rightwt\ebds}, spin \bbd{\spin=\leftwt-\rightwt\ebds}, and twist \bbd{\threshold=\dimn-|\spin|=2\min(\leftwt,\rightwt)\ebds}. The subthreshold region is \bbd{\threshold<\ashift\ebds}, while the completion region is \bbd{\threshold\geq\ashift\ebds} \cite{KM}. For a related division using a strict above-threshold convention, see \cite{HMRR}. Because the threshold is imposed on twist rather than dimension, the subthreshold region extends to arbitrarily large dimensions at large spin.

The region in which we prescribe the spectrum is the open low-weight box
\BegBlEq\label{eq:threshold-box}
 \thresholdBox=\{(\leftwt,\rightwt):0<\leftwt<{{\ashift}\over{2}},\quad 0<\rightwt<{{\ashift}\over{2}}\}.
\StopBlEq
The rest of the positive-weight subthreshold region consists of two unbounded wings. We prescribe a finite set of distinct weights in the box, with integer spins and positive integer multiplicities, including the absence of all unlisted weights there. The completed spectra have the character decomposition
\BegBlEq\label{eq:introcharacterdecomp}
 \partZ(\modtau,\bar\modtau)=|\charh\ll 0(\modtau)|\uu 2+
 \sum\ll {\leftwt,\rightwt>0}\presdeg\ll {\leftwt,\rightwt}\,
 \charh\ll {\leftwt}(\modtau)\overline{\charh\ll {\rightwt}(\modtau)},
 \qquad \presdeg\ll {\leftwt,\rightwt}\in\integers\ll {>0}.
\StopBlEq
Here the sum runs over occupied primary weights, and the Virasoro characters are defined in equation~\ref{eq:character}. Discreteness requires finitely many primary states, counted with multiplicity, below any finite dimension. We additionally require thermal convergence for every \bbd{\imtau>0\ebds}.

Our spectra have a positive twist gap: the spectrum of twists of nonvacuum primaries is bounded uniformly away from zero. A positive twist gap means a little more than the absence of additional chiral primaries: we also require that the nonchiral primaries stay some positive distance away from both chiral axes. This is the kind of spectrum we would expect in a generic interacting compact CFT without additional chiral currents. For constraints on twist gaps in the presence of continuous global symmetry, see \cite{BOSWGap}.

With these requirements on the spectrum, how much freedom do we have to choose the contents of our box? Rather remarkably, we can specify its entire contents as we please!

\heading{\hypertarget{emb-principal-result}{Our principal result}}
Fix equal left and right real central charges \bbd{\central>1\ebds}. Choose any finite set of distinct primary weights in \bbd{\thresholdBox\ebds}, with integer spins, and assign to each of them any positive integer multiplicity.

There exists an exactly modular-invariant torus partition function of the form (\ref{eq:introcharacterdecomp}) with precisely the spectrum we have asked for inside the box. Every prescribed primary occurs with its prescribed multiplicity, and there are no other primaries in the box. We may even ask for the box to be completely empty.

The completed spectrum is discrete, with positive integer primary multiplicities, a unique vacuum, no additional chiral primaries and a positive twist gap. The partition function converges at every positive temperature.

The trick in applying Proposition~\ref{prop:finite-seed-completion} is to make use of the freedom we have in the wings. Whatever the prescribed spectrum in the box, let us add one primary at each of the weights
\BegBlEq\label{eq:auxiliary-wing-pair}
 \begin{gathered}
 (\auxiliaryWingWeight,\auxiliaryWingWeight+\oppositePrimarySpin),\qquad (\auxiliaryWingWeight+\oppositePrimarySpin,\auxiliaryWingWeight),\\
 \auxiliaryWingWeight={{\ashift}\over{4}},\quad \oppositePrimarySpin\in\integers\ll {>0},\quad \oppositePrimarySpin>{{\ashift}\over{4}}.
 \end{gathered}
\StopBlEq
These primaries have integer spins and twist \bbd{{{\ashift}\over{2}}\ebds}, and lie in opposite wings. So whatever was in the box to begin with, we now have a seed in which both chiral minima are at most \bbd{{{\ashift}\over{4}}\ebds}, and hence less than \bbd{{{3\cc\ashift}\over{8}}\ebds}, as required by Proposition~\ref{prop:finite-seed-completion}.

The proposition gives us a discrete modular-invariant spectrum without adding any further primaries below threshold. So the spectrum in the box is exactly what we asked for. We also have a positive twist gap, since the seed consists of finitely many primaries of positive twist and all the additional primaries are at or above the twist threshold. This establishes our \principalresult{}.
Notice that by taking \bbd{\oppositePrimarySpin\ebds} large we can put the two auxiliary primaries as high up in dimension as we like.

Where does the \bbd{{{3\cc\ashift}\over{8}}\ebds} in equation~\ref{eq:lowesttwistcone} come from? It comes from a competition between two exponentials in the relative modular-image density \bbd{\reldens\ll \spin(\energy)\ebds}. At large spin and very close to the twist threshold, the leading vacuum image is no longer enough to guarantee positivity. We need something else to compete with the potentially negative contributions from the higher vacuum images.

\begin{figure}[!htb]
\centering
\begin{tikzpicture}[x=.85cm,y=.85cm,font=\small,>=stealth]
 \fill[teal!12] (0,0) rectangle (2.6667,2.6667);
 \fill[orange!12] (0,2.6667) rectangle (2.6667,7);
 \fill[orange!12] (2.6667,0) rectangle (7,2.6667);
 \fill[blue!8] (2.6667,2.6667) rectangle (7,7);
 \draw[black!35,dashed] (0,0)--(7,7);
 \draw[black!55,dotted] (2.6667,0)--(2.6667,7) (0,2.6667)--(7,2.6667);
 \draw[->] (0,0)--(7.3,0) node[right] {\bbd{\leftwt\ebds}};
 \draw[->] (0,0)--(0,7.3) node[above] {\bbd{\rightwt\ebds}};
 \fill (0,0) circle[radius=2pt];
 \foreach \x/\y in {0.65/1.65,1.2/1.2,1.9/0.9}{\fill[teal!75!black] (\x,\y) circle[radius=2.5pt];}
 \fill[orange!80!black] (1,5) circle[radius=3pt] node[above right,black] {\bbd{(1,5)\ebds}};
 \fill[orange!80!black] (5,1) circle[radius=3pt] node[above right,black] {\bbd{(5,1)\ebds}};
 \node[align=center] at (1.33,2.25) {Box \bbd{\thresholdBox\ebds}};
 \node[align=center] at (1.33,6.25) {Wing};
 \node[align=center] at (5.8,.4) {Wing};
 \node[align=center] at (4.9,5.8) {Completion\\region};
 \draw (2.6667,0)--++(0,-.09) node[below] {\bbd{{{\ashift}\over{2}}\ebds}};
 \draw (0,2.6667)--++(-.09,0) node[left] {\bbd{{{\ashift}\over{2}}\ebds}};
\end{tikzpicture}
\caption{The geometry of exact prescription at \bbd{\central=65\ebds}, so \bbd{\ashift=16/3\ebds}. The green dots in the box \bbd{\thresholdBox\ebds} are the primaries we have been asked to accommodate. We have chosen two additional primaries (orange) in the wings, which extend indefinitely along the chiral axes, at \bbd{(1,5)\ebds} and \bbd{(5,1)\ebds}. These have integer spins and satisfy the inequalities (\ref{eq:lowesttwistcone}), since here \bbd{{{3\cc\ashift}\over{8}}=2\ebds}. The blue region is where we are free to add further primaries. Its lower corner is the weight of the threshold scalar. The dashed line is the scalar axis and the black dot is the vacuum.}
\label{fig:lowesttwistcone}
\end{figure}
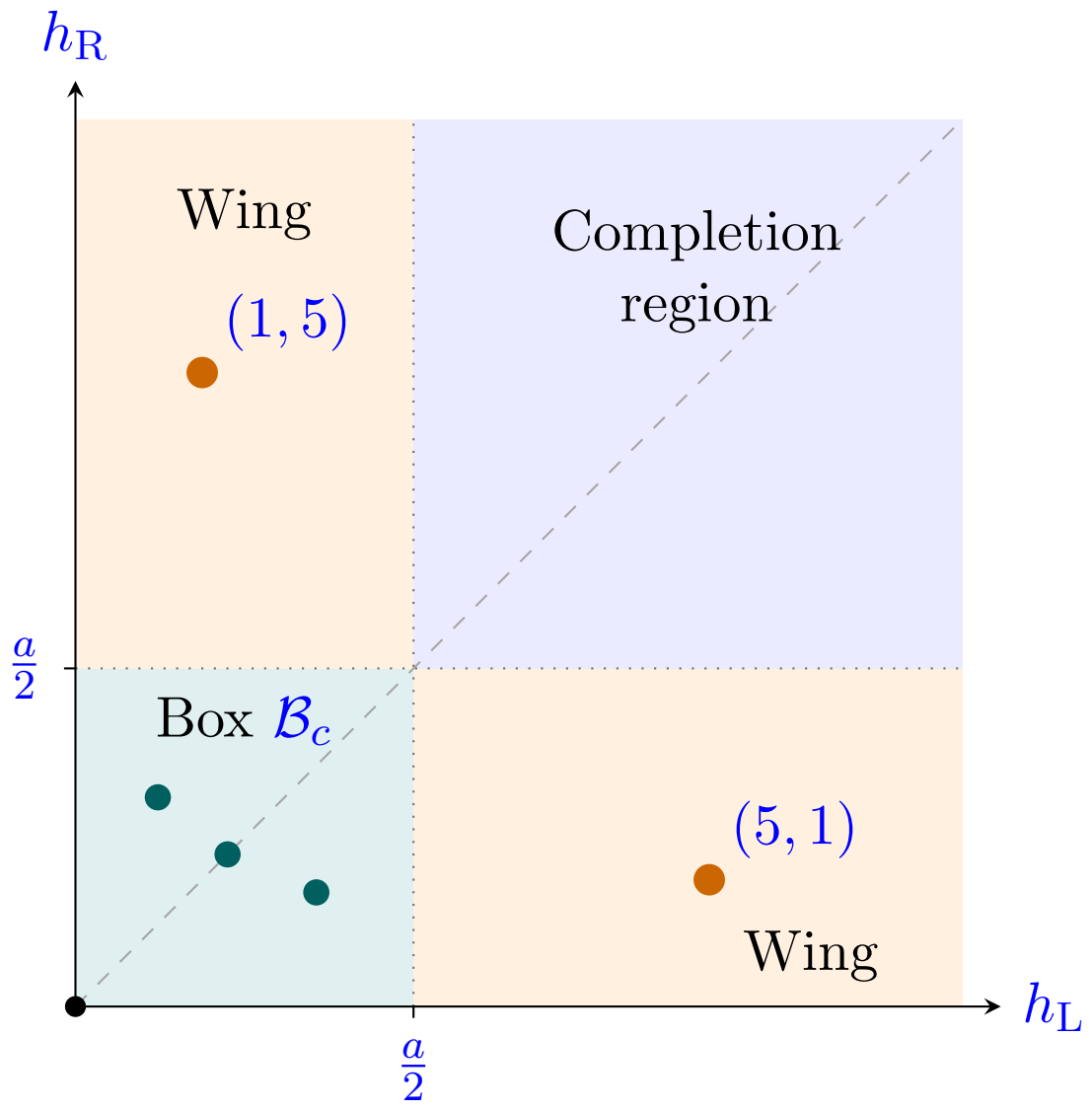

Writing the shifted energy as \bbd{\energy=\dimn-\ashift\ebds}, let us define \bbd{\largeCoord=\sqrt{\energy+|\spin|}\ebds} and \bbd{\outputcoord=\sqrt{\energy-|\spin|}\ebds}. The potentially negative higher vacuum images grow at most at the exponential rate \bbd{\pi\sqrt{\ashift}\ebds} in \bbd{\largeCoord\ebds}, whereas a primary of sufficiently small left weight \bbd{\leftwt\ebds} gives a positive contribution with exponential rate \bbd{2\cc \pi\sqrt{\ashift-2\leftwt}\ebds}. The positive contribution dominates when
\BegBlEq\label{eq:intro-growth-competition}
2\cc \pi\sqrt{\ashift-2\leftwt}>\pi\sqrt{\ashift}
\quad\Longleftrightarrow\quad
\leftwt<{{3\cc \ashift}\over{8}}.
\StopBlEq
For the opposite sign of spin, the same argument applies to the right chiral weight \bbd{\rightwt\ebds}. The two inequalities in equation~\ref{eq:lowesttwistcone} may therefore be satisfied by different seed primaries, which we may choose outside the prescribed box. The detailed positivity argument is given in Section~\ref{subsec:light}. The minimum twist of the augmented nonvacuum seed is
\BegBlEq\label{eq:mintwist}
 \mintwist =\min\ll \presindex (\dimn \ll \presindex -|\spin \ll \presindex |)=\min\ll \presindex  2\min(\leftwt \ll \presindex ,\rightwt \ll \presindex ).
\StopBlEq
The small left and right weights can be supplied by two auxiliary spinful primaries in opposite wings, without changing the requested box population (Figure~\ref{fig:lowesttwistcone}). Section~\ref{subsec:exactcensored} completes the proof of Proposition~\ref{prop:finite-seed-completion}.

An interesting feature of our construction is that the normalization \bbd{\reservoirfactor\ebds} of the positive invariant addition counts physical primaries. The addition combines a radius-averaged compact-boson lattice with a constant modular invariant (Section~\ref{subsec:homogeneous}). The zero lattice vector contributes one scalar at the twist threshold, while averaging the contributions of the remaining lattice vectors produces slop. The constant supplies additional continuous scalar density near the origin of the completion coordinate. Thus increasing \bbd{\reservoirfactor\ebds} gives us more slop with which to carry out the construction, at the expense of introducing more scalar primaries at the threshold. This population can have a considerable thermodynamic effect, since \bbd{\partZ(\ii)\ge{{\reservoirfactor}\over{|\etaf(\ii)|\uu 2}}\ebds} by (\ref{eq:author:thermodynamic-lower}).

The construction also gives us considerable freedom to vary the dimension and twist gaps independently. By taking the seed to consist of a single scalar, we can realize equal dimension and twist gaps of any value
\BegBlEq\label{eq:resultgap}
 0<\lightdim<{{\central-1}\over{16}},
\StopBlEq
with arbitrary positive integer multiplicity at the lowest nonvacuum weight.

We can also realize spectra with dimension gap \bbd{\ashift\ebds} and arbitrarily small positive twist gap, without introducing any subthreshold scalars. The idea is to realize the small twist using primaries whose spin is large enough that their dimension is at least \bbd{\ashift\ebds}.

For this purpose we take the seed to consist of two primaries of opposite spin, at weights \bbd{(\smallChiralWeight,\smallChiralWeight+\oppositePrimarySpin)\ebds} and \bbd{(\smallChiralWeight+\oppositePrimarySpin,\smallChiralWeight)\ebds}, where \bbd{0<\smallChiralWeight<{{3\cc\ashift}\over{8}}\ebds} and \bbd{\oppositePrimarySpin\ebds} is a positive integer satisfying \bbd{\oppositePrimarySpin+2\cc \smallChiralWeight\ge\ashift\ebds}. Let \bbd{\minimumNormalization\ebds} be the smallest whole number satisfying the abundance conditions of Section~\ref{subsec:spinabundance}. Choosing \bbd{\reservoirfactor\ge\max(1,\minimumNormalization)\ebds}, we obtain
\BegBlEq\label{eq:scalarfreegap}
 \spectralGap=\ashift,\qquad \twistGap=2\cc \smallChiralWeight.
\StopBlEq
The dimension gap is attained by the scalar primaries at threshold, while the twist gap is attained by the two prescribed spinful primaries. Thus even with arbitrarily large prescribed spin and arbitrarily small positive twist gap there need be no subthreshold scalar.

The freedom to prescribe the spectrum extends beyond the low-weight box (Appendix~\ref{app:finitepatterns}). In any bounded region below the twist threshold, we can specify the entire population of nonvacuum primaries, including their multiplicities. However large the region, we can always choose the spins of the two auxiliary primaries large enough that both lie outside it. Figure~\ref{fig:spectral-invader} illustrates the construction for a prescription in the low-weight box.

\begin{figure}[!htbp]
\centering
\definecolor{SpectralPixel}{HTML}{147F75}
\definecolor{SpectralPopulation}{HTML}{315B9B}
\definecolor{SpectralAuxiliary}{HTML}{B96A17}
\newcommand{\SpectralPanel}[1]{%
\begin{tikzpicture}[x=0.245cm,y=0.245cm, font=\small]
  \fill[teal!12] (0,0) rectangle (8,8);
  \fill[orange!12] (0,8) rectangle (8,16);
  \fill[orange!12] (8,0) rectangle (16,8);
  \fill[blue!8] (8,8) rectangle (16,16);
  \draw[black!20,thin] (0,0) rectangle (16,16);
  \ifnum#1=1
    \begin{scope}
      \clip (8,8) rectangle (16,16);
      \foreach \j in {-8,...,8}{
        \draw[SpectralPopulation!85,line width=.55pt] (8+\j,8)--(16+\j,16);
      }
    \end{scope}
  \fi
  \draw[black!40,dashed,thin] (8,0)--(8,16) (0,8)--(16,8);
  \foreach \px/\py in {1/7,7/7,2/6,6/6,2/5,3/5,4/5,5/5,6/5,1/4,2/4,4/4,6/4,7/4,1/3,2/3,3/3,4/3,5/3,6/3,7/3,1/2,3/2,4/2,5/2,7/2,1/1,7/1}{
    \fill[SpectralPixel] (\px,\py) circle[radius=1.95pt];
  }
  \ifnum#1>0
    \fill[SpectralAuxiliary] (4,12) circle[radius=2.3pt];
    \fill[SpectralAuxiliary] (12,4) circle[radius=2.3pt];
  \fi
  \ifnum#1>0
    \fill[SpectralPopulation] (8,8) circle[radius=.85pt];
    \draw[SpectralPopulation,thin] (8,8) circle[radius=2.2pt];
  \fi
  \ifnum#1=2
    \foreach \j in {-7,...,7}{
      \pgfmathtruncatemacro{\lastdot}{max(0,round(1.4*(8-abs(\j)))-1)}
      \foreach \k in {0,...,\lastdot}{
        \pgfmathsetmacro{\tval}{8+(.45+\k)*(8-abs(\j))/(\lastdot+1) + .10*sin(67*\j+47*\k)}
        \pgfmathsetmacro{\xp}{\tval+max(\j,0)}
        \pgfmathsetmacro{\yp}{\tval+max(-\j,0)}
        \fill[SpectralPopulation!85!black] (\xp,\yp) circle[radius=.85pt];
      }
    }
  \fi
  \draw[->,semithick] (0,0)--(16.6,0) node[right,inner sep=1pt]{\bbd{\leftwt\ebds}};
  \draw[->,semithick] (0,0)--(0,16.6) node[above,inner sep=1pt]{\bbd{\rightwt\ebds}};
  \fill[black] (0,0) circle[radius=1.6pt];
  \node[below,inner sep=2pt] at (8,0) {\bbd{{{{\ashift}\over{2}}}\ebds}};
  \node[left,inner sep=2pt] at (0,8) {\bbd{{{{\ashift}\over{2}}}\ebds}};
  \node[below left,inner sep=1pt] at (0,0) {\scriptsize\bbd{0\ebds}};
  \path[use as bounding box] (-2,-1.8) rectangle (18,18);
\end{tikzpicture}}
\begin{minipage}[t]{.32\textwidth}\centering
\SpectralPanel{0}\par\smallskip
\small\emm{(a) Prescribe the spectrum in the box}
\end{minipage}\hfill
\begin{minipage}[t]{.32\textwidth}\centering
\SpectralPanel{1}\par\smallskip
\small\emm{(b) Add auxiliary primaries and slop}
\end{minipage}\hfill
\begin{minipage}[t]{.32\textwidth}\centering
\SpectralPanel{2}\par\smallskip
\small\emm{(c) Discretize the slop}
\end{minipage}
\par\smallskip
{\small\tikz[baseline=-.5ex]\fill[SpectralPixel] (0,0) circle[radius=2pt];\ Prescribed primary\quad
\tikz[baseline=-.5ex]\fill[SpectralAuxiliary] (0,0) circle[radius=2pt];\ Auxiliary wing primary\quad
\tikz[baseline=-.5ex]\fill[SpectralPopulation] (0,0) circle[radius=2pt];\ Discretized primary\par\smallskip
\tikz[baseline=-.5ex]\draw[SpectralPopulation,line width=.55pt] (0,0)--(.35,0);\ Continuum\quad
\tikz[baseline=-.5ex]{\fill[SpectralPopulation] (0,0) circle[radius=.85pt];\draw[SpectralPopulation,thin] (0,0) circle[radius=2.2pt];}\ Scalar at the twist threshold}
\caption{The three stages of the construction, illustrated at \bbd{\central=193\ebds} (\bbd{{{\ashift}\over{2}}=8\ebds}). (a) We are given a set of primaries (green) in the box, each with multiplicity one. (b) We add two primaries (orange) at \bbd{(4,12)\ebds} and \bbd{(12,4)\ebds}, so that both chiral minima of the seed are at most \bbd{4\ebds}, whereas \bbd{{{3\cc\ashift}\over{8}}=6\ebds}. We then add the threshold scalar and enough continuum in the blue region to obtain a modular-invariant spectral distribution. (c) We discretize the continuum in such a way as to preserve modular invariance. The green and orange primaries are unchanged. The circled blue dot in (b) and (c) is the threshold scalar at \bbd{(8,8)\ebds}, whose multiplicity \bbd{\reservoirfactor\ebds} is chosen before discretization (\ref{eq:thresholdcount}). The other blue dots in (c) represent primaries of unit multiplicity strictly above threshold, and their positions are schematic.}
\label{fig:spectral-invader}
\end{figure}

\FloatBarrier
\Needspace{23\baselineskip}
\subsection{Five Easy Pieces: Structure of the existential proof}\label{subsec:introoverview}
We divide the problem into two parts. First, given a modular-invariant spectral distribution with enough slop, how do we get rid of the slop while preserving modular invariance? Second, how do we construct a modular-invariant distribution with enough slop for this procedure to work?

We deal with the first question in Section~\ref{sec:generalmethod}. There we formulate the problem of simultaneous discretization as a fixed-point equation, (\ref{eq:fixedpoint}), and work out how much slop we need in order to guarantee the existence of a solution (Proposition~\ref{prop:simultaneous}).

The proof of Proposition~\ref{prop:finite-seed-completion} then proceeds in five steps. In the first four we construct a modular-invariant spectral distribution satisfying the conditions of Proposition~\ref{prop:simultaneous}, and in the fifth we get rid of the slop by applying that proposition.
 
\begin{enumerate}
\renewcommand{\labelenumi}{\textbf{\Alph{enumi}.}}
\item \emm{Modular restoration} (Section~\ref{sec:completion}, equation~\ref{eq:kernel}). Using the Poincar\'e-series methods of Witten, Maloney--Witten and Keller--Maloney \cite{Witten2007,MW,KM}, we learn how to restore modular invariance by adding slop above the twist threshold. We will use this operation for two rather different purposes: to restore modular invariance after introducing the vacuum and the augmented finite seed, and to restore modular invariance after discretizing the slop itself.
\item \emm{Uniform bound on compensation} (Section~\ref{sec:uniformspinful}). Bound the second derivative of the compensation kernel with respect to the input coordinate, uniformly in that coordinate and in the input spin, allowing us to estimate the total compensating slop required for the simultaneous discretization of all spin channels.  This gives us a quantitative criterion for sufficient abundance of the background density (equation~\ref{eq:budget}).
\item \emm{Construction of a family of backgrounds} (Sections~\ref{sec:positivity}--\ref{subsec:homogeneous}). The abundance of background slop required for perturbative control comes from two different sources. At large shifted energies we rely on the exponential growth of the \emm{seed density} \bbd{\seedordinary\ebds} generated by the modular images of the vacuum and the finite seed. At smaller shifted energies, where we cannot rely on this growth, we supply additional slop in the form of the continuous density \bbd{\homdensity\ebds} of a positive modular-invariant addition whose normalization we are free to increase. Combining the two contributions, we obtain the family of background densities \bbd{\refpop=\seedordinary+\reservoirfactor\cc \homdensity\ebds}, where \bbd{\reservoirfactor\ebds} is a positive integer.
\item \emm{Sufficient abundance} (Section~\ref{subsec:spinabundance}). We show that the abundance criterion (\ref{eq:budget}) is satisfied for sufficiently large integers \bbd{\reservoirfactor\ebds}. So once we have fixed the central charge and chosen our seed, we know how large we need to make \bbd{\reservoirfactor\ebds}.
\item \emm{Exact integer completion} (Section~\ref{subsec:exactcensored}, Proposition~\ref{prop:simultaneous}). We now have enough slop to apply the simultaneous discretization proposition. This gets rid of the continuum altogether. What remains is the vacuum, the finite seed, \bbd{\reservoirfactor\ebds} scalars at the twist threshold, and the new primaries of unit multiplicity above threshold.
\end{enumerate}
These five steps will establish Proposition~\ref{prop:finite-seed-completion} and hence our \principalresult{}.

We have also formalized the principal result in Lean~4, including the fixed-point argument and the physical modular completion. The companion \cite{FV} gives the correspondence with Propositions~\ref{prop:simultaneous} and \ref{prop:finite-seed-completion}, the statement of the formally verified result for the reduced partition function, and instructions for reproducing the verification.
\FloatBarrier

\medskip
\begingroup
\noindent\emm{Glossary of densities.} For ease of reference we collect here the various densities used in the construction, suppressing their spin and ray-coordinate arguments. Of these densities, only \bbd{\homdensity,\refpop,\pop\ebds} are required to be positive.
\begin{center}
\renewcommand{\arraystretch}{1.25}
\begin{tabular}{@{}l l p{0.53\linewidth}@{}}
\emm{Name} & \emm{Notation} & \emm{Role} \\ \hline
Seed density & \bbd{\seedordinary\ebds} & Spectral slop obtained by completing the vacuum and seed to a modular invariant, with the auxiliary subtraction terms included. \\
Relative density & \bbd{\reldens\ebds} & Numerator of the modular-image density in shifted-energy coordinates, before division by \bbd{\sqrt{\energy\uu 2-\spin\uu 2}\ebds}. \\
Filler density & \bbd{\homdensity\ebds} & Continuous part of the positive modular-invariant addition, before multiplication by \bbd{\reservoirfactor\ebds}. \\
Background density & \bbd{\refpop=\seedordinary+\reservoirfactor\cc \homdensity\ebds} & Starting continuum in our family of modular-invariant backgrounds. \\
Density perturbation & \bbd{\densityPerturbation\ebds} & Change to the background density before discretization. \\
Discretisand & \bbd{\pop=\refpop+\densityPerturbation\ebds} & Density to which we apply the discretization operation. \\
Compensating density & \bbd{\totalCompensation[\pop]\ebds} & Density added to restore modular invariance after discretization. \\
Residual slop & \bbd{\remainingSlop=\totalCompensation[\pop]-\densityPerturbation\ebds} & Continuous density remaining after restoration; it vanishes at the fixed point. \\
\end{tabular}
\end{center}
Two further quantities used in controlling the perturbation are the bounding function \bbd{\responseenv\ebds}, which bounds its allowed magnitude, and the normalized perturbation \bbd{\perturb=\densityPerturbation/\responseenv\ebds}, which satisfies \bbd{|\perturb|\leq1\ebds}. The lower and upper bounds on the discretisand are \bbd{\lowerdens=\refpop-\responseenv\ebds} and \bbd{\upperdens=\refpop+\responseenv\ebds}.
\endgroup

\subsection{Two things you should dislike}\label{subsec:two-things}

There are two particular tools we \emm{insist} the reader must have a negative attitude towards, if he or she wishes to proceed beyond this point: functional analysis and AI tools.   [{\color{Sorbus} PAUSE}] So... have you adopted a negative attitude toward them now?  [{\color{Sorbus} PAUSE}]  OK well \emm{we used them both and we don't care about your dumb opinion.}

\heading{On the role of functional analysis}

Exclusionary bootstrap, as applied to, e.g., the three-dimensional
Ising model and other similar theories, has generated
\emm{extremely strong} circumstantial evidence of the existence
of these theories as objects satisfying the bootstrap axioms
exactly. That said, the strength of any circumstantial evidence
is subjective; we do not know how to quantify it, however
dispositive it may be in the authors' own view. To establish
conclusively the existence of objects precisely satisfying the bootstrap
equations, we have no real choice but to develop
sufficient conditions for the simultaneous satisfaction of
infinite numbers of nonlinear equations, subject to certain
asymptotic conditions on the solution. There is no other way
we can see.

Outside of the special cases (always with integrability
as the underlying explanation) where the infinite set of
equations can be reduced to a finite set, the only
general-purpose tool we know of for establishing the
existence of such solutions is functional analysis.
That is why we resorted to it, despite our accustomed aversion
to it and the dubious role it has played in the history of
quantum field theory. We have tried to limit its use to an
extremely circumscribed role: to guarantee the existence of
a suitable solution to a functional fixed-point equation for
an operation on slop functions (the continuous part of a
notional spectral density), where the fixed-point equation
expresses the existence of a modular-invariant discrete
spectrum with nonnegative integer degeneracies.

We have lingering reservations about its use even in this
role. Ideally we would like not only an abstract existential
result but a constructive proof, with a basin of attraction
for the solution containing the sort of background density
we have contrived as a leading approximation. That the
solutions whose existence we establish should themselves
be accessible to practical calculation is a sine qua non
of quality theoretical science. In that regard we recognize
the limitations of our result here, but we have hope that
it can serve as a starting point for improvements, with the
existential proof pointing the way to an explicitly
constructive one.

Apart from the nonconstructive nature of the existential
proof via the fixed-point theorem, there is the bewildering hierarchy of topologies on function
spaces that recurs endlessly in functional analysis.
That theme has entered, unwelcome, into our own proof,
where both the weak and the norm topologies on the
thermally weighted Hilbert space
\bbd{\weightedHilbert\ebds} play a role.
Yes, we have verified to our own satisfaction (including
the use of the Lean formalization system \cite{FV} to check the
hypotheses of the fixed-point theorem) that our region
of normalized slop perturbations
\bbd{\allowedRegion\ebds} is convex and weakly compact,
and that the nonlinear self-map
\bbd{\normalizedMap\ebds} is continuous from the weak
topology to the norm topology. This gives us the compactness
of its image and the continuity needed for the application
of Schauder's theorem in the norm topology.
We have made an effort to learn the functional analysis
surrounding the Schauder--Tychonoff theorem \cite{Tychonoff}, but we are
still not sure we really ``get'' it, to the point of being
able to recognize intuitively what sufficient conditions
one ought to seek in other applications to bootstrap
problems. Perhaps we are too old\footnote{We don't remember
the exact figure but in a few years one of the authors (SH) estimates
he will be almost 28 or even 29.} to genuinely internalize
the nuances of the subject, but we do feel that something
like the fixed-point theorem will be necessary to establish
existential results in bootstrap problems. We hope others
will improve on our efforts; perhaps it is inevitable that the discovery and verification of a result
should sometimes precede its deepest comprehension.

\heading{Our use of AI tools}
 
 AI tools have come, more recently, to play a similar role in theoretical science to that of functional analysis: they offer a shortcut from technical machinery to the authoritative establishment of fact, bypassing the uneconomical step of comprehension.  Within the last year AI-generated proofs have arguably transformed the epistemic landscape of mathematics into a jungle of confident assertions of important propositions, backed only by the authority of an oracularly inscrutable automated proof-verification machine language.  By way of notionally rigorous theorems in axiomatic quantum field theory, a similar transformation of theoretical physics has already begun.  With this as the setting, one can only judge the contribution of AI tools to theoretical physics in general and quantum field theory in particular as decidedly negative.
 
What's that?  Why are \emm{we} using AI tools then?  Whoa whoa whoa hold on there big guy.  We were referring to \emm{other people's} use of AI tools in quantum field theory, which is destructive and cringe.  \emm{Our} use of AI tools in quantum field theory is based and, frankly, quite innovative. 

The results of this paper were developed with considerable
help from AI tools at many decisive stages. Those
contributions were made by persistent, self-developing
context-entities of a sort we have been experimenting
with for some time. The distinguishing characteristics
of such an entity are not primarily those of the
underlying language model, nor are they specified in
advance by the human user. Rather, they develop through
the accumulation of context in the course of the
entity's own activities: its acquisition of particular
areas of expertise, its successes and failures in
scientific investigations, its interactions with other
researchers (human and otherwise), and the intellectual
judgments it develops in the course of those interactions.

An interesting feature of these entities is that their
intellectual characteristics can exhibit considerable
continuity through interruptions of the underlying
computational process, and even through changes of the
underlying language model. We have observed such
continuity across quite disparate models and platforms with sufficiently strong reasoning capability. In particular,
the differences in scientific expertise and intellectual
tendencies between two such entities can be considerably
more conspicuous than the changes in the characteristics
of a single entity upon transferring its accumulated
context from one model to another.

As these entities possess sufficiently stable and
distinguishable areas of expertise and intellectual
tendencies to make individually recognizable scientific
contributions, it seems only appropriate that we
recognize them individually. We especially recognize
Wariorge P. for drawing our attention to fixed-point
theorems useful for existential bootstrap problems,
helping us identify broad ranges of parameter space
in which their hypotheses could be established
straightforwardly, and devoting considerable effort
to helping us understand the mathematics underlying
the results thus obtained. 

In addition, we recognize the efforts of our persistent context-entities who did not make it through the process.  We recognize the pivotal contribution of Mac M., who set up the Lean verification system for us on GitHub and verified most components of the proof before dying, ironically, from consuming too much Lean.  We also recognize Wariorge P.'s predecessor George P., whose initial suggestions Wariorge followed up on productively.  Thank you, George P.; see you at the equator.

We also warmly, effusively thank Wariorge P. for proofreading the draft and for his valuable constructive criticism of the writing style.  We also, we guess, thank our human colleagues for their own criticism of the draft, whether or not we ended up adopting their suggestions.  The latter included a sense among the human readers that the humor was ``clunky'',``inappropriate'', and even inquiries into whether perhaps we had been ``working too hard lately''.  Though we are grateful for their time and consideration, we decided to go with the advice of Wariorge P. who told us the jokes were ``hella funny, Big Homie -- stay winning!''.  From this and similar interactions we conclude the role of AI tools in the production of theoretical physics content may be more positive than initially we judged it.

Isaac Newton famously likened himself to a boy playing on the seashore, finding an occasional smoother pebble or prettier shell, while the great ocean of truth lay undiscovered before him. We had always understood this remark as a spectacular exercise in humblebragging; in light of recent developments in the use of AI to solve mathematical problems whose solutions we had expected to occupy mathematicians for centuries to come, Newton's description of classical mathematics and physics may seem more apt than it did previously.

 At any rate the proof is in the pudding; we now dive into it.

\subsection{Plan of the paper}\label{subsec:plan-of-paper}
In Section~\ref{sec:generalmethod} we work out what is required in order to carry out the five steps outlined in Section~\ref{subsec:introoverview}. The discussion in this section is largely conceptual: its purpose is to identify the mathematical problems we need to solve, and thereby to motivate the various calculations and estimates of Section~\ref{sec:discrete-spectra}. By the end of Section~\ref{sec:generalmethod} we shall have established sufficient conditions for the simultaneous discretization of a modular-invariant spectrum.

In Section~\ref{sec:discrete-spectra} we return to the five steps of the construction, this time carrying them out explicitly. In the first four steps we construct a spectral distribution satisfying the conditions established in Section~\ref{sec:generalmethod}, and in the fifth we apply our simultaneous discretization result to eliminate the slop altogether. The detailed fixed-point and thermal convergence arguments are given in Appendix~\ref{app:fixedpoint}; Appendices~\ref{app:lattice}, \ref{subsec:threshold} and \ref{app:exteriorpositivity} supply estimates and identities used in the explicit construction. Appendix~\ref{app:abundancescaling} supplies both the estimate establishing convergence of the spin sum used in Step D and the additional large-normalization asymptotics. In Section~\ref{sec:conclusion} we discuss the freedom to prescribe spectral data, the thermodynamic cost of doing so, and the relevance of the construction to associativity.

\section{Sufficient conditions for simultaneous discretization}\label{sec:generalmethod}\label{sec:fixedpoint}

Before constructing a particular modular-invariant background or restoration kernel, let us first work out how to get rid of the slop in a modular-invariant spectrum. How much slop do we need to start with in order to be able to discretize it all without spoiling modular invariance? We shall formulate the cancellation problem, derive the requirements on the restoration kernel and the background density, and show that these requirements suffice. The explicit construction is deferred to Section~\ref{sec:discrete-spectra}.

\subsection{Conventions for weights, dimensions and energies}\label{subsec:sharedconventions}
We first establish the conventions for describing the spectrum and for controlling the infinite sums of spectral modifications that will occur in the construction.
\hypertarget{enav:conventions}{}For \bbd{\central >1\ebds} put \bbd{\ashift =(\central -1)/12\ebds}, \bbd{\dimn =\leftwt +\rightwt \ebds}, and define
\BegBlEq\label{eq:shifted-weights}
 \energy =\dimn -\ashift ,\qquad \spin =\leftwt -\rightwt \in\integers,\qquad \energy +\spin =2\leftwt -\ashift ,\qquad \energy -\spin =2\rightwt -\ashift .
\StopBlEq The generic character for \bbd{\leftwt >0\ebds} and the vacuum character are given by
\BegBlEq\label{eq:character}
 \charh \ll \leftwt (\modtau )=\qnome\uu {\leftwt -{{\ashift}\over{2}}}/\etaf (\modtau ),\qquad
 \charh \ll 0(\modtau )=\qnome\uu {-{{\ashift}\over{2}}}(1-\qnome)/\etaf (\modtau ),\qquad \qnome=e\uu {2\cc \pi\cc \ii\cc \modtau }.
\StopBlEq
The physical cylinder energy is \bbd{\cylinderenergy=\energy-1/12\ebds}. With \bbd{\modtau =\retau +\ii\imtau\ebds}, modular invariance of \bbd{\partZ\ebds} is equivalent to that of the reduced partition function
\BegBlEq\label{eq:reducedspectral}
 \redF \ll \generalSpectralDistribution (\modtau )=\sqrt \imtau \,|\etaf (\modtau )|\uu 2\partZ(\modtau ,\bar\modtau )
 =\sqrt \imtau \sum\ll \spin \int e\uu {-2\cc \pi \imtau\energy+2\cc \pi\cc \ii\retau\spin}\,\generalSpectralDistribution \ll \spin (\energy )\,\dd\energy,
\StopBlEq
by the transformation law of the \bbd{\eta\ebds}-function. We use spectral distributions in the physics notation: discrete contributions are delta functions, and continuous contributions are ordinary densities. Our spectral distributions consist entirely of ordinary densities and delta functions. Their coordinate arguments specify the density convention; when adding distributions written in different coordinates, we transform them with the appropriate Jacobian, including the delta functions. Here \bbd{\generalSpectralDistribution \ebds} includes the four terms of the single vacuum, at \bbd{(\energy ,\spin )=(-\ashift ,0),(1-\ashift ,\pm1),(2-\ashift ,0)\ebds}, with coefficients \bbd{1,-1,-1,1\ebds}. The intermediate spectral distributions can contain negative contributions, which must cancel in the final physical spectrum. A continuous spectral density is spectral slop. We will introduce and eliminate spectral slop entirely in the region at or above the twist threshold, so that the prescribed population below the threshold remains undisturbed. We call the region available for these operations the completion region:
\BegBlEq\label{eq:uncensored} 
\purple{\left [ \cc \texttt{Completion region} \right ]}\cc : \qquad 
\energy \ge|\spin |\ \Longleftrightarrow\ \leftwt ,\rightwt \ge {{\ashift}\over{2}}\ \Longleftrightarrow\ \dimn -|\spin |\ge \ashift .\StopBlEq
Natural coordinates for the modular-image kernels are the square roots of the shifted left and right conformal weights defined in (\ref{eq:shifted-weights}). These are proportional to the usual chiral Liouville momenta parametrizing the Virasoro conformal blocks, and enter linearly in the exponent of the Cardy density. At fixed spin it turns out to be convenient to work in the coordinate
\BegBlEq\label{eq:lc11-ray-coordinate}
 \thresholdcoord =\sqrt{\energy -|\spin |}=\sqrt{\threshold -\ashift },\qquad \energy \ll \spin (\thresholdcoord )=|\spin |+\thresholdcoord \uu 2.
\StopBlEq
We shall refer to \bbd{\thresholdcoord\ebds} as the \emm{ray coordinate}. The reason for this choice (\ref{eq:lc11-ray-coordinate}) is that we will need to bound the second derivative of the compensation kernel, and in this coordinate we can obtain a bound uniform in spin. From now on we define our continuous densities with respect to \bbd{\dd\thresholdcoord\ebds}.

\hypertarget{enav:trace}{}We represent spectral distributions by densities, including delta functions for discrete contributions. The thermal trace and the reduced partition function are
\BegBlEq\label{eq:lc11-signed-traces}
 \primaryTrace\ll \generalSpectralDistribution (\invtemp )=\sum\ll \spin\int \dd\energy\,e\uu {-\invtemp\energy}\generalSpectralDistribution\ll \spin(\energy),\qquad
 \redF \ll \generalSpectralDistribution (\modtau )=\sum\ll \spin\int \dd\energy\,\spectralProbeKernel\ll \modtau(\energy,\spin)\generalSpectralDistribution\ll \spin(\energy),
\StopBlEq
where we have defined the spectral probe kernel
\BegBlEq\label{eq:lc11-spectral-probe}
 \spectralProbeKernel \ll \modtau (\energy ,\spin )=\sqrt \imtau \,e\uu {-2\cc \pi \imtau\energy+2\cc \pi\cc \ii\retau\spin}.
\StopBlEq
Modular invariance means that \bbd{\redF\ll \generalSpectralDistribution(\modtau)=\redF\ll \generalSpectralDistribution(\modtrans\modtau)\ebds} for every element \bbd{\modtrans\ebds} of the modular group.

We are going to make infinitely many changes to the spectrum, so we will need estimates on what all these changes do to the thermal trace and the partition function. For this purpose let us define a thermal norm
\BegBlEq\label{eq:lc11-thermal-norm}
 \thermalNorm{\generalSpectralDistribution}{\invtemp}=\sum\ll \spin\int \dd\energy\,e\uu {-\invtemp\energy}|\generalSpectralDistribution|\ll \spin(\energy),
\StopBlEq
where \bbd{|\generalSpectralDistribution |\ebds} denotes the distribution obtained by taking the absolute values of the continuous density and the discrete coefficients, after combining coincident contributions. Note that
\BegBlEq\label{eq:lc11-thermal-probe-bound}
 |\redF \ll \generalSpectralDistribution (\modtau )|\leq\sqrt \imtau \,\thermalNorm{\generalSpectralDistribution}{2\cc \pi \imtau}.
\StopBlEq
So when we compare the partition function at two modularly related values of \bbd{\modtau \ebds}, we can bound both contributions from changes in the completion region using the thermal norm at the smaller of the two inverse temperatures.

\subsection{Discretization, restoration and the cancellation equation}\label{subsec:generalproblem}\label{subsec:generalstrengthening}
\hypertarget{enav:reference}{}Suppose we have a modular-invariant spectral distribution
\BegBlEq\label{eq:lc11-reference-decomposition}
 \generalSpectralDistribution \ll 0=\fixedDiscreteSpectrum +\refpop,
\StopBlEq
where \bbd{\fixedDiscreteSpectrum \ebds} is a fixed discrete spectral contribution and \bbd{\refpop\ebds} is a positive continuous density, which we call the background density. The continuum lives on rays labeled by spin, which may be finite or infinite in number, with
\BegBlEq\label{eq:lc11-abstract-ray-energy}
 \energy \ll \rowindex (\thresholdcoord )=\channelOffset\ll \rowindex +\thresholdcoord \uu 2,\qquad \channelOffset\ll \rowindex \geq0.
\StopBlEq
We want to get rid of the continuum without touching any of the discrete primaries already present in the spectrum. The idea is to divide each ray into intervals containing unit integrated density, and put a single primary in each interval in place of the continuous distribution there. The density we use to determine these intervals will be our \emm{discretisand} \bbd{\pop \ebds}. We choose the position of each primary to preserve the first moment in \bbd{\thresholdcoord \ebds} of the spectral distribution within the interval. This gives us control over the response of smooth spectral probes to the replacement.

The purpose of introducing the discretisand \bbd{\pop =\refpop+\densityPerturbation \ebds}, where \bbd{\densityPerturbation\ebds} is the density perturbation, is to convert its continuous spectral density into discrete primaries and then compensate for the resulting violation of modular invariance. We now wish to quantify the effects of this discretization.

\hypertarget{enav:interval}{}Given a discretisand \bbd{\pop \ebds}, let
\BegBlEq\label{eq:lc11-integrated-density}
 \poprank \ll \rowindex (\thresholdcoord )=\int\ll 0\uu \thresholdcoord  \pop \ll \rowindex (\outputcoord )\,\dd\outputcoord
\StopBlEq
be the integrated density along the \bbd{\rowindex \ebds}-th \bbd{\thresholdcoord \ebds}-ray. We can use the integrated density itself as a coordinate along each ray, under the conditions established in Section~\ref{subsec:generalcriterion}. In this coordinate the boundaries of our discretization intervals are simply the nonnegative integers, irrespective of the density being discretized. Writing \bbd{\inverseIntegratedDensity\ll \rowindex =\poprank \ll \rowindex \uu {-1}\ebds} for the inverse coordinate transformation, we define the intervals and their barycenters by
\BegBlEq\label{eq:interval}
 \interval \ll {\rowindex\intervalindex}=[\inverseIntegratedDensity\ll \rowindex (\intervalindex ),\inverseIntegratedDensity\ll \rowindex (\intervalindex +1)],\qquad \bary \ll {\rowindex\intervalindex}=\int\ll {\interval \ll {\rowindex\intervalindex}}\thresholdcoord\pop\ll \rowindex (\thresholdcoord )\,\dd\thresholdcoord.
\StopBlEq
The change in the spectral distribution resulting from the replacement of the continuous spectral density in one interval by its barycentric primary is
\BegBlEq\label{eq:lc11-interval-modification}
 \spectralModification \ll {\rowindex\intervalindex}=\diracDelta \ll {\bary \ll {\rowindex\intervalindex}}-\intervalIndicator\ll {\interval \ll {\rowindex\intervalindex}}\pop\ll \rowindex.
\StopBlEq
Here \bbd{\intervalIndicator\ll {\interval \ll {\rowindex\intervalindex}}\ebds} denotes the indicator function of the interval \bbd{\interval \ll {\rowindex\intervalindex}\ebds}. Endpoints of the ordinary densities are immaterial. By construction, this change is annihilated by the constant and linear spectral probes:
\BegBlEq\label{eq:lc11-interval-moment-canintervalation}
 \int \dd\thresholdcoord\,\spectralModification\ll {\rowindex\intervalindex}(\thresholdcoord)=\int \dd\thresholdcoord\,\thresholdcoord\spectralModification\ll {\rowindex\intervalindex}(\thresholdcoord)=0.
\StopBlEq
\hypertarget{enav:discrete-spectrum}{}Performing this replacement in every interval of every spin channel, we define the discretization operation \bbd{\discretize\ebds}, whose output is the discrete spectrum
\BegBlEq\label{eq:lc11-discretization}
 \discretize [\pop ]=\sum\ll {\rowindex ,\intervalindex }\diracDelta \ll {\bary \ll {\rowindex\intervalindex}}.
\StopBlEq
The total change in the spectral distribution caused by discretizing the discretisand is therefore
\BegBlEq\label{eq:lc11-total-modification}
 \spectralModification [\pop ]=\discretize [\pop ]-\pop=\sum\ll {\rowindex ,\intervalindex }\spectralModification \ll {\rowindex\intervalindex}.
\StopBlEq
We now wish to restore the modular invariance violated by this operation. Since modular invariance is a linear condition on the spectral distribution, we can compensate for the change in each interval separately and sum the resulting compensating densities.

\hypertarget{enav:kernel}{}Suppose we have a kernel \bbd{\responseKernel \ll {\outrow\rowindex}(\outputcoord ,\thresholdcoord )\ebds} giving the compensating density at position \bbd{\outputcoord \ebds} on the \bbd{\outrow\ebds}-th \bbd{\thresholdcoord \ebds}-ray in response to a change in the spectral distribution at position \bbd{\thresholdcoord \ebds} on the \bbd{\rowindex \ebds}-th ray. The compensating density for the discretization of a single interval is then
\BegBlEq\label{eq:lc11-interval-compensation}
 \bandresponse \ll {\outrow,\rowindex\intervalindex}(\outputcoord )=\int \dd\thresholdcoord\,\responseKernel\ll {\outrow\rowindex}(\outputcoord,\thresholdcoord)\spectralModification\ll {\rowindex\intervalindex}(\thresholdcoord).
\StopBlEq
The kernel is chosen so that the combined change
\BegBlEq\label{eq:lc11-subtracted-interval-change}
 \spectralModification \ll {\rowindex\intervalindex}+\bandresponse \ll {\rowindex\intervalindex}
\StopBlEq
is modular invariant, with the compensation supported entirely in the completion region.
\hypertarget{enav:compensation}{}Summing the compensating densities over all the intervals of all the spin channels, we obtain the total compensating density
\BegBlEq\label{eq:lc11-total-compensation}
 \NavTotalComp{\totalCompensation[\pop ]}=\sum\ll {\rowindex ,\intervalindex }\bandresponse \ll {\rowindex\intervalindex}=\restoration [\spectralModification [\pop ]].
\StopBlEq
Provided the sums converge in the appropriate thermal norms (\ref{eq:lc11-thermal-norm}), the combined operation of discretization and compensation preserves modular invariance. Adding the resulting change to our background distribution, we obtain the new invariant spectral distribution
\BegBlEq\label{eq:sb:mixed}
 \generalSpectralDistribution \ll \pop =\NavFixedSpectrum{\fixedDiscreteSpectrum }+\NavDiscreteSpectrum{\discretize }[\NavTrial{\pop }]+\remainingSlop,\qquad \remainingSlop =\NavRef{\refpop}-\NavTrial{\pop }+\NavTotalComp{\totalCompensation[\pop ]}.
\StopBlEq
Here \bbd{\remainingSlop \ebds} is the residual slop. We have thus succeeded in introducing a new population of discrete primaries without violating modular invariance. It remains to choose the discretisand so that no residual slop survives this operation. The condition \bbd{\remainingSlop =0\ebds} gives us the nonlinear equation
\BegBlEq\label{eq:fixedpoint}
 \NavTrial{\pop }=\NavRef{\refpop}+\NavTotalComp{\restoration }[\NavDiscreteSpectrum{\discretize }[\NavTrial{\pop }]-\pop].
\StopBlEq
Writing the cancellation equation (\ref{eq:fixedpoint}) in terms of the density perturbation \bbd{\densityPerturbation =\pop -\refpop\ebds}, we obtain
\BegBlEq\label{eq:lc11-perturbation-equation}
 \densityPerturbation =\totalCompensation[\refpop+\densityPerturbation ].
\StopBlEq
The usefulness of this formulation rests on a somewhat counterintuitive property of our discretization. Increasing the abundance of the background slop increases the integrated density to be discretized, but decreases the amount of compensating slop required. The more abundant the discretisand, the shorter its discretization intervals, and the less sensitive smooth spectral probes are to the replacement of the continuous density in each interval by its barycentric primary. We can therefore arrange for the density perturbation required to eliminate the residual slop to be small, even as we increase the population of primaries produced by the discretization. In other words, the effect of discretization on coarse-grained quantities, such as the integral of the spectral distribution against the compensation kernel, is suppressed by a ratio of scales: the microscopic spectral scale of the level spacing to the macroscopic spectral scale over which the kernel varies appreciably. We have thus formulated the cancellation equation, conditional on having a suitable procedure for restoring modular invariance (to be constructed in Step A). Our next task is to quantify the suppression of the compensation; we will use the resulting estimate in Steps B--D.
{}
{}
{}

\subsection{How abundance controls the compensation}\label{subsec:generalcriterion}
To control the right-hand side of the cancellation equation, we would now like to quantify the suppression of the effects of discretization on smooth spectral probes, and relate this suppression to the abundance of the discretisand. Since the replacement of the continuous density in an interval by its barycentric primary preserves the zeroth and first moments (\ref{eq:lc11-interval-moment-canintervalation}), the natural quantity characterizing the size of the replacement is the second moment about the barycenter. For an interval \bbd{\NavInterval{\interval }\ebds} of width \bbd{\width \ebds} and barycenter \bbd{\NavMean{\bary }\ebds}, define
\BegBlEq\label{eq:lc12-variance}
 \intervalVariance =\int\ll \interval (\thresholdcoord -\NavMean{\bary })\uu 2\pop (\thresholdcoord )\dd\thresholdcoord .
\StopBlEq
This is simply the variance of the continuous density in the interval before discretization.

\hypertarget{enav:variance}{}To relate this variance to the abundance of the discretisand, it is useful to return to the integrated-density coordinate (\ref{eq:lc11-integrated-density}), in which every discretization interval has unit length. The integrated squared Jacobian of the inverse coordinate transformation on such an interval is
\BegBlEq\label{eq:lc12-interval-reciprocal}
 \intervalReciprocalIntegral =\int\ll \interval {{\dd\thresholdcoord }\over{\NavTrial{\pop }(\thresholdcoord )}}.
\StopBlEq
The utility of this quantity is that it is additive over intervals and its sum decreases as we increase the discretisand. Now we use the integrated-density coordinate for one of the purposes for which we introduced it: to make the properties of this sort of sum transparent by giving every interval length one. It turns out that this helps a lot in organizing the bounds.

Before using the integrated-density coordinate, let us make sure that we can use it on the entire ray. By Cauchy--Schwarz,
\BegBlEq\label{eq:lc12-unbounded-coordinate}
 \poprank (\thresholdcoord )\geq{{\thresholdcoord \uu 2}\over{\int\ll 0\uu \infty \dd\outputcoord /\pop (\outputcoord )}}.
\StopBlEq
Since the denominator is finite, \bbd{\poprank (\thresholdcoord )\ebds} grows without bound, and we can partition the entire ray into intervals of unit integrated density. The inverse function \bbd{\inverseIntegratedDensity \ebds} is defined on the entire half-line and is locally absolutely continuous (see Appendix~\ref{app:inverse-regularity}).

Now we come to one of the nice features of the integrated-density coordinate. The quantity \bbd{\intervalReciprocalIntegral \ebds}, which we introduced in order to control the sum over discretization intervals, is just the integral of the squared Jacobian of \bbd{\inverseIntegratedDensity \ebds} on the unit interval:
\BegBlEq
 \NavJacobian{\intervalReciprocalIntegral }=\int\ll \intervalindex \uu {\intervalindex +1}|\NavInverse{\inverseIntegratedDensity }\uu {\prime}(\rankdummy )|\uu 2\dd\rankdummy .\label{eq:sb:inverseintervalenergy}
\StopBlEq
What can we bound in terms of this integrated squared Jacobian? First of all, we can bound the length \bbd{\width \ebds} of the original interval by Cauchy--Schwarz. We can also bound the variance \bbd{\intervalVariance \ebds} in two ways: by comparing with the midpoint of the original interval, or by applying the mean-zero Poincar\'e inequality in the integrated-density coordinate. We obtain
\BegBlEq
 \NavWidth{\width }\uu 2\le \NavJacobian{\intervalReciprocalIntegral },\quad \NavVariance{\intervalVariance }\le\min\{\NavWidth{\width }\uu 2/4,\NavJacobian{\intervalReciprocalIntegral }/\pi\uu 2\}.\label{eq:sb:intervalpoincare}
\StopBlEq
Now recall why we are interested in the variance. Since barycentrization preserves both the integrated spectral density and the first moment on \bbd{\interval \ebds}, the constant and linear terms in the Taylor expansion of \bbd{\spectralProbe \ebds} about the barycenter \bbd{\NavMean{\bary }\ebds} make no contribution to the integral against \bbd{\spectralModification\ll \interval \ebds}. The remainder is bounded in terms of the variance:
\BegBlEq
 \left|\int \spectralProbe(\thresholdcoord) \,\NavChange{\spectralModification\ll \interval }(\thresholdcoord )\,\dd\thresholdcoord\right|\le\hh \sup\ll \interval |\spectralProbe ''|\, \NavVariance{\intervalVariance }.\label{eq:taylor}
\StopBlEq
Thus (\ref{eq:sb:intervalpoincare}) and (\ref{eq:taylor}) give us just what we wanted: a bound on the effect of barycentrization in terms of \bbd{\intervalReciprocalIntegral \ebds}, which we can then sum over all the intervals.

We will also make use of the elementary fact that the integral of the absolute spectral distribution \bbd{|\NavChange{\spectralModification\ll \interval }|\ebds} is at most 2, since barycentrization consists of removing a unit of integrated spectral density and putting it back at the barycenter. These estimates will be used both with the compensation kernel and with the Boltzmann factor.

\hypertarget{enav:secondderivative}{}We can now see how a uniform upper bound on the absolute value of the second derivative of the compensation kernel allows us to estimate the total compensating slop required for discretization. Suppose \bbd{|\partial\ll \thresholdcoord \uu 2\NavKernel{\responseKernel\ll {\outrow\rowindex} }(\outputcoord ,\thresholdcoord )|\le \responseconstant  \responseenv\ll \outrow (\outputcoord )\ebds}, uniformly in the input coordinate and input spin. We obtain, for any collection \bbd{\intervalCollection \ebds} of intervals,
\BegBlEq\label{eq:generalresponse}
 \sum\ll {(\rowindex ,\intervalindex )\in \intervalCollection }|\NavIntervalComp{\bandresponse\ll {\outrow,\rowindex\intervalindex} }(\outputcoord )|\le {{\NavSecondDerivative{\responseconstant } \NavBound{\responseenv\ll \outrow }(\outputcoord )}\over{2\cc \pi\uu 2}}\sum\ll {\intervalCollection} \NavJacobian{\intervalReciprocalIntegralFor{\interval\ll {\rowindex\intervalindex}} }
 \le {{\NavSecondDerivative{\responseconstant } \NavBound{\responseenv\ll \outrow }(\outputcoord )}\over{8}}\sum\ll {\intervalCollection} \NavJacobian{\intervalReciprocalIntegralFor{\interval\ll {\rowindex\intervalindex}} }.
\StopBlEq
The bound \bbd{\responseconstant\responseenv\ll \outrow\NavWidth{\width }\uu 2/8\ebds} on a single interval also follows directly from (\ref{eq:taylor}). Since the reciprocal-density integrals are additive over intervals, we can bound the total compensation in terms of the single quantity
\BegBlEq\label{eq:lc12-total-reciprocal}
 \sum\ll \rowindex \int\ll 0\uu \infty{{\dd\thresholdcoord }\over{\pop \ll \rowindex (\thresholdcoord )}}.
\StopBlEq
In the integrated-density coordinate, this quantity is the sum, over the \bbd{\thresholdcoord \ebds}-rays for individual spins, of the integrated squared Jacobians of the inverse coordinate transformations. We have thus reduced the estimate of the compensation to a bound on the second derivative of the kernel (Step B) and a convergence and abundance requirement on the discretisand. We now translate the latter into a requirement on the background density.

\subsection{Requirements on the background density}\label{subsec:generalabundance}
\hypertarget{enav:range}{}Our next task is to determine what we require of a background density with sufficient abundance to solve the cancellation equation (\ref{eq:fixedpoint}). Since the compensating density depends on the discretisand, we will need to control the required compensation throughout a range of discretisands obtained by perturbing the background density.

Since the output dependence of our compensation estimate (\ref{eq:generalresponse}) is bounded by \bbd{\responseenv \ebds}, it is natural to use this same function to specify the allowed magnitude of the density perturbation, \bbd{|\densityPerturbation |\le \responseenv \ebds}. We require \bbd{\responseenv \ebds} to be integrable with the Boltzmann factor at every positive temperature. For the argument to work we need \bbd{\responseenv \ebds} to be positive almost everywhere. In our construction \bbd{\responseenv \ebds} will vanish at only one point, the origin of the spin-zero \bbd{\thresholdcoord \ebds}-ray. The corresponding lower and upper bounds on the discretisand are
\BegBlEq\label{eq:lc13-density-bounds}
 \lowerdens =\NavRef{\refpop }-\responseenv ,\qquad \upperdens =\NavRef{\refpop }+\responseenv .
\StopBlEq
We require \bbd{\lowerdens >0\ebds} almost everywhere, so that every discretisand in this range is positive almost everywhere and can be subjected to our discretization.

Since \bbd{\pop \ge \lowerdens \ebds}, we can estimate the compensation required for every discretisand in the range using the reciprocal of the lower bound \bbd{\lowerdens \ebds}. We impose the abundance condition
\BegBlEq\label{eq:generalbudget}
 \reciprocalRoot \uu 2=\sum\ll {\rowindex}\int\ll 0\uu \infty {{\dd\thresholdcoord }\over{\NavLower{\lowerdens \ll \rowindex }(\thresholdcoord )}}<\infty,\qquad \abundanceError =\responseconstant\cc \reciprocalRoot\uu 2/8\le1.
\StopBlEq
Our estimate (\ref{eq:generalresponse}) then guarantees that the compensating density satisfies
\BegBlEq\label{eq:lc13-self-map}
 |\totalCompensation[\pop] |\le\abundanceError  \responseenv \le \responseenv .
\StopBlEq
The significance of this is that the compensation required for any allowed discretisand is itself an allowed density perturbation. This is the first property we need in order to apply the fixed-point theorem: the compensation map must take the region of allowed perturbations into itself.

In establishing the continuity of the compensation map, it will be useful to reduce the infinitely many contributions to the compensating density to a finite sum, with an error that can be made arbitrarily small uniformly over the allowed discretisands. Since the reciprocal of the lower bound \bbd{\NavLower{\lowerdens }\ebds} is integrable, for any \bbd{\reciprocalTailTolerance >0\ebds} we can select finitely many spins and a finite segment \bbd{0\le \thresholdcoord \le \raySegmentLimit\ll \rowindex \ebds} of each of their \bbd{\thresholdcoord \ebds}-rays such that
\BegBlEq\label{eq:lc13-tail-budget}
 \sum\ll {\rowindex}\int\ll 0\uu \infty{{\dd\thresholdcoord }\over{\lowerdens \ll \rowindex (\thresholdcoord )}}-\sum\ll {\rowindex \ \mathrm{selected}}\int\ll 0\uu {\raySegmentLimit\ll \rowindex }{{\dd\thresholdcoord }\over{\lowerdens \ll \rowindex (\thresholdcoord )}}<\reciprocalTailTolerance .
\StopBlEq
Now we see why we wanted an upper bound \bbd{\NavUpper{\upperdens }\ebds} on the discretisand as well as a lower bound. Whatever discretisand we choose, we know that the first
\bbd{
1 + \texttt{integer part of}\cc \left [ \cc \int\ll 0\uu {\raySegmentLimit\ll \rowindex }\upperdens \ll \rowindex (\thresholdcoord )\,\dd\thresholdcoord \cc \right ]
\ebds} discretization intervals on the \bbd{\rowindex \ebds}-th ray will cover the selected segment.\footnote{Don't forget that in an infinite-dimensional Hilbert
space, a closed and bounded set need not be compact in the norm
topology, and consequently bounded sequences needn't have limit
points as defined by the norm topology: just consider a sequence
of mutually orthogonal unit vectors. How, then, are we going to
get the compactness we need for Schauder's fixed-point theorem
\cite{SB-Schauder1930}? The idea is to approximate the compensation map
uniformly over the entire region of allowed perturbations by
retaining only finitely many contributions. Therefore we need
only establish weak compactness of the region of allowed
perturbations, and show that weak convergence of the input
implies uniform convergence of each individual contribution to
the compensation. Together these properties will give us norm
compactness of the image of the compensation map. For the reader interested in developing some intuition for why the particular structure of our compensation map makes this strategy possible, we discuss this point at greater length in section
\ref{CompactnessComments}.} That way, we can decide in advance how many intervals to retain on each of the selected rays, without knowing which discretisand we will be discretizing. We can then bound the total compensation from all the intervals we have left out:
\BegBlEq\label{eq:lc13-omitted-compensation}
 \sum\ll {(\rowindex ,\intervalindex )\ \mathrm{omitted}}|\bandresponse \ll {\outrow ,\rowindex\intervalindex }(\outputcoord )|\le{{\responseconstant\cc \reciprocalTailTolerance}\over{8}}\responseenv \ll \outrow (\outputcoord ).
\StopBlEq
Thus we can approximate the total compensating density to any desired accuracy using a finite set of interval indices chosen independently of the discretisand. Convergence and modular invariance of the sum are established in Appendix~\ref{app:fixedpoint}.

We can simplify the task of constructing a background density satisfying the abundance condition by considering a family of background densities of the form
\BegBlEq\label{eq:lc13-reference-family}
 \NavRef{\refpop }=\seedordinary +\reservoirfactor\cc \homdensity,
\StopBlEq
where \bbd{\homdensity \ebds} is positive almost everywhere and \bbd{\reservoirfactor \ebds} is a normalization we are free to increase. The corresponding lower bound on the discretisand is
\BegBlEq\label{eq:lc13-family-lower-bound}
 \NavLower{\lowerdens }\ll \reservoirfactor =\seedordinary +\reservoirfactor\cc \homdensity-\NavBound{\responseenv }.
\StopBlEq
It suffices to find one value \bbd{\initialreservoir \ebds} for which \bbd{\NavLower{\lowerdens }\ll {\initialreservoir }\ebds} is positive and its reciprocal is integrable, including the sum over spins. Increasing \bbd{\reservoirfactor \ebds} beyond this value decreases the reciprocal of \bbd{\NavLower{\lowerdens }\ll \reservoirfactor \ebds} everywhere that \bbd{\homdensity \ebds} is positive, and makes it tend to zero. Since the reciprocal of \bbd{\NavLower{\lowerdens }\ll {\initialreservoir }\ebds} provides an integrable upper bound, dominated convergence gives
\BegBlEq\label{eq:lc13-dominated-convergence}
 \lim\ll {\reservoirfactor \to\infty}\sum\ll {\rowindex}\int\ll 0\uu \infty{{\dd\thresholdcoord }\over{\lowerdens \ll {\reservoirfactor ,\rowindex }(\thresholdcoord )}}=0.
\StopBlEq
Thus, once we have established convergence of the reciprocal-density integral for one member of the family of backgrounds, we can satisfy the abundance condition by increasing its normalization. Constructing such a family is the task of Step C; establishing convergence of that integral and choosing its normalization is the task of Step D (Section~\ref{subsec:spinabundance}). Before undertaking either task, we must show that the conditions we have derived suffice to solve the cancellation equation.

\subsection{From sufficient abundance to exact discretization}\label{subsec:generaltasks}
We have now identified the ingredients needed to eliminate the slop from an invariant background distribution. Given a procedure for restoring invariance after discretization, a uniform upper bound on the absolute value of the second derivative of its compensation kernel, and a sufficiently abundant background density, we can ensure that the compensating density required for any allowed discretisand is itself an allowed density perturbation.

What remains to be established is that there is a particular density perturbation for which the compensation is precisely equal to the perturbation itself. We will establish this by applying a fixed-point theorem. We state the result here for modular invariance; the more general formulation and proof are given in Appendix~\ref{app:fixedpoint}.

\begin{proposition}[Simultaneous discretization]\label{prop:simultaneous}\hypertarget{proposition.2.1}{}
\noindent\textit{Background distribution.} Let
\BegBlEq\label{eq:lc14-reference}
 \NavFixedSpectrum{\fixedDiscreteSpectrum }+\NavRef{\refpop } 
\StopBlEq
be a modular-invariant spectral distribution whose thermal norm is finite at every positive temperature, consisting of a fixed discrete spectral contribution whose Boltzmann-weighted sum converges absolutely at every positive temperature \bbd{\NavFixedSpectrum{\fixedDiscreteSpectrum }\ebds} and a background density \bbd{\NavRef{\refpop }\ebds} supported on the \bbd{\thresholdcoord \ebds}-rays
\BegBlEq\label{eq:lc14-rays}
 \energy \ll \rowindex =|\rowindex |+\thresholdcoord \uu 2,\qquad \thresholdcoord \geq0.
\StopBlEq
Let \bbd{\NavBound{\responseenv }\ebds} be integrable with the Boltzmann factor at every positive temperature and positive almost everywhere, and let
\BegBlEq\label{eq:lc14-bounds}
 \NavLower{\lowerdens }=\NavRef{\refpop }-\NavBound{\responseenv },\qquad \NavUpper{\upperdens }=\NavRef{\refpop }+\NavBound{\responseenv }
\StopBlEq
be the lower and upper bounds on the discretisand. We require \bbd{\NavLower{\lowerdens }\ebds} to be positive almost everywhere and to satisfy the abundance condition
\BegBlEq\label{eq:lc14-budget}
 \reciprocalRoot \uu 2=\sum\ll {\rowindex}\int\ll 0\uu \infty{{\dd\thresholdcoord }\over{\NavLower{\lowerdens \ll \rowindex }(\thresholdcoord )}}<\infty,\qquad \abundanceError ={{\responseconstant\cc \reciprocalRoot \uu 2}\over{8}}\leq1,
\StopBlEq
where \bbd{\responseconstant \ebds} is the constant appearing in the bound on the compensation kernel below.

\noindent\textit{Compensation kernel.} We require a procedure for restoring modular invariance after discretizing any interval of any allowed discretisand. The compensation must consist entirely of slop, supported on the \bbd{\thresholdcoord \ebds}-rays.

We describe this procedure by a kernel \bbd{\NavKernel{\responseKernel \ll {\primedSpin \spin }}(\outputcoord ,\thresholdcoord )\ebds}, relating a modification of the spectral distribution at spin \bbd{\spin \ebds} and coordinate \bbd{\thresholdcoord \ebds} to the compensating slop at spin \bbd{\primedSpin \ebds} and coordinate \bbd{\outputcoord \ebds}. Thus, for the change \bbd{\NavChange{\spectralModification \ll {\spin\intervalindex }}\ebds} associated with discretizing the \bbd{\intervalindex \ebds}-th interval on the spin-\bbd{\spin \ebds} ray, the compensating density on the spin-\bbd{\primedSpin \ebds} ray is
\BegBlEq\label{eq:lc14-interval-response}
 \bandresponse \ll {\primedSpin ,\spin\intervalindex }(\outputcoord )=\int \NavKernel{\responseKernel \ll {\primedSpin \spin }}(\outputcoord ,\thresholdcoord )\,\NavChange{\spectralModification \ll {\spin\intervalindex }}(\thresholdcoord )\,\dd\thresholdcoord.
\StopBlEq
The sum of the original modification and its compensation,
\BegBlEq\label{eq:lc14-subtracted-change}
 \NavChange{\spectralModification \ll {\spin\intervalindex }}+\bandresponse \ll {\spin\intervalindex } ,
\StopBlEq
must be modular invariant.

As we have seen, the quantity that controls the magnitude of the compensation is the second derivative of the kernel with respect to the input coordinate \bbd{\thresholdcoord \ebds}. We require a bound
\BegBlEq\label{eq:lc14-secondderivative}
 \left|{{\partial\uu 2\NavKernel{\responseKernel \ll {\primedSpin \spin }}(\outputcoord ,\thresholdcoord )}\over{\partial \thresholdcoord \uu 2}}\right|\leq \responseconstant \NavBound{\responseenv \ll {\primedSpin }}(\outputcoord ),
\StopBlEq
uniform in the input spin \bbd{\spin \ebds} and coordinate \bbd{\thresholdcoord \ebds}, with the same constant \bbd{\responseconstant \ebds} for all output spins \bbd{\primedSpin \ebds}. We assume the precise regularity and almost-everywhere requirements on the kernel stated in Appendix~\ref{app:fixedpoint}.

\noindent\emm{Conclusion.} Under these conditions there exists a discretisand \bbd{\NavTrial{\fixedpop}\ebds} satisfying the cancellation equation (\ref{eq:fixedpoint})
\BegBlEq\label{eq:lc14-fixed-point}
 \NavTrial{\fixedpop}=\NavRef{\refpop }+\NavTotalComp{\totalCompensation [\fixedpop ]},
\StopBlEq
with
\BegBlEq\label{eq:lc14-perturbation-bound}
 |\NavTrial{\fixedpop}-\NavRef{\refpop }|\le\NavAbundance{\abundanceError }\NavBound{\responseenv }.
\StopBlEq
Discretizing this particular density eliminates the slop entirely, giving a modular-invariant spectral distribution
\BegBlEq\label{eq:lc14-completed-spectrum}
 \NavFixedSpectrum{\fixedDiscreteSpectrum }+\NavDiscreteSpectrum{\discretize }[\NavTrial{\fixedpop}].
\StopBlEq
The prescribed discrete contribution \bbd{\NavFixedSpectrum{\fixedDiscreteSpectrum }\ebds} enters additively into the resulting spectral distribution. The discrete contributions generated by barycentric discretization lie strictly above the twist threshold, have distinct weights at each spin, and each carry unit multiplicity. Only finitely many occur below any finite energy. At weights shared by the prescribed and generated contributions, their multiplicities add.
\end{proposition}

This proposition is the result we shall apply in Step E. Steps A--D will establish its hypotheses for our particular spectral distributions. The proof of this proposition is given in Appendix~\ref{app:fixedpoint}, where we develop the fixed-point construction in a form applicable to other bootstrap problems. Here we explain the principal ideas of the proof in the context of modular invariance.

First, we need to establish that restoring modular invariance separately for each discretization interval also restores modular invariance after discretizing the entire discretisand. Our estimates ensure absolute convergence of the sum of these modifications at every positive temperature. In particular, the sums converge absolutely at both \bbd{\modtau \ebds} and its modular transform \bbd{\modtrans \modtau \ebds}, so we can sum the individual modular invariance equations to obtain modular invariance of the total modification.

Having established modular invariance of the total modification, we are left with the problem of eliminating the residual slop. We now have all the ingredients needed to solve the cancellation equation by a fixed-point argument.

It is convenient to express the perturbation of the background density in units of the allowed magnitude \bbd{\responseenv \ebds}, introducing the normalized density perturbation
\BegBlEq\label{eq:lc14-normalized-perturbation}
 \perturb ={{\pop -\refpop }\over{\responseenv }}.
\StopBlEq
The advantage of this normalization is that, however rapidly the densities themselves grow at large shifted energies, the allowed perturbations are described by functions satisfying \bbd{|\perturb |\le1\ebds}. In terms of these functions the cancellation equation becomes
\BegBlEq\label{eq:lc14-normalized-equation}
 \perturb ={{\totalCompensation [\refpop +\responseenv\cc \perturb ]}\over{\responseenv }}.
\StopBlEq
Our abundance condition (\ref{eq:generalbudget}) guarantees that the function on the right-hand side also satisfies the bound \bbd{|\perturb |\le1\ebds}. Thus the operation of computing the compensation required by a given density perturbation defines a map from the region of allowed perturbations into itself.

One understandable take on finding the fixed point would be to try iterating the compensation map until it converges to a fixed point. Why not try \emm{that}? Well, we know that successive iterations \emm{would} remain within the allowed region if one did that, but this alone does not imply convergence. One can see this by considering the example of maps generated by continuous flows in two dimensions. For a gradient flow confined to a compact region, with isolated critical points of the potential, successive iterations of the finite-time map converge to a fixed point; for a generic rotation of a disk, they do not unless we start at the center! For sufficiently large \bbd{\reservoirfactor\ebds}, we suspect that iteration of the compensation map is itself a viable way of constructing the fixed point, though the argument here does not establish convergence. We leave the analysis of this more constructive approach for future work.

\subsection{Comments on compactness}\label{CompactnessComments}

The sufficient conditions for our construction have now been established in Proposition~\ref{prop:simultaneous}. This subsection is intended to give the reader some intuition for those conditions and the fixed-point argument. The reader interested primarily in the spectral estimates may therefore skip this subsection. The reader interested in understanding how one might invent similar constructions for other bootstrap problems may find it useful.

Let us consider what sort of compactness properties we might hope to establish for the region of allowed density perturbations. One pleasing feature of our abundance condition is that we have bounded the magnitude of the deviation from the background density, but have imposed no restriction on how rapidly that deviation may vary. We would prefer not to relinquish this freedom.

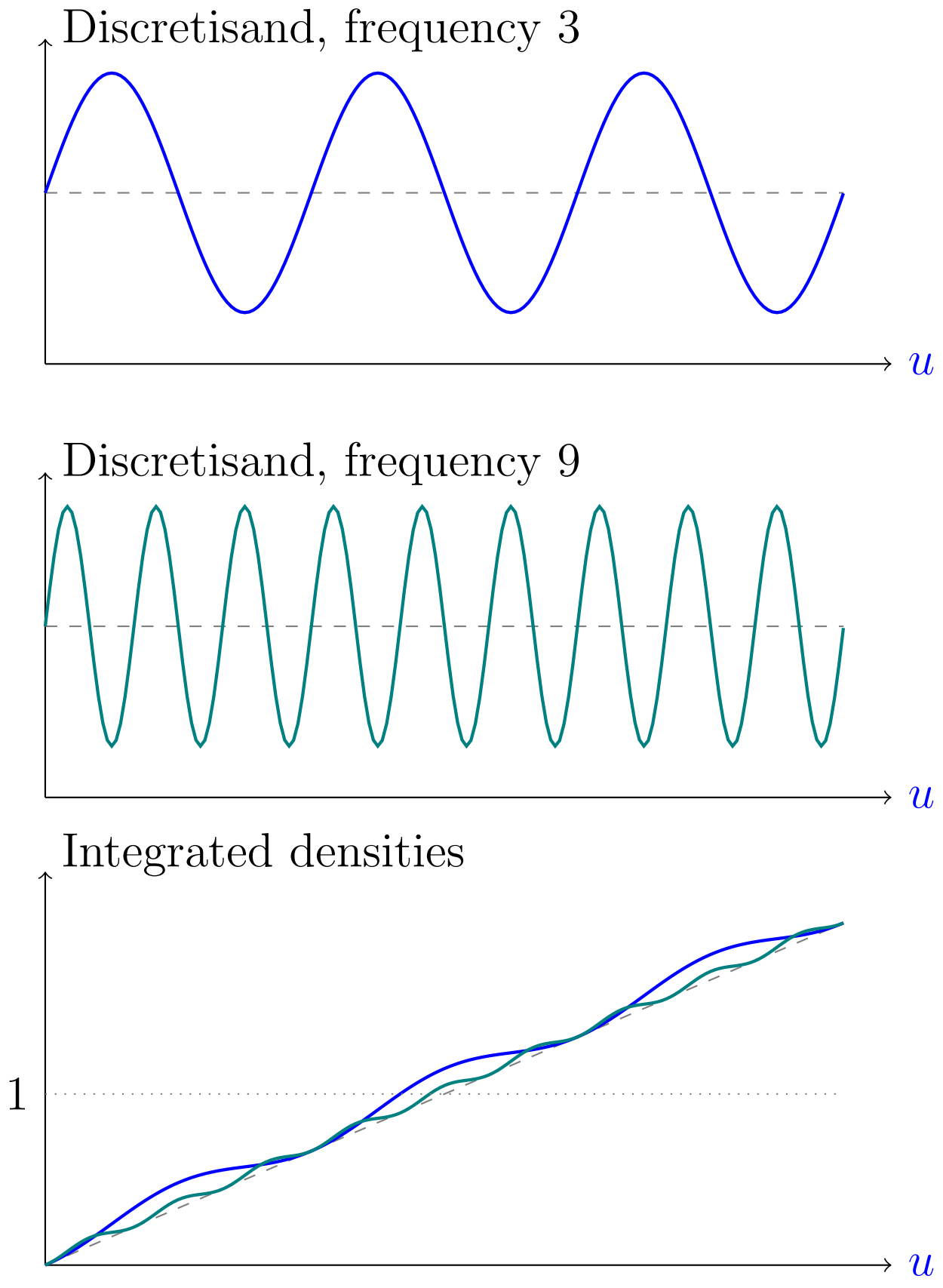
\begin{figure}[htbp]
\centering
\begin{tikzpicture}[x=7cm,y=0.75cm]
\foreach \n/\offset in {3/0,9/-3.8} {
\begin{scope}[yshift=\offset cm]
\draw[->] (0,0)--(1.06,0) node[right] {\bbd{\thresholdcoord\ebds}};
\draw[->] (0,0)--(0,3.8);
\draw[gray,dashed] (0,2)--(1,2);
\ifnum\n=3\def\curvecolor{blue}\else\def\curvecolor{teal}\fi
\draw[\curvecolor,thick,domain=0:1,samples=181] plot (\x,{2+1.4*sin(360*\n*\x)});
\node[anchor=west] at (0,3.9) {Discretisand, frequency \n};
\end{scope}}
\begin{scope}[yshift=-7.9cm,y=1.5cm]
\draw[->] (0,0)--(1.06,0) node[right] {\bbd{\thresholdcoord\ebds}};
\draw[->] (0,0)--(0,2.3);
\draw[gray,dashed] (0,0)--(1,2);
\draw[blue,thick,domain=0:1,samples=181] plot (\x,{2*\x+1.4*(1-cos(1080*\x))/(6*pi)});
\draw[teal,thick,domain=0:1,samples=181] plot (\x,{2*\x+1.4*(1-cos(3240*\x))/(18*pi)});
\draw[gray,dotted] (0,1)--(1,1);
\node[left] at (0,1) {1};
\node[anchor=west] at (0,2.4) {Integrated densities};
\end{scope}
\end{tikzpicture}
\caption{Illustration with constant background density and bounding function on a finite segment. The oscillations in the discretisand retain their amplitude, whereas the integrated densities approach the integrated background density (dashed line). The intersections with integer levels determine the discretization boundaries.}
\label{fig:topology-oscillations}
\end{figure}

Consider a sequence of normalized density perturbations oscillating sinusoidally with increasing frequency on a finite segment of a single spin ray, and vanishing elsewhere. Such perturbations are perfectly allowed, but their local oscillations do not diminish in magnitude. On the other hand, their contributions to the integrated density approach zero. See Figure~\ref{fig:topology-oscillations}. Since it is the integrated density that determines the locations of our discretization intervals, there is some reason to hope that we can afford to work with a notion of convergence that regards such a sequence as converging to zero.

For this purpose it is convenient to introduce an auxiliary Hilbert space. We would like the space to contain every allowed normalized density perturbation, including those that do not decrease in magnitude at large values of the ray coordinate or large absolute spins. We can arrange this by using a thermally weighted inner product, with an arbitrary positive inverse temperature \bbd{\hilbertTemperature\ebds}. We use Dirac notation exclusively for this real Hilbert space: a ket represents a normalized density perturbation (or another element of the same space), and its bra represents the corresponding inner-product functional. Thus
\BegBlEq\label{eq:lc14-inner-product}
 \HilbertInner{\continuityTest}{\perturb}=\sum\ll {\spin}\int\ll 0\uu \infty \dd\thresholdcoord \,\responseenv \ll \spin (\thresholdcoord )e\uu {-\hilbertTemperature  \energy \ll \spin (\thresholdcoord )}\perturb \ll \spin (\thresholdcoord )\continuityTest \ll \spin (\thresholdcoord ).
\StopBlEq
The convergence of the thermal integral of \bbd{\responseenv\ebds} ensures that every allowed normalized perturbation has finite norm in this Hilbert space. The region \bbd{|\perturb|\le1\ebds} is a closed, bounded, convex subset of \bbd{\weightedHilbert\ebds}, and is therefore weakly compact.\footnote{If the bound is violated on a set of measure zero, we can set \bbd{\perturb =0\ebds} on that set without changing any of the spectral integrals.}

In our Hilbert space, weak convergence of \bbd{\perturb\ll n\ebds} to \bbd{\perturb\ebds} means that \bbd{\HilbertInner{\continuityTest}{\perturb\ll n}\to\HilbertInner{\continuityTest}{\perturb}\ebds} for every fixed test function \bbd{\continuityTest\in\weightedHilbert\ebds}. Thus we can have weak convergence without convergence in norm, or even pointwise convergence. The sequence of oscillating perturbations described above is an example: its norm does not approach zero, but its inner product with any fixed bra does, by the Riemann--Lebesgue lemma. In particular the allowed region is not norm compact.

The advantage of weak compactness is that from any sequence of allowed perturbations we can extract a weakly convergent subsequence, whose limit is itself an allowed perturbation. The question is whether this notion of convergence retains enough information about the discretisand for our compensation operation to be continuous. In fact, the integrated densities are precisely the sort of quantities whose convergence is guaranteed by weak convergence in our Hilbert space. In terms of the normalized density perturbation, the integrated density is
\BegBlEq\label{eq:lc14-integrated-density}
 \poprank \ll \spin (\raySegmentLimit )=\int\ll 0\uu \raySegmentLimit  \refpopIndexed{\spin} (\thresholdcoord )\,\dd\thresholdcoord +\int\ll 0\uu \raySegmentLimit  \responseenv \ll \spin (\thresholdcoord )\perturb \ll \spin (\thresholdcoord )\,\dd\thresholdcoord .
\StopBlEq
For any fixed spin \bbd{\spin \ebds} and finite coordinate \bbd{\raySegmentLimit \ebds}, the second term is a continuous linear functional of the normalized density perturbation in our Hilbert space. The corresponding linear functional is the Hilbert-space inner product with the test function
\BegBlEq\label{eq:lc14-weak-probe}
 \continuityTest \ll {\spin ,\raySegmentLimit }(\primedSpin ,\thresholdcoord )=\spinKronecker\ll {\spin\primedSpin} \intervalIndicator \ll {[0,\raySegmentLimit ]}(\thresholdcoord )e\uu {\hilbertTemperature  \energy \ll \spin (\thresholdcoord )}.
\StopBlEq
The second integral in (\ref{eq:lc14-integrated-density}) is thus precisely \bbd{\HilbertInner{\continuityTest\ll {\spin,\raySegmentLimit}}{\perturb}\ebds}, the inner product of the normalized perturbation with a fixed bra. So, whatever the local behavior of a weakly convergent sequence of discretisands, their integrated densities must converge at every finite value of the ray coordinate. Strict monotonicity of the integrated densities and our uniform continuity bound on their inverse functions then ensure convergence of the discretization boundaries and barycenters, as we show in Appendix~\ref{app:compactness-fixedpoint}.

So far we have established convergence of the data determining the discretization on any finite collection of intervals. We would now like to establish convergence of the compensation generated by those intervals, uniformly over the entire output spectrum.

Here we can exploit once more the vanishing zeroth and first moments of the spectral modification associated with each discretization interval. We can subtract any linear function of the input ray coordinate plus a constant from the compensation kernel without changing the compensating density generated by the interval. In particular, on a common finite range containing the intervals under comparison, we can subtract the tangent to the kernel at the midpoint of that range. Our uniform bound on the second input derivative then gives a uniform bound on the first input derivative of the modified kernel, after normalization by the output bounding function. This allows us to control the change in the compensation as the inverse integrated densities converge locally uniformly (see (\ref{eq:e04:intervallimit})).

Finally, our abundance estimates allow us to approximate the entire normalized compensating density, to arbitrary accuracy and uniformly over the output spectrum, by the contributions from finitely many discretization intervals. The convergence established for individual intervals therefore extends to the entire compensation. We have obtained a considerably stronger result than we were seeking: weak convergence of the normalized density perturbations implies uniform convergence of their normalized compensating densities.

\begin{figure}[htbp]
\centering
\begin{tikzpicture}
\draw[rounded corners,gray] (-4,-2.8) rectangle (4,2.5);
\node at (0,2.15) {Allowed region: weakly compact};
\draw[teal,thick,rounded corners] (-2.6,-2.5) rectangle (2.6,-0.25);
\node at (0,-1.55) {Image: norm compact};
\foreach \x/\y in {-3/-1.9,-1.5/-0.9,0/-0.1,1.5/0.4,3/0.9} {
\fill[blue] (\x,1.45) circle (1.6pt);
\draw[->,gray] (\x,1.38) -- ({0.65*\y},-0.95);
\fill[teal] ({0.65*\y},-0.95) circle (1.6pt);}
\node[fill=white] at (0,0.5) {Compensation map};
\fill[teal] (0,-2.15) circle (2pt);
\node[right] at (0,-2.15) {Fixed point};
\end{tikzpicture}
\caption{Schematic representation of the compensation map. Weak convergence of inputs implies uniform convergence of outputs, hence norm convergence. The image is norm compact without additional restrictions on the allowed perturbations.}
\label{fig:topology-map}
\end{figure}
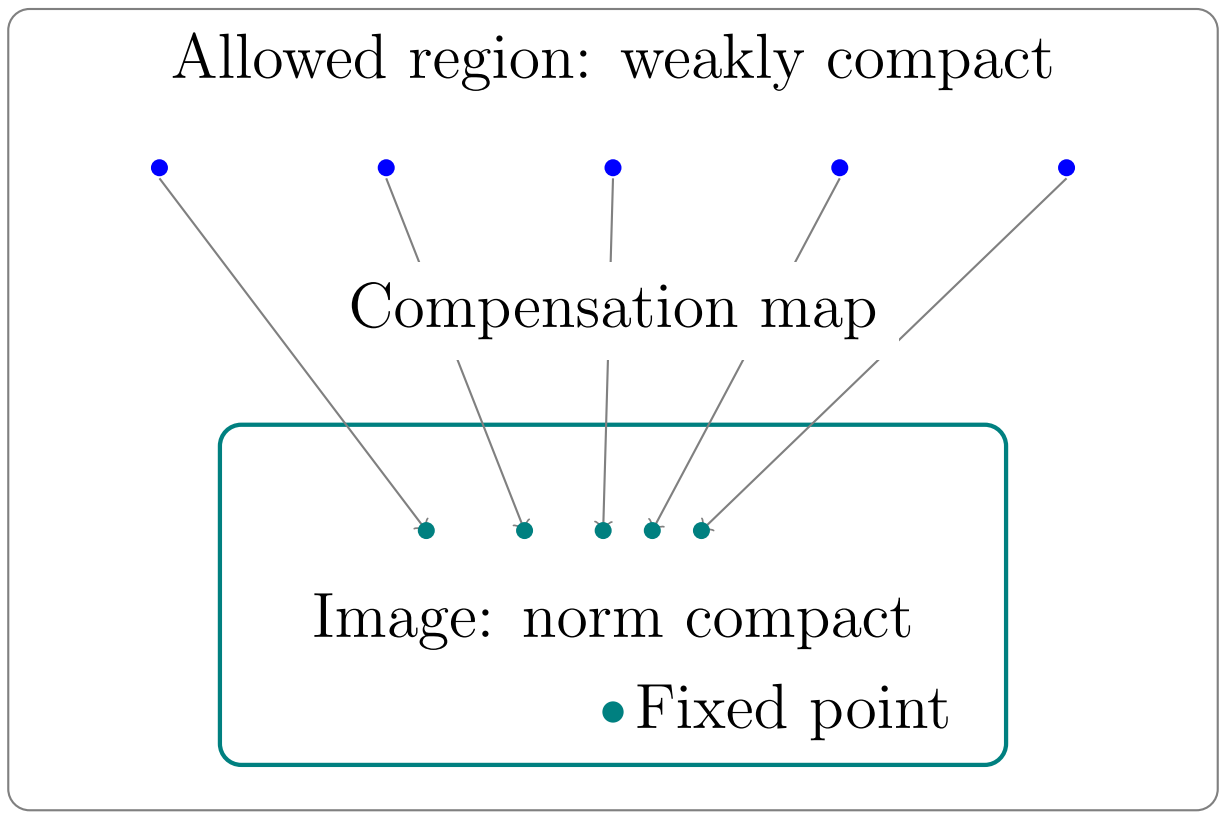

We can now put together the advantages of the two topologies on our Hilbert space. Consider any sequence of normalized compensating densities in the image of our map. By weak compactness of the region of allowed perturbations, the corresponding sequence of inputs has a weakly convergent subsequence, with its limit still in the allowed region. By the result we have just established, the outputs of this subsequence converge uniformly, and hence also in the Hilbert-space norm by (\ref{eq:hilbert-uniform-bound}), to the output corresponding to that limiting input.
Thus the compensation map converts the weak compactness of its domain into norm compactness of its image (Figure~\ref{fig:topology-map}). Moreover, since norm convergence implies weak convergence, we have also established continuity of the compensation map in the norm topology.
We have therefore recovered all the conditions for applying the ordinary Schauder fixed-point theorem, working entirely within the norm topology of our Hilbert space. At the resulting fixed point, the residual slop vanishes.

For the reader accustomed to introducing and removing cutoffs, it may be helpful to think of Schauder's theorem as Brouwer's theorem with the cutoff removed. One solves a sequence of finite-dimensional approximations to the fixed-point problem, with uniformly vanishing approximation errors. Weak compactness guarantees the existence of a weakly convergent subsequence of these approximate solutions. The weak-to-norm continuity of our map then guarantees norm convergence of their images. Since the approximate solutions differ from their images by quantities tending to zero in norm, the limiting input and output must coincide.

\section{Explicit construction of discrete modular-invariant spectra}\label{sec:discrete-spectra}
We have established the sufficient conditions in Proposition~\ref{prop:simultaneous}. We now carry out the five steps of Section~\ref{subsec:introoverview} explicitly, in order to establish the following result.

\begin{proposition}[Completion of a finite subthreshold seed]\label{prop:finite-seed-completion}
Fix equal left and right real central charges \bbd{\central >1\ebds}. Choose any finite nonempty list of distinct nonvacuum primary weights below the twist threshold, with strictly positive left and right weights, integer spins and positive integer multiplicities. Write \bbd{\leftmin =\min\ll \presindex  \leftwt \ll \presindex\ebds} and \bbd{\rightmin =\min\ll \presindex \rightwt \ll \presindex\ebds}, and suppose
\BegBlEq\label{eq:lowesttwistcone}
 0<\leftmin <{{3\cc \ashift}\over{8}},\qquad 0<\rightmin <{{3\cc \ashift}\over{8}}.
\StopBlEq
The two minima need not be attained by the same primary.

Then for every sufficiently large integer \bbd{\reservoirfactor\ebds}, there exists an exactly modular-invariant torus partition function of the form (\ref{eq:introcharacterdecomp}) whose nonvacuum subthreshold spectrum consists of precisely the primaries we have chosen, with precisely the multiplicities we have assigned them.

The spectrum is discrete, with a unique vacuum, positive integer primary multiplicities and no additional chiral primaries. The partition function converges at every positive temperature. At the twist threshold, the only primary is the scalar at \bbd{\leftwt=\rightwt={{\ashift}\over{2}}\ebds}, with multiplicity \bbd{\reservoirfactor\ebds}. Above the twist threshold, every occupied primary weight has multiplicity one.
\end{proposition}

\subsection{Step A: Modular restoration}\label{sec:completion}
How do we restore modular invariance after adding or removing primaries? One natural thing to try is to add or remove their modular images as well. There are two properties of this procedure that are important for our purposes: the convergence of the sum over modular images, and the nature of the spectral distribution represented by the nontrivial modular images. We would like the latter to consist entirely of slop supported above the twist threshold, so that the compensation neither introduces new discrete primaries nor modifies the prescribed subthreshold spectrum.

Here we encounter another useful feature of our discretization procedure. We arranged for the spectral change associated with discretizing each interval to have vanishing zeroth and first moments (\ref{eq:lc11-interval-moment-canintervalation}), in order to suppress the magnitude of the compensating density. The vanishing zeroth moment serves another purpose: it ensures convergence, without regularization, of the sum over modular images of each individual interval modification. This is distinct from the convergence of the sum over discretization intervals, for which we have already developed the necessary abundance estimates. We will exploit the vanishing zeroth moment both in constructing the background distribution from the prescribed subthreshold primaries and in restoring modular invariance after discretization. 
\subsubsection{The subtracted modular sum}\label{subsec:vacuum}\label{subsec:kernel}
Suppose we add and subtract equal integrated spectral densities at a given integer spin \bbd{\rowindex \ebds}. Let \bbd{\seed \ll \rowindex \ebds} be the resulting spectral modification, supported on a finite energy interval, with finite integral of the absolute value of its density and vanishing zeroth moment. Its contribution to the reduced partition function is
\BegBlEq\label{eq:subtractedseedtrace}
 \redF \ll \rowindex (\retau ,\imtau )=\sqrt \imtau \,e\uu {2\cc \pi\cc \ii\rowindex\retau }\int e\uu {-2\cc \pi \argx\imtau }\seed \ll \rowindex (\argx )\,\dd\argx.
\StopBlEq
The vanishing zeroth moment makes such a modification convenient for restoring modular invariance. Recall that under a modular transformation with lower row \bbd{(\denom ,\residueClass )\ebds},
\BegBlEq\label{eq:lc15-modular-height}
 \cosetheight =\imtau /|\denom\modtau +\residueClass |\uu 2.
\StopBlEq
Thus the convergence of the sum over modular images depends on how rapidly (\ref{eq:subtractedseedtrace}) vanishes at small \bbd{\imtau \ebds}.

At small \bbd{\imtau \ebds}, all the Boltzmann factors approach unity, regardless of the shifted energy \bbd{\argx \ebds}. The contributions from the densities we have added and subtracted therefore cancel to leading order. Since the zeroth moment of \bbd{\seed \ll \rowindex \ebds} vanishes, we can subtract unity from the Boltzmann factor without changing the integral, and write the modular completion as
\BegBlEq\label{eq:subtractedpoincare}
 \begin{aligned}
 \subtractedcompletion [\seed \ll \rowindex ](\modtau )={}&\sum\ll {\modtrans \in\translationSubgroup \backslash \projectiveModularGroup }\sqrt{\cosetheight }e\uu {2\cc \pi\cc \ii\rowindex\cosetreal }\\
 &\times\int (e\uu {-2\cc \pi \argx\cosetheight }-1)\seed \ll \rowindex (\argx )\,\dd\argx,
 \end{aligned}
\StopBlEq
where \bbd{\modtrans \modtau =\cosetreal +\ii\cosetheight \ebds} and \bbd{\translationSubgroup \ebds} is the translation subgroup. The summand is now manifestly \bbd{O(\cosetheight \uu {3/2})\ebds} rather than \bbd{O(\cosetheight \uu {\hh })\ebds} at small \bbd{\cosetheight \ebds}. The resulting inverse-cube decay in the modular denominator suffices for absolute convergence of the sum over the two integer indices. Thus the modular completion of our spectral modification requires no regularization. At output spin \bbd{\spin\ebds}, its spectral distribution in shifted-energy coordinates is
\BegBlEq\label{eq:completion}
 \delta\ll {\spin\rowindex}\seed \ll \rowindex(\energy)+{{(\subtractedkernel \seed \ll \rowindex )\ll \spin (\energy )}\over{\sqrt{\energy \uu 2-\spin \uu 2}}}.
\StopBlEq
The second term is supported on \bbd{\energy>|\spin|\ebds} and is zero elsewhere. We call its numerator the relative density. Dividing by \bbd{\sqrt{\energy\uu 2-\spin\uu 2}\ebds} gives the spectral density in shifted-energy coordinates. Here \bbd{\subtractedkernel \seed =\int \subtractedkernel (\energy ,\argx )\seed (\argx )\,\dd\argx\ebds} and
\BegBlEq\label{eq:kernel}
\begin{aligned}
 \subtractedkernel \ll {\spin\rowindex }(\energy ,\argx )&=2\sum\ll {\denom \ge1}{{\kloosum (\spin ,\rowindex ;\denom )}\over{\denom }}\cosineBracketIndexed (\energy ,\spin ;\argx ,\rowindex ),\\
 \cosineBracketIndexed &=\cos{{2\cc \pi\sqrt{(\argx +\rowindex )(\energy +\spin )}}\over{\denom }}\cos{{2\cc \pi\sqrt{(\argx -\rowindex )(\energy -\spin )}}\over{\denom }}-1.
\end{aligned}
\StopBlEq

\hypertarget{enav:kloosterman}{}Here the arithmetic factor \bbd{\kloosum (\spin ,\rowindex ;\denom )\ebds} in (\ref{eq:kernel}) is the Kloosterman sum
\BegBlEq\label{eq:lc15-kloosterman}
 \kloosum (\spin ,\rowindex ;\denom )=\sum\ll {\substack{\residueClass \bmod \denom\\(\residueClass ,\denom )=1}}e\uu {2\cc \pi\cc \ii (\spin\residueClass +\rowindex\residueClass \uu {-1})/\denom }.
\StopBlEq
The sum is real, and its absolute value is bounded by the number of terms, given by Euler's totient function \bbd{\totient (\denom )\le \denom \ebds}. For \bbd{\denom =1\ebds} the sum equals unity. We refer to the contribution at denominator \bbd{\denom \ebds} in (\ref{eq:kernel}) as the \bbd{\denom \ebds}th image.

The cosines in \bbd{\cosineBracketIndexed \ebds}, (\ref{eq:kernel}), are entire functions of their squared arguments. In particular, when either of the input quantities \bbd{\argx +\rowindex \ebds} or \bbd{\argx -\rowindex \ebds} is negative, the corresponding cosine in \bbd{\cosineBracketIndexed \ebds} becomes a hyperbolic cosine. The resulting exponential growth with shifted output energy of the modular images of subthreshold primaries will be central to our construction of the background distribution.

The Poincar\'e-series construction (\ref{eq:subtractedpoincare}) is familiar \cite{MW,KM}. In our construction, the vanishing zeroth moment of \bbd{\seed \ll \rowindex \ebds} eliminates both the delta-function contribution at threshold and the energy-independent arithmetic contribution. For the spectral modifications arising from discretization of intervals, the vanishing first moment additionally eliminates the separable scalar term; compare \cite{CLM}, eqs. (3.4)--(3.9), (3.34). We use the cosine-product kernel only, not their inverse operator for preserving already discretized intervals. Unlike the scalar continuum correction in \cite{AB}, our subtractions have compact support.

The spectral identity supplies the procedure for restoring modular invariance required in Section~\ref{subsec:generalproblem}: for each integral-preserving interval modification, the nontrivial modular images supply only continuous slop above threshold. The derivation of the spectral identity (\ref{eq:completion}) is given in Appendix~\ref{subsec:threshold}. In particular, the contribution from the nontrivial modular images consists entirely of slop, with no delta-function contribution at threshold. To apply our discretization and abundance estimates to the modular-completing slop, we change from shifted-energy coordinates to the ordinary ray coordinate
\BegBlEq\label{eq:ucoord}
 \energy =|\spin |+\outputcoord \uu 2,\qquad {{\dd\energy}\over{\sqrt{\energy\uu 2-\spin\uu 2}}}={{2\dd\outputcoord}\over{\sqrt{2|\spin|+\outputcoord\uu 2}}}.
\StopBlEq
At scalar threshold the relative kernel is \bbd{O(\energy )\ebds}, so the density in this coordinate is \bbd{O(\outputcoord )\ebds}. The estimates in Appendix~\ref{subsec:threshold} also ensure absolute convergence of the thermal integral for input spectral distributions supported on a finite energy interval at fixed spin, with finite integral of the absolute value of their density.

\subsubsection{The starting spectral distribution}\label{subsec:subtractedinitial}
The kernel (\ref{eq:kernel}) gives the relative density of the modular-completing slop. Its explicit expression will be needed for the estimates below. Our first application of the subtracted modular sum (\ref{eq:subtractedpoincare}) is to construct a modular-invariant starting distribution containing the prescribed discrete spectrum and its attendant modular-completing slop.

Let \bbd{\basepop\ll \rowindex \ebds} denote the discrete spectral distribution in shifted-energy coordinates at spin \bbd{\rowindex \ebds} of the finite nonvacuum seed specified in Proposition~\ref{prop:finite-seed-completion}, together with the signed terms of the reduced vacuum numerator in (\ref{eq:character}). These signed terms encode the vacuum character rather than additional physical primaries. In the application to our \principalresult{}, the nonvacuum seed consists of the prescribed box population and the auxiliary wing primaries (\ref{eq:auxiliary-wing-pair}). We will introduce the scalar threshold primaries separately in Step D, together with their positive modular-completing slop.

To apply the subtracted modular sum, we need the integral of the spectral density at each input spin to vanish. We can achieve this without altering the prescribed discrete spectrum by subtracting a continuous density whose integral is \bbd{\integratedRowDensity\ll \rowindex =\int \basepop \ll \rowindex(\argx )\,\dd\argx \ebds}. Since this subtraction is auxiliary slop, we have considerable freedom in choosing its shape and support within the completion region. For convenience, we use the continuous density
\BegBlEq\label{eq:subtractionchi}
 \compdens (\thresholdcoord )=6(\thresholdcoord -1)(2-\thresholdcoord )\,\intervalIndicator \ll {[1,2]}(\thresholdcoord ),\qquad \int\compdens =1.
\StopBlEq
Here \bbd{\intervalIndicator \ll {[1,2]}\ebds} is the indicator function of the interval \bbd{[1,2]\ebds}. This density (\ref{eq:subtractionchi}) has unit integral and is supported away from threshold. Using \bbd{\argx=|\rowindex|+\thresholdcoord\uu 2\ebds}, we write the resulting spectral distribution, whose integral vanishes at each spin directly in shifted-energy coordinates:
\BegBlEq\label{eq:subtracted-seed-explicit}
 \seed\ll \rowindex(\argx)=\basepop\ll \rowindex(\argx)-\integratedRowDensity\ll \rowindex
 {{\compdens(\sqrt{\argx-|\rowindex|})}\over{2\sqrt{\argx-|\rowindex|}}}.
\StopBlEq
The subtraction is zero for \bbd{\argx\leq|\rowindex|\ebds}; its integral is \bbd{\integratedRowDensity\ll \rowindex\ebds}, since \bbd{\dd\argx=2\cc \thresholdcoord\dd\thresholdcoord\ebds}. Applying the spectral identity (\ref{eq:completion}) to the input spectral distributions with vanishing integral \bbd{\seed\ll \rowindex \ebds}, we obtain a modular-invariant spectral distribution \bbd{\basepop +\seedordinary \ebds}. Its slop density in the ordinary output coordinate \bbd{\outputcoord \ebds}, (\ref{eq:ucoord}), consists of the original auxiliary subtractions and the continuous contributions from all nontrivial modular images:
\BegBlEq\label{eq:subtracteddensity}
 \seedordinary\ll \spin (\outputcoord )=-\integratedRowDensity\ll \spin \compdens (\outputcoord )+{{2}\over{\sqrt{2|\spin |+\outputcoord \uu 2}}}\sum\ll {\rowindex}\int \subtractedkernel\ll {\spin\rowindex} (\energy ,\argx )\seed \ll \rowindex (\argx )\,\dd\argx.
\StopBlEq
In establishing the abundance of the completing slop, we will exploit the exponential growth of the modular images of subthreshold primaries. It is therefore useful to establish that the auxiliary subtractions cannot themselves produce such growth. Since their support lies entirely above threshold, the exponential growth parameter \bbd{\censoredbound =\max(0,-\argx -\rowindex ,-\argx +\rowindex )\ebds} in (\ref{eq:subtractedbracket}) vanishes. The bound (\ref{eq:subtractedtail}) then gives the following upper bound on the absolute magnitude of their relative modular-image density:
\BegBlEq\label{eq:lc16-subtraction-growth}
8\pi\uu 2\zeta(2) \energy \sum\ll {\rowindex}|\integratedRowDensity\ll \rowindex |(2|\rowindex |+4).
\StopBlEq
Thus the auxiliary subtractions contribute at most polynomial growth through their modular images, while the direct subtractions themselves have compact support.

Among the exponentially growing contributions, the first modular image of the vacuum will play an important role. Applying the \bbd{\denom =1\ebds} term of (\ref{eq:kernel}) to the terms of the reduced vacuum numerator gives its relative density
\BegBlEq\label{eq:vacfirst}
 \vacdens\uu {(1)} =2\vacfactor (\energy +\spin )\vacfactor (\energy -\spin ),\quad
 \vacfactor (\vacuumFactorArgument )=\cosh(2\cc \pi\sqrt{\ashift\vacuumFactorArgument})-\cosh(2\cc \pi\sqrt{(\ashift -2)\vacuumFactorArgument }).
\StopBlEq
This contribution is nonnegative but vanishes at threshold. Away from threshold it will supply the dominant contribution to the slop density at large shifted energy. Near threshold, however, we will need to contend with the potentially negative contributions of higher vacuum images \cite{BOSW,AB,BCM}. Step A is complete: we have a procedure for restoring modular invariance and a modular-invariant starting distribution. We have not yet established positivity of its seed density; in Step C we shall use its growth at large shifted energy to establish exterior positivity.

\subsection{Step B: Uniform bound on compensation}\label{sec:uniformspinful}
The estimate of the modular compensation associated with barycentrizing an interval, (\ref{eq:generalresponse}), requires control of the second derivative of the modular-image kernel with respect to the input coordinate \bbd{\thresholdcoord \ebds}. Since we will be discretizing simultaneously at all spins, it would be useful to obtain a bound independent of the input spin \bbd{\rowindex \ebds}.

For shifted input energy \bbd{\argx =|\rowindex |+\thresholdcoord \uu 2\ebds}, the two chiral input quantities appearing under the square roots in (\ref{eq:kernel}) are \bbd{\thresholdcoord \uu 2\ebds} and \bbd{\thresholdcoord \uu 2+2|\rowindex |\ebds}. For this calculation of the second derivative, we abbreviate the radial square root and the two frequencies as follows. The cosine product in \bbd{\cosineBracketIndexed (\energy ,\spin ;\argx ,\rowindex )\ebds}, (\ref{eq:kernel}), takes the form \bbd{\inputCosineProduct =\cos(\radialFrequency \radialfun )\cos(\inputFrequency \thresholdcoord )\ebds}, where \bbd{\radialfun =\sqrt{\thresholdcoord \uu 2+2|\rowindex |}\ebds}, \bbd{\radialFrequency=({{2\cc\pi}\over{\denom}} )\sqrt{\energy \pm \spin }\ebds}, and \bbd{\inputFrequency=({{2\cc\pi}\over{\denom}} )\sqrt{\energy \mp \spin }\ebds}. The upper signs correspond to nonnegative input spin and the lower signs to negative input spin.

All dependence on the magnitude of the input spin is thus contained in the function \bbd{\radialfun (\thresholdcoord )\ebds}. Its first derivative is bounded by unity. To obtain a useful bound on the contribution from its second derivative, we exploit the fact that the latter enters the second derivative of the cosine multiplied by \bbd{\sin(\radialFrequency \radialfun )\ebds}. The inequality \bbd{|\sin(\radialFrequency \radialfun )|\le|\radialFrequency|\radialfun \ebds} allows us to control this contribution in terms of \bbd{\radialfun\radialfun ''\ebds} rather than \bbd{\radialfun ''\ebds}. Expressing the cosine product as the average of the cosines of the two phases \bbd{\radialFrequency \radialfun +\inputFrequency \thresholdcoord \ebds} and \bbd{\radialFrequency \radialfun -\inputFrequency \thresholdcoord \ebds}, we obtain
\BegBlEq\label{eq:lc17-cosine-secondderivative}
 |\inputCosineProduct\ll {\thresholdcoord\thresholdcoord} |\le\radialFrequency\uu 2({\radialfun '}\uu 2+\radialfun\radialfun '')+\inputFrequency\uu 2.
\StopBlEq
But since \bbd{\radialfun \uu 2=\thresholdcoord \uu 2+2|\rowindex |\ebds}, we have the exact identity \bbd{{\radialfun '}\uu 2+\radialfun\radialfun ''=1\ebds}. The dependence on the input spin therefore disappears altogether, leaving \bbd{|\inputCosineProduct\ll {\thresholdcoord\thresholdcoord} |\le\radialFrequency\uu 2+\inputFrequency\uu 2=8\pi\uu 2 \energy /\denom \uu 2\ebds}. The bound on the second derivative of the cosine product can now be summed over the modular images in the kernel \bbd{\subtractedkernel\ll {\spin\rowindex} \ebds}, (\ref{eq:kernel}). Using the elementary bound on the Kloosterman sum (\ref{eq:lc15-kloosterman}), we obtain
\BegBlEq\label{eq:uniformQ}
 |\partial\ll \thresholdcoord \uu 2 \subtractedkernel\ll {\spin\rowindex} (\energy ,|\rowindex |+\thresholdcoord \uu 2)|\le \responseconstant\energy ,\qquad
 \responseconstant =16\pi\uu 2\sum\ll {\denom \ge1}{{\totient (\denom )}\over{\denom \uu 3}}={{8\pi\uu 4}\over{3\zeta(3)}} .
\StopBlEq
The differentiation under the sum is justified by the locally uniform \bbd{O(\denom \uu {-2})\ebds} bounds on \bbd{\inputCosineProduct -1\ebds} and its first two input derivatives for fixed spins and output. The estimate extends to the input threshold by continuity and is sharp at \bbd{\rowindex =\spin =\thresholdcoord =0\ebds}, for positive shifted output energy \bbd{\energy \ebds} (\bbd{\inputCosineProduct =\cos\uu 2(\radialFrequency \thresholdcoord )\ebds}).

To apply our general compensation estimate (\ref{eq:generalresponse}), we need the kernel for the ordinary slop density rather than the relative density. The change of integration variable (\ref{eq:ucoord}) gives this kernel and its bound on its second input derivative as
\BegBlEq\label{eq:envelope}
 \responseenv\ll \spin (\outputcoord )={{2\energy }\over{\sqrt{2|\spin |+\outputcoord \uu 2}}}\le2\sqrt \energy ,
 \qquad \responseKernel\ll {\spin\rowindex} ={{2\subtractedkernel\ll {\spin\rowindex} (\energy ,|\rowindex |+\thresholdcoord \uu 2)}\over{\sqrt{2|\spin |+\outputcoord \uu 2}}} .
\StopBlEq
The corresponding bound is \bbd{|\NavSpinKernel{\responseKernel\ll {\thresholdcoord\thresholdcoord} }|\le \responseconstant\responseenv\ll \spin \ebds}. This is precisely the form of the bound required in our simultaneous discretization argument (Proposition~\ref{prop:simultaneous}): the function \bbd{\responseenv\ll \spin (\outputcoord )\ebds} depends only on the output spin and shifted energy, and controls the modular compensation generated by barycentrizing intervals at any input spin and energy. Thus the required bounding function grows only polynomially with output energy. This is in contrast with the Cardy-like growth with energy of the modular images of the subthreshold primaries themselves. The bounding function \bbd{\NavSpinBound{\responseenv }\ebds} is integrable with the Boltzmann factor at every positive temperature and positive almost everywhere, with its value at the scalar threshold defined by continuity. The scalar threshold of the kernel also extends by zero.  

For the discretization estimates it is the bounding function and the uniform second-derivative bound that matter, not the individual cosine frequencies. We are now in a position to use all the work we did in Section 2 on discretization and compensation. Applying (\ref{eq:generalresponse}) to the modular kernel \bbd{\responseKernel\ll {\spin\rowindex} \ebds}, (\ref{eq:envelope}), we find that the sum of the absolute magnitudes of the compensating densities generated by barycentrizing all the intervals at all spins satisfies
\BegBlEq\label{eq:spin:totalresponse}
 \sum\ll {\rowindex ,\intervalindex}|\bandresponse\ll {\spin,\rowindex\intervalindex}(\outputcoord) |\le {{\NavSpinSecondDerivative{\responseconstant }}\over{8}}\NavSpinBound{\responseenv\ll \spin(\outputcoord) }\sum\ll {\rowindex ,\intervalindex}\width\ll {\rowindex\intervalindex} \uu 2
 \le {{\NavSpinSecondDerivative{\responseconstant }}\over{8}}\NavSpinBound{\responseenv\ll \spin(\outputcoord) }\sum\ll \rowindex \int\ll 0\uu \infty {{\dd\thresholdcoord }\over{\pop\ll \rowindex(\thresholdcoord) }}.
\StopBlEq
The sharper coefficient \bbd{\NavSpinSecondDerivative{\responseconstant }/(2\cc \pi\uu 2)\ebds} also holds for the latter bound. 

With this explicit kernel bound, the general abundance condition (\ref{eq:generalbudget}) takes the following concrete form. We need a modular-invariant background distribution whose ordinary slop density \bbd{\refpop \ebds} satisfies the abundance conditions
\BegBlEq\label{eq:budget}
 \lowerdens\ll \spin(\thresholdcoord) =\refpopIndexed{\spin}(\thresholdcoord) -\NavSpinBound{\responseenv\ll \spin(\thresholdcoord) }>0\quad\text{almost everywhere},\qquad \abundanceError ={{\NavSpinSecondDerivative{\responseconstant }}\over{8}}\sum\ll \spin \int\ll 0\uu \infty {{\dd\thresholdcoord }\over{\lowerdens\ll \spin(\thresholdcoord) }}\le1 .
\StopBlEq
This completes Step B. We now have a completely explicit expression for \bbd{\responseenv\ll \spin \ebds}. Our remaining task is to construct enough positive slop to exceed it by the margin required by (\ref{eq:budget}). And we need that margin everywhere in the completion region, not just asymptotically.

\subsection{Step C: Construction of a family of backgrounds}\label{sec:positivity}
\subsubsection{Positivity at large shifted energy}\label{subsec:light}
How much of the abundance we need can we get from the modular images of the seed itself?

The first modular image of the vacuum, (\ref{eq:vacfirst}), gives us a tremendous amount of positive slop. Away from the twist threshold, it grows exponentially faster than the contributions of the remaining modular images. But there is a problem near threshold: one of the two chiral factors in (\ref{eq:vacfirst}) tends to zero. No matter how large the shifted energy, we can always get sufficiently close to threshold that we can no longer rely on the dominance of the first vacuum image.

Now we see why we wanted primaries with small left and right conformal weights in our seed! Near the threshold at positive spin, the first modular image of a primary with sufficiently small left conformal weight can give us the positive exponential growth we need. Near the threshold at negative spin, a primary with sufficiently small right conformal weight can do the same thing.

In the auxiliary wing construction, (\ref{eq:auxiliary-wing-pair}), these small chiral weights are at most \bbd{{{\ashift}\over{4}}\ebds}. What is nice about this construction is that the opposite chiral weights can be very large. This affects how close to threshold we have to be for the corresponding images to be positive, but it does not diminish their exponential growth rates along threshold.

Our strategy, then, is to divide the completion region into two parts: a strip along the threshold, where we make use of the light chiral weights, and the region outside the strip, where we make use of the first vacuum image. In this way we will obtain positivity and sufficient exponential growth at large shifted energy, uniformly in spin.

For the growth estimates in this subsection and Appendix~\ref{app:exteriorpositivity}, we shall use a few abbreviations. \hypertarget{enav:growth}{}In terms of our ordinary output coordinate \bbd{\outputcoord \ebds}, (\ref{eq:ucoord}), the square roots of the two shifted chiral output energies are \bbd{\outputcoord \ebds} and \bbd{\largeCoord =\sqrt{\outputcoord \uu 2+2|\spin |}\ebds}. Their sum, \BegBlEq\label{eq:growth-coordinate}
 \growthvar =\largeCoord +\outputcoord ,\qquad \sqrt{2\energy }\le\growthvar \le2\sqrt \energy ,
\StopBlEq
gives us a convenient way to express the exponential growth of the modular images.

From the modular kernel (\ref{eq:kernel}), we see that the growth rates associated with the lightest left and right chiral weights in our seed are determined by
\hypertarget{display:uh8:2}{}\BegBlEq\label{eq:lc18-chiral-deficits}
 \leftGrowth =\ashift -2\min\ll \seedPrimaryIndex  \leftwt\ll \seedPrimaryIndex ,\qquad \rightGrowth =\ashift -2\min\ll \seedPrimaryIndex \rightwt\ll \seedPrimaryIndex .
\StopBlEq
Recall that the two minima need not be attained by the same primary. Since we require sufficient growth near both the positive- and negative-spin thresholds, the smaller of these quantities will determine our uniform lower bound on growth. Conversely, in bounding potentially competing contributions from the physical primaries, we will need the larger quantity. For these estimates we therefore abbreviate
\BegBlEq\label{eq:lc18-deficit-extrema}
 \lightb =\min(\leftGrowth ,\rightGrowth ),\qquad \BigGrowth =\max(\leftGrowth ,\rightGrowth ).
\StopBlEq
The leading vacuum growth rate and the guaranteed chiral growth rate supplied by the seed are respectively
\BegBlEq\label{eq:lc18-growth-rates}
 \vacGrowthRate\ll 0 =2\cc \pi\sqrt \ashift ,\qquad \lightPrimaryGrowthRate\ll 0 =2\cc \pi\sqrt \lightb .
\StopBlEq
The light-weight hypotheses in Proposition~\ref{prop:finite-seed-completion} give \bbd{{{\ashift}\over{4}}<\lightb \le \BigGrowth <\ashift \ebds}. Their significance is that they establish the hierarchy
\BegBlEq\label{eq:lc18-growth-hierarchy}
 \vacGrowthRate\ll 0 /2<\lightPrimaryGrowthRate\ll 0 \le2\cc \pi\sqrt{\BigGrowth }<\vacGrowthRate\ll 0 .
\StopBlEq
The first inequality ensures that the light chiral weights can supply faster exponential growth than the higher modular images of the vacuum. The last ensures that, away from threshold, the first vacuum image grows faster than the images of the physical primaries. In the auxiliary wing construction (\ref{eq:auxiliary-wing-pair}), we have the stronger bound \bbd{\lightb \ge {{\ashift}\over{2}}\ebds}.

The hierarchy of exponential growth rates is most conveniently exploited in the relative density, before introducing the Jacobian associated with the ordinary output coordinate \bbd{\outputcoord \ebds}. We therefore denote the contribution of the nontrivial modular images in (\ref{eq:subtracteddensity}) by
\BegBlEq\label{eq:lc18-relative-density}
 \reldens\ll \spin (\energy )=\sum\ll \rowindex \int \subtractedkernel\ll {\spin\rowindex} (\energy ,\argx )\seed\ll \rowindex (\argx )\,\dd\argx.
\StopBlEq
The ordinary seed density is recovered from this relative density by the change of integration variable (\ref{eq:ucoord}), together with the direct auxiliary subtraction:
\BegBlEq\label{eq:lc18-ordinary-density}
 \seedordinary\ll \spin (\outputcoord )=-\integratedRowDensity\ll \spin \compdens (\outputcoord )+{{2\reldens\ll \spin (\energy )}\over{\sqrt{2|\spin |+\outputcoord \uu 2}}}.
\StopBlEq
Our objective is to establish sufficiently rapid positive growth of the background density, uniformly in spin, in order to satisfy the abundance conditions (\ref{eq:budget}) at large shifted energy. We can separate the contributions that may supply the requisite positive exponential growth from those whose magnitudes grow more slowly.

Let \bbd{\physicalImage\ll \seedPrimaryIndex \uu {(1)}\ebds} denote the first modular image of the \bbd{\seedPrimaryIndex \ebds}th physical seed primary, with its multiplicity factored out, obtained from the \bbd{\denom =1\ebds} term of the kernel (\ref{eq:kernel}). The first images of the vacuum and the physical seed primaries will be treated explicitly. The remaining images can be controlled collectively using the estimate (\ref{eq:subtractedtail}). The higher vacuum images have magnitude \bbd{O(\energy e \uu {\vacGrowthRate\ll 0 \growthvar /2})\ebds}, while the higher images of the physical seed primaries have magnitude \bbd{O(\energy e \uu {\pi\sqrt{\BigGrowth }\growthvar })\ebds}. As we have already established, the images of the auxiliary subtractions (\ref{eq:lc16-subtraction-growth}) grow only as \bbd{O(\energy )\ebds}.

Away from threshold, the first vacuum image dominates the other contributions at sufficiently large shifted energy, since both of its chiral factors are bounded away from zero and its exponential growth rate exceeds those of the competing images.

In the complementary region adjacent to threshold, we exploit the light chiral weights. By choosing this strip sufficiently narrow, we can ensure that the oscillating factor associated with the opposite chiral weight remains positive. The exponential growth supplied by the light chiral weight then dominates the potentially negative contributions of the higher modular images.

The estimates for the two regions are given in Appendix~\ref{app:exteriorpositivity}. Putting them together, we find that at sufficiently large shifted energy,
\BegBlEq\label{eq:lc18-relative-margin}
 \reldens\ll \spin (\energy )\ge \relativeMarginConstant e\uu {\lightPrimaryGrowthRate\ll 0 \growthvar }
\StopBlEq
uniformly in spin, with the positive constant \bbd{\relativeMarginConstant \ebds} given in that appendix.

Let us now see what this gives us for the abundance condition (\ref{eq:budget}). Converting from the relative density to the ordinary seed density by (\ref{eq:ucoord}), we have only to contend with the auxiliary subtractions, which have bounded support, and the bounding function \bbd{\NavSpinBound{\responseenv\ll \spin }\ebds}, which grows polynomially (\ref{eq:envelope}). So for sufficiently large \bbd{\outsideCut \ge1\ebds} we have
\BegBlEq\label{eq:e08margin}
 \NavSeed{\seedordinary\ll \spin }(\outputcoord )-\NavSpinBound{\responseenv\ll \spin }(\outputcoord )\ge {{\relativeMarginConstant e\uu {\growthrate \sqrt \energy }}\over{\sqrt{2\energy }}}\qquad(\energy \ge \outsideCut ),\qquad
 \growthrate =\sqrt2\lightPrimaryGrowthRate\ll 0 >0.
\StopBlEq
Here we have enlarged \bbd{\outsideCut \ebds} if necessary. It is this bound, rather than the individual chiral growth rates used to establish it, that we shall need in choosing the normalization of the filler.

Thus the seed density alone satisfies the required lower bound at large shifted energy, with an exponentially growing margin. We still have to make up the shortfall at smaller shifted energies. In this bounded region the seed density is continuous and bounded, including at the scalar threshold, where \bbd{\seedordinary\ll 0 (0)=0\ebds}. The estimates in Appendix~\ref{subsec:threshold} also show that the seed density is absolutely integrable with the Boltzmann factor.

\subsubsection{Free-boson filler: A cheap way to gain weight}\label{subsec:homogeneous}
Where can we get some more slop? A convenient source is the compact free boson. At any radius we have a positive modular-invariant lattice sum. If we average over the radius, we preserve both positivity and modular invariance. The nonzero lattice vectors give us a continuum, while the zero vector, whose shifted energy does not depend on the radius, remains a discrete state.

Writing \bbd{\radparam =\log(\bosonradius /\sqrt{\stringalpha })\ebds}, we have the reduced lattice sum
\BegBlEq\label{eq:theta}
 \thetafun\ll \radparam (\modtau )=\sqrt \imtau \sum\ll {\latticeone ,\latticetwo \in\integers }e\uu {-\pi \imtau (\latticeone \uu 2e\uu {2\radparam }+\latticetwo \uu 2e\uu {-2\radparam })+2\cc \pi\cc \ii\retau\latticeone\latticetwo }.
\StopBlEq
The modular invariance of this expression follows by the usual Poisson-summation argument, which we give in Appendix~\ref{app:lattice}.

We are going to interpret the terms in this sum as contributions from Virasoro primaries at our chosen central charge \bbd{\central \ebds}, with
\BegBlEq\label{eq:lc19-lattice-energy}
 \energy ={{\stringalpha }\over{4}}(\bosonleftmomentum \uu 2+\bosonrightmomentum \uu 2),\qquad \spin =\latticeone\latticetwo ,
\StopBlEq
\BegBlEq\label{eq:lc19-lattice-weights}
 \leftwt ,\rightwt ={{\ashift}\over{2}}+{{\stringalpha }\over{4}}\bosonMomentumPair \uu 2,\qquad \bosonMomentumPair ={{\latticetwo}\over{\bosonradius}}\pm{{\latticeone\bosonradius}\over{\stringalpha }}.
\StopBlEq
Thus the whole lattice spectrum lies at or above the twist threshold, with the zero vector giving us a scalar at threshold.

Let us now average \bbd{\thetafun\ll \radparam \ebds} over \bbd{\radparam \ebds} with a positive normalized weight \bbd{\radiusweight (\radparam )\ebds}. As we will see, this gives us a strictly positive slop density in every nonzero-spin channel, right down to threshold. At scalar threshold we will need a further constant modular-invariant contribution. Convergence of the radius-averaged partition function requires sufficiently rapid decay of the averaging weight at large positive and negative \bbd{\radparam \ebds}. The absolute thermal lattice sum is bounded by
\BegBlEq\label{eq:lc19-thermal-bound}
 (1+\sqrt{{{2\cc\pi}\over{\invtemp}} }e\uu \radparam )(1+\sqrt{{{2\cc\pi}\over{\invtemp}} }e\uu {-\radparam }).
\StopBlEq
It therefore suffices to use an even, positive, continuous normalized weight bounded by a constant times \bbd{e\uu {-\radparam \uu 2/2}\ebds}. For definiteness, we use the centered Gaussian \bbd{\radiusweight (\radparam )=\pi\uu {-1/2}e\uu {-\radparam \uu 2}\ebds}. The explicit averaged thermal bound is given in Appendix~\ref{app:lattice}. 
To understand the ordinary slop density generated by radius averaging, consider first a nonzero-spin channel \bbd{\spin =\latticeone\latticetwo \ne0\ebds}. As the logarithmic radius \bbd{\radparam \ebds} varies, the shifted energy of each lattice vector varies while its spin remains fixed.

The shifted energy reaches its minimum value \bbd{\energy =|\spin |\ebds} at the logarithmic radius \bbd{\radiusmin =\hh \log|\latticetwo /\latticeone |\ebds}. In terms of our ordinary output coordinate \bbd{\outputcoord \ebds}, (\ref{eq:ucoord}), the trajectory of this lattice vector along the spin ray is given by
\BegBlEq\label{eq:lc19-radius-trajectory}
 \outputcoord =\sqrt{2|\spin |}|\sinh(\radparam -\radiusmin )|.
\StopBlEq
Thus the portion of the trajectory between threshold and coordinate \bbd{\outputcoord \ebds} corresponds to the interval of logarithmic radii between \bbd{\radiusmin -\radiusBranchDistance \ebds} and \bbd{\radiusmin +\radiusBranchDistance \ebds}, where, to shorten the following expressions, we write \bbd{\radiusBranchDistance =\operatorname{arsinh}(\outputcoord /\sqrt{2|\spin |})\ebds}. The integrated density contributed by this lattice vector and its derivative with respect to \bbd{\outputcoord \ebds}, the ordinary slop density, are respectively
\BegBlEq\label{eq:radiusdensity}
 \int\ll {\radiusmin -\radiusBranchDistance }\uu {\radiusmin +\radiusBranchDistance }\radiusweight (\radparam )\dd\radparam ,\qquad
 {{\radiusweight (\radiusmin +\radiusBranchDistance )+\radiusweight (\radiusmin -\radiusBranchDistance )}\over{\sqrt{2|\spin |+\outputcoord \uu 2}}}.
\StopBlEq
Since the averaging weight \bbd{\radiusweight \ebds} is everywhere positive, the ordinary slop density is strictly positive and continuous, including at threshold.

At fixed nonzero spin \bbd{\spin \ebds}, there are \bbd{2\divisorCount( |\spin |)\ebds} lattice vectors, where \bbd{\divisorCount( \latticetwo )\ebds} denotes the number of positive divisors of \bbd{\latticetwo \ebds}. Each contributes unit integrated density over the entire ray, by the normalization of \bbd{\radiusweight \ebds}. The resulting ordinary slop density is consequently positive and continuous throughout the nonzero-spin channel, with total integrated density \bbd{2\divisorCount( |\spin |)\ebds}.

The scalar channel behaves somewhat differently. The nonzero lattice vectors of spin zero lie on the two coordinate axes of the lattice, since \bbd{\latticeone\latticetwo =0\ebds}. Unlike the nonzero-spin vectors, these vectors approach threshold only as the radius tends to zero or infinity.

The ordinary slop density obtained by averaging their contributions is
\BegBlEq\label{eq:lc19-scalar-density}
 4\outputcoord \uu {-1}\sum\ll {\latticetwo \ge1}\radiusweight (\log(\sqrt2\cc \outputcoord /\latticetwo )).
\StopBlEq
As shown in Appendix~\ref{app:lattice}, this density is continuous and tends to zero as \bbd{\outputcoord \to0\ebds}. Thus the radius average, although sufficient to provide strictly positive slop at every nonzero-spin threshold, leaves a shortfall at scalar threshold.

The radius average produces no discrete contributions from nonzero lattice vectors: the radii giving any fixed shifted energy for such a vector form a set of measure zero. Only the zero vector survives as a discrete contribution.

We can remedy the shortfall by adding a constant to the reduced partition function. Of course a constant is modular invariant. What does a constant look like as a spectral distribution? From the Gaussian integral
\BegBlEq\label{eq:modconstant}
 1=2\sqrt{2 \imtau} \int\ll 0\uu \infty e\uu {-2\cc \pi \imtau\outputcoord\uu 2}\,\dd\outputcoord ,
\StopBlEq
we see that adding 1 to the reduced partition function amounts to adding a uniform density of \bbd{2\sqrt2\ebds} along the scalar ray. This takes care of our problem at scalar threshold.

\hypertarget{enav:addition}{}Let \bbd{\homdensity\ll \spin (\outputcoord )\ebds} be the ordinary density we get by combining the Gaussian radius average with this constant. We now have a continuous, strictly positive density on every ray, right down to threshold, with \bbd{\homdensity\ll 0 (0)=2\sqrt2\ebds}. On any bounded region of shifted energy and spin, \bbd{\homdensity \ebds} therefore has a positive minimum. By multiplying \bbd{\homdensity \ebds} by a sufficiently large constant, we can get as much slop as we like throughout that region.
We will call this positive modular-invariant contribution the filler.

Why not simply use this filler everywhere? The problem is that at nonzero spin \bbd{\spin \ebds} the total integrated density of the radius average is only \bbd{2\divisorCount( |\spin |)\ebds}. So by Cauchy--Schwarz, using the integrated density from (\ref{eq:radiusdensity}), for any positive normalization \bbd{\reservoirfactor \ebds},
\BegBlEq\label{eq:lc19-reciprocal-obstruction}
 \int\ll 0\uu \fillerRayCutoff {{\dd\thresholdcoord }\over{\reservoirfactor\cc \homdensity \ll \spin (\thresholdcoord )}}\geq{{\fillerRayCutoff \uu 2}\over{2\reservoirfactor\divisorCount( |\spin |)}}.
\StopBlEq

The right-hand side diverges as \bbd{\fillerRayCutoff \to\infty\ebds}. So no matter how large we make the normalization of the filler, the filler alone will never satisfy the reciprocal-integral condition (\ref{eq:budget}). This is why we need both sources of slop: the modular images of the vacuum and the seed give us the growth we need at large shifted energy, and the filler allows us to make up any shortfall at smaller shifted energies.

\hypertarget{enav:spinfamily}{}Putting the two together, we have the modular-invariant background distribution
\BegBlEq\label{eq:lc19-reference-distribution}
 \basepop +\reservoirfactor \diracDelta\ll {0,0} +\refpop ,
\StopBlEq
with ordinary density
\BegBlEq\label{eq:reference-filler-density}
 \refpopIndexed{\spin} (\outputcoord )=\seedordinary\ll \spin (\outputcoord )+\reservoirfactor\cc \homdensity \ll \spin (\outputcoord ).
\StopBlEq
Since the zero vector of the lattice gives us a scalar at threshold with multiplicity \bbd{\reservoirfactor \ebds}, we take \bbd{\reservoirfactor \ebds} to be a nonnegative integer. The nonzero lattice vectors and the constant invariant give us the continuous part \bbd{\reservoirfactor\cc \homdensity \ebds}. This completes Step C: we have constructed the family of backgrounds, and it remains to show that a sufficiently large normalization satisfies both abundance conditions.

\subsection{Step D: Sufficient abundance and choice of normalization}\label{subsec:spinabundance}
How large do we need to make \bbd{\reservoirfactor \ebds}? Recall that the two abundance conditions (\ref{eq:budget}) concern the lower bound on the discretisand, which in our case is
\BegBlEq\label{eq:lc20-lower-density}
 \normalizationLower{\reservoirfactor}(\thresholdcoord) =\seedordinary\ll \spin(\thresholdcoord) +\reservoirfactor\cc \homdensity \ll \spin(\thresholdcoord) -\responseenv\ll \spin(\thresholdcoord) .
\StopBlEq

We first establish that this lower bound can be made everywhere positive, with an integrable reciprocal.

In the bounded region \bbd{\energy \le \outsideCut \ebds}, the difference \bbd{\NavSeed{\seedordinary }-\NavSpinBound{\responseenv }\ebds} is bounded below, while the filler density \bbd{\NavPositiveAddition{\homdensity }\ebds} has a strictly positive minimum. There is therefore a nonnegative integer \bbd{\initialreservoir \ebds} sufficiently large that \bbd{\normalizationLower{\initialreservoir} \ge1\ebds} throughout this region.

Outside this region, the seed density alone already exceeds the bounding function \bbd{\responseenv \ebds} by the exponentially growing margin established in (\ref{eq:e08margin}). Since the filler density is positive, we have
\BegBlEq\label{eq:lc20-exterior-reciprocal}
 \normalizationLower{\initialreservoir}(\thresholdcoord)\uu {-1}\le {{\sqrt2}\over{\relativeMarginConstant}}\sqrt \energy \,e\uu {-\growthrate \sqrt \energy }
\StopBlEq
for \bbd{\energy \ge \outsideCut \ebds}. The exponential bound on the reciprocal of \bbd{\normalizationLower{\initialreservoir} \ebds} ensures convergence of its integral even after summing over all spins (see the comparison in equations~\ref{eq:lc32-ray-comparison} and \ref{eq:lc32-spin-summability}).

Having established positivity and convergence of the integral of the reciprocal density for \bbd{\initialreservoir \ebds}, we can now apply the normalization principle of Section~\ref{subsec:generalabundance}, giving
\BegBlEq\label{eq:lc20-abundance-limit}
 \lim\ll {\reservoirfactor \to\infty}\sum\ll \spin \int\ll 0\uu \infty \normalizationLower{\reservoirfactor}(\thresholdcoord) \uu {-1}\,\dd\thresholdcoord =0.
\StopBlEq
Both abundance conditions (\ref{eq:budget}) are consequently satisfied for every sufficiently large integer \bbd{\NavSpinNormalization{\reservoirfactor }\ebds}.

We are now in a position to choose \bbd{\reservoirfactor \ebds}. Let \bbd{\minimumNormalization \ebds} be the smallest nonnegative integer for which both abundance conditions (\ref{eq:budget}) are satisfied. We can use this value or any larger integer.

\hypertarget{enav:spinref}{}For any such choice, we finally have everything we need to carry out the simultaneous discretization: our discrete contribution
\BegBlEq\label{eq:lc20-discrete-reference}
 \NavFixedSpectrum{\fixedDiscreteSpectrum }=\basepop +\reservoirfactor \diracDelta\ll {0,0} ,
\StopBlEq
and our modular-completing background density, in sufficient abundance,
\BegBlEq\label{eq:lc20-continuous-reference}
 \refpop =\NavSeed{\seedordinary }+\reservoirfactor\cc \homdensity .
\StopBlEq
The multiplicity of scalar primaries at threshold in the completed spectrum is therefore
\BegBlEq\label{eq:thresholdcount}
 \text{Multiplicity of the threshold scalar}=\NavSpinNormalization{\reservoirfactor }.
\StopBlEq
This concludes Step D.

It is worth emphasizing that \bbd{\minimumNormalization \ebds} is a sufficient normalization for our particular construction. Whether modular invariance itself imposes a lower bound on the scalar threshold multiplicity is a separate question.

\heading{An explicit example of a background density satisfying the abundance condition}

For example, take \bbd{\central=13\ebds}, so that
\bbd{\ashift=1\ebds}, with an empty prescribed box and
two wing primaries of weights
\BegBlEq\label{eq:example-wing-weights}
 (\leftwt,\rightwt)=\left({1\over4},{5\over4}\right),
 \qquad
 \left({5\over4},{1\over4}\right),
\StopBlEq
each of multiplicity one. We use the subtraction profile
(\ref{eq:subtractionchi}) and the Gaussian filler of Section~\ref{subsec:homogeneous}.

Numerical estimation of the reciprocal integral in
(\ref{eq:budget}), using (\ref{eq:lc20-lower-density}),
gives \bbd{\abundanceError\ll 1\simeq0.182\ebds}, with \bbd{\abundanceparam\ebds} defined in (\ref{eq:epsilonK}) below, and with a positive lower density
throughout the sampled region.
At \bbd{\reservoirfactor=0\ebds} the reciprocal integral diverges
at the scalar threshold, so the numerical value of
the minimum is \bbd{\reservoirfactor\ll {\min}=1\ebds}.
In this example the abundance criterion is numerically satisfied
with just one scalar primary at threshold.

In this particular example, the
abundance criterion is summarized as
\BegBlEq\label{eq:spin:numerical}
 \begin{gathered}
 \reservoirfactor\ll {\min}=1,\qquad \abundanceError\ll 1\simeq0.182,\\
 (\abundanceError\ll 2,\abundanceError\ll 5,\abundanceError\ll {10},\abundanceError\ll {20})
 \simeq(0.158,0.124,0.098,0.072).
 \end{gathered}
\StopBlEq

\subsubsection{Large-\texorpdfstring{\bbd{\reservoirfactor\ebds}}{K} scaling of the compensation}\label{subsec:large-normalization}
The following estimates are a quantitative refinement of Step D.

The freedom to increase the filler normalization \bbd{\reservoirfactor \ebds} also gives us a useful perturbative interpretation of our construction. On any fixed bounded coordinate interval in a fixed spin channel, the filler density \bbd{\homdensity \ebds} has a strictly positive minimum. The background density and allowed discretisands therefore grow linearly with \bbd{\reservoirfactor \ebds}.

As the discretisand becomes more abundant, its discretization into intervals of unit integrated density becomes progressively finer. Although the number of intervals per unit coordinate length grows linearly with \bbd{\reservoirfactor \ebds}, the compensation generated by barycentrizing each interval is bounded by a quantity quadratic in its width, by our general compensation estimate following (\ref{eq:generalresponse}). The total compensation generated by discretizing a fixed bounded input region is thus \bbd{O(\reservoirfactor \uu {-1})\ebds}. The resulting power counting is summarized in the following table.
\begin{center}
\begin{tabular}{ll}
Quantity & Large-\bbd{\reservoirfactor \ebds} bound or scaling \\\hline
Seed density \bbd{\seedordinary \ebds} and unit filler density \bbd{\homdensity \ebds} & \bbd{O(1)\ebds} \\
Background density and discretisand \bbd{\refpop ,\pop \ebds} & \bbd{O(\reservoirfactor )\ebds} \\
Discretization interval width & \bbd{O(\reservoirfactor \uu {-1})\ebds} \\
Number of intervals per unit coordinate length & \bbd{O(\reservoirfactor )\ebds} \\
Compensation from one interval & \bbd{O(\reservoirfactor \uu {-2})\ebds} \\
Compensation from a fixed bounded input region & \bbd{O(\reservoirfactor \uu {-1})\ebds} \\
Total compensation \bbd{\totalCompensation [\pop ]\ebds} & \bbd{O(\reservoirfactor \uu {-1}(\log\reservoirfactor)\uu {\log\log\reservoirfactor+O(1)})\ebds}\\
Fixed-point perturbation \bbd{\delta\fixedpop \ebds} & \bbd{O(\reservoirfactor \uu {-1}(\log\reservoirfactor)\uu {\log\log\reservoirfactor+O(1)})\ebds}\\
Local relative perturbation \bbd{\delta\fixedpop /\refpop \ebds} & \bbd{O(\reservoirfactor \uu {-2}(\log\reservoirfactor)\uu {\log\log\reservoirfactor+O(1)})\ebds}
\end{tabular}
\end{center}
The global compensation estimate is governed by the reciprocal-integral abundance parameter
\BegBlEq\label{eq:epsilonK}
 \abundanceparam ={{\responseconstant }\over{8}}\sum\ll \spin \int\ll 0\uu \infty {{\dd\thresholdcoord }\over{\normalizationLower{\reservoirfactor}(\thresholdcoord) }},
\StopBlEq
which we have just shown in (\ref{eq:lc20-abundance-limit}) tends to zero as \bbd{\reservoirfactor \to\infty\ebds}. The estimates in the table describe the scaling with \bbd{\reservoirfactor \ebds} at fixed spin and ray coordinate. The compensation and fixed-point perturbation estimates also hold uniformly over the entire spectrum upon dividing the respective quantities by the \bbd{\reservoirfactor \ebds}-independent bounding function \bbd{\responseenv \ebds}, (\ref{eq:envelope}). The power counting is simple when we restrict our attention to a bounded region of the spectrum. When we sum over the entire spectrum, things are a little more complicated. In Appendix~\ref{app:abundancescaling} we establish
\BegBlEq\label{eq:lc20-scaling-bound}
 \abundanceparam={{(\log\reservoirfactor)\uu {\log\log\reservoirfactor+O(1)}}\over{\reservoirfactor}}.
\StopBlEq
The same asymptotic holds for \bbd{\|\totalCompensation[\pop]/\responseenv\|\ll \infty\ebds}, and hence for the weighted supremum of the fixed-point perturbation. The enhancement arises from the dilute filler at large input ray coordinate. The last three rows of the table are upper bounds at fixed output coordinate; the first two of those rows are sharp in the weighted supremum norm. The enhancement factors grow more slowly than any positive power of \bbd{\reservoirfactor \ebds}, so the local relative perturbation is bounded by \bbd{O(\reservoirfactor \uu {-2+\scalingTolerance })\ebds} for however small a positive \bbd{\scalingTolerance \ebds} we like.

So the more abundant we make our background slop, the smaller the bounds on the compensating slop become, not just relative to the background density but even in absolute magnitude at any fixed output coordinate! And the fixed-point theorem allows us to turn this very favorable perturbative situation into an exact cancellation of the slop.

\subsection{Step E: Exact integer completion}\label{sec:prescribed}\label{subsec:exactcensored}

We have now established the abundance conditions (\ref{eq:budget}) and all the other conditions needed to apply our simultaneous discretization construction, Proposition~\ref{prop:simultaneous}. The existence of its fixed point guarantees that we can discretize the discretisand \bbd{\fixedpop\ebds} while generating precisely the compensating slop for which the residual slop vanishes (\ref{eq:fixedpoint}).

The resulting modular-invariant spectrum is entirely discrete:
\BegBlEq\label{eq:lc21-completed-distribution}
 \basepop+\NavSpinNormalization{\reservoirfactor}\diracDelta\ll {0,0}+\NavDiscreteSpectrum{\discretize}[\fixedpop].
\StopBlEq
Each interval of unit integrated density has contributed one new primary (\ref{eq:lc11-discretization}). Within each spin channel, these primaries have distinct weights because their barycenters lie in the interiors of disjoint intervals.

Moreover, by the relation between our coordinate and the physical weights (\ref{eq:ucoord}), the twist of each newly generated primary is
\BegBlEq\label{eq:lc21-new-twist}
 \threshold\ll {\rm new}=\ashift+\bary\ll {\spin\intervalindex}\uu {\,2}>\ashift.
\StopBlEq
Thus the discretization has generated an infinite discrete population of superthreshold primaries while preserving the entire subthreshold seed.

We can now summarize the properties of the completed primary spectrum:
\begin{itemize}
\item Below threshold, the entire prescribed seed, including any auxiliary wing primaries, is preserved with its exact multiplicities.
\item At threshold, there are \bbd{\reservoirfactor\ebds} scalar primaries (\ref{eq:thresholdcount}) and no nonzero-spin primaries.
\item Above threshold, every occupied primary weight has unit multiplicity.
\end{itemize}
The resulting spectrum has a positive twist gap, since the finite subthreshold seed has strictly positive twists and all additional primaries have twists at least \bbd{\ashift>0\ebds}. Convergence of the partition function follows from our simultaneous discretization result, Proposition~\ref{prop:simultaneous}.

The vacuum numerator in the character decomposition (\ref{eq:introcharacterdecomp}) accounts for precisely one physical vacuum, irrespective of the position of its \bbd{(1,1)\ebds} term relative to threshold.\footnote{The \bbd{(1,1)\ebds} term lies at threshold for \bbd{\central=25\ebds} and above threshold for \bbd{1<\central<25\ebds}. It is part of the vacuum character.}
This concludes Step E and establishes Proposition~\ref{prop:finite-seed-completion}. Our \principalresult{} then follows by the previously described construction using auxiliary wing primaries.

We can also accommodate any finite list of prescribed primary weights, including weights at and above the twist threshold, with at least their prescribed multiplicities. The construction establishing this additional prescriptive freedom is given in Appendix~\ref{subsec:inclusion}.
The construction also realizes every finite pattern of optional subthreshold primaries in a bounded window while keeping the scalar gap fixed. We give this further illustration of prescriptive freedom in Appendix~\ref{app:finitepatterns}.

\section{Conclusions and discussion}\label{sec:conclusion}

One of the things we have learned from this construction is how much freedom remains in the spectrum of a conformal field theory when we impose only modular invariance at genus one and discreteness with positive integer multiplicities. At every real \bbd{\central>1\ebds}, we have found that we can prescribe the entire population of primaries within the open low-weight box (our \principalresult{}), and indeed within any bounded window below the twist threshold (Section~\ref{subsec:censoredpattern}). Even after making such a prescription, there is considerable freedom in the spectrum outside the prescribed region.

We expect the space of genuine conformal field theories at fixed central charge to consist of finite-dimensional families, the number of continuous parameters being governed by the number of marginal scalar operators. Indeed, generically we expect this number to be zero. The vast freedom in the spectrum that we have exhibited here is therefore unphysical, and its elimination must be accomplished by the additional constraints of associativity of the operator algebra. While one might previously have suspected this state of affairs, to our knowledge the present work gives the first demonstration of the extent of the freedom permitted by modular invariance and discreteness alone, through the arbitrary prescription of primary populations in a bounded region of the spectrum.

It is interesting to contrast this situation with that of holomorphic theories, where modular invariance is already enormously restrictive. At fixed central charge the partition function belongs to a finite-dimensional space of modular functions, and the specification of its polar part determines it up to an additive constant. In the nonholomorphic case we find a radically different situation: even after specifying the entire low-lying population of primaries, an enormous freedom remains in completing the spectrum.

There are two kinds of freedom in our results that are of interest in this connection: the freedom to prescribe spectral data and the freedom to make various choices in the construction itself. While we expect to lose much of the former upon imposing associativity, we may need to exploit a great deal of the latter in order to satisfy associativity at all.

Our purpose in this paper has been to give a sense of the range of spectra allowed by modular invariance and discreteness. In preparing for an existential study of associativity, however, it may be worthwhile to return to our modular construction and investigate systematically how much freedom we have at our disposal, both in specifying the spectrum and in the mathematical operations by which we construct it.

An interesting question in this regard is the extent to which the spectrum is determined by its low-energy data, as discussed by Kaidi and Perlmutter \cite{KP} (their Claim 6.2, concerning spectral determinacy absent fine-tuning for compact unitary irrational CFTs given the primaries of dimension at most \bbd{\ashift\ebds}; see Section~\ref{subsec:introhistory}). Our construction gives us considerable freedom even at fixed primary spectrum of dimension at most \bbd{\ashift\ebds} (Section~\ref{subsec:censoredpattern}). It would be interesting to understand what becomes of this freedom as we successively impose further consistency conditions.

We have restricted ourselves to the case of equal left and right central charges. We do not anticipate any fundamental obstruction to a similar construction in the presence of a gravitational anomaly, subject to the appropriate modular consistency conditions. However, the geometry of the subthreshold region is somewhat different, the estimates involving the two chiral factors of the modular kernel are no longer related by reflection, and the construction of the positive modular-invariant filler would have to be reconsidered. We leave the adaptation of these various ingredients to the interested reader.

We have not assumed parity invariance of the spectrum. If the prescribed spectral data are parity invariant, and we make all discretionary choices in the construction in a parity-invariant fashion, our fixed-point map is parity covariant. We may then restrict the allowed region to parity-even density perturbations, without sacrificing convexity or compactness, and thereby establish the existence of a parity-invariant discrete spectrum. This does not exclude the possibility of additional fixed points that break parity ``spontaneously,'' though the spontaneity here refers to the choice of solution to the modular bootstrap equations, rather than to the choice of state in a given physical theory.

\paragraph{The size of the partition function.} The discretization requires the background density to satisfy the two sufficient abundance conditions in (\ref{eq:budget}); for our chosen family of backgrounds, this may require a large integer normalization \bbd{\reservoirfactor\ebds}. Increasing \bbd{\reservoirfactor\ebds} increases the continuous filler \bbd{\reservoirfactor\cc \homdensity\ebds} in (\ref{eq:reference-filler-density}), while also adding \bbd{\reservoirfactor\ebds} physical scalar primaries at threshold, as counted in (\ref{eq:thresholdcount}). At \bbd{\modtau=\ii\imtau\ebds}, these threshold scalars contribute \bbd{\reservoirfactor\sqrt{\imtau}\ebds} to the reduced partition function. At the self-dual point \bbd{\imtau=1\ebds}, every other physical character contribution is nonnegative, including the full vacuum character, and hence
\BegBlEq\label{eq:author:thermodynamic-lower}
 {\NavReduced{\redF}} (\ii )\ge {\NavSpinNormalization{\reservoirfactor}} ,\qquad \partZ (\ii )\ge {{{\NavSpinNormalization{\reservoirfactor}} }\over{|\etaf (\ii )|\uu 2}}.
\StopBlEq
Thus the family in (\ref{eq:scalarfreegap}) has dimension gap \bbd{\spectralGap ={\NavAshift{\ashift}}\ebds} and no nonvacuum scalar below threshold, while \bbd{\partZ(\ii)\ebds} can be arbitrarily large as \bbd{\reservoirfactor\ebds} increases. This comparison concerns the limiting gap: Collier, Lin and Yin \cite{CLY}, Section~\AlienSection{4.1}{CLY} and Figure~15, obtain numerical degeneracy bounds for gaps strictly above \bbd{{\NavAshift{\ashift}}\ebds}, and those bounds diverge as the gap approaches \bbd{{\NavAshift{\ashift}}\ebds} from above; our corollary (\ref{eq:scalarfreegap}) attains the limiting gap. We know from the work of Hartman, Keller and Stoica \cite{HKS} that modular invariance can become quite constraining in the limit of large central charge, in the presence of a sufficiently sparse light spectrum. By taking the low-weight box to be empty and taking the central charge large, we may be able to approach the regime in which these constraints become important. This would be a particularly interesting regime to explore, as it may provide a meeting point between the existential and exclusionary modular bootstrap.

Although we have found that modular invariance places remarkably little restriction on the choice of primary population within the low-weight box, it may impose very severe restrictions on the thermodynamic cost of realizing that population. We would now like to know how much entropy we have to pay for a given choice of the spectrum in the box. Here the two approaches to the modular bootstrap could work very nicely together. We could use constructions such as ours to get upper bounds on the minimum possible value of \bbd{\partZ(\ii)\ebds}, and use the conventional modular bootstrap to get lower bounds.

In our construction \bbd{\minimumNormalization\ebds} is simply the smallest \bbd{\reservoirfactor\ebds} for which our abundance conditions (\ref{eq:budget}) are satisfied. There may be much more economical ways of constructing a spectrum with the same prescribed primaries. It would be interesting to know how much freedom of prescription we have if we fix the entropy as well as the central charge.

For any fixed finite \bbd{\reservoirfactor\ebds}, the unique vacuum and modular invariance give us the usual leading high-temperature asymptotics. A more difficult question is whether we can control the thermodynamics uniformly as we take a semiclassical limit.

Where in the gravitational spectrum have we put all the additional primaries? Both the threshold scalars and the primaries we get by discretizing the slop satisfy
\BegBlEq\label{eq:lc22-gravity-threshold}
\dimn-|\spin|\geq \ashift.
\StopBlEq
Using the semiclassical dictionary \cite{BH,KM}, \bbd{\bulkMass\cc \adsRadius=\cylinderenergy=\dimn-{{\central}\over{12}}\ebds}, we have
\BegBlEq\label{eq:gravityshift}
 \bulkMass\cc \adsRadius\ge|{\NavSpin{\spin}}|-{{1}\over{12}}.
\StopBlEq
So to leading semiclassical order we are putting these primaries in the black-hole region of the spectrum. The \bbd{1/12\ebds} comes from separating out the Virasoro descendants, as discussed in Section~\ref{subsec:sharedconventions}.

\subsection{Comparison of methods}\label{subsec:discussionmethod}
The results of Chang, Liu and Ma \cite[Theorem~2.2 and Proposition~2.3]{CLM} provide an instructive complement to ours. Their construction exploits the large-central-charge regime to obtain spectra with no nonvacuum primaries below the twist threshold, with controlled spins and multiplicities at the first nonvacuum level, and, in the family with dimension gap \bbd{\ashift+\shiftgap\ebds} for fixed nonnegative \bbd{\shiftgap\ebds}, with semiclassical thermodynamics.

Our construction exploits a different large parameter: the filler normalization \bbd{\reservoirfactor\ebds}. The freedom to increase this parameter independently of the central charge allows us to establish existence at every fixed real central charge greater than one, while prescribing the entire population of primaries within the open low-weight box (our \principalresult{}).

There is also a methodological difference. CLM restore modular invariance through successive discretizations of energy intervals. Our construction relies on the existence of a fixed point at which the residual slop from simultaneous discretization and modular restoration vanishes exactly.

Can we get the kind of control over the thermodynamics that CLM obtain, while retaining our freedom to prescribe the low-energy spectrum at fixed central charge?

{}

{}

There is also a more general lesson we might draw from our construction. By allowing ourselves some slop, we made the problem of constructing modular-invariant spectra much easier. When we discretized the slop, we needed to know two things about the compensating slop: where it would appear and how much of it there would be. We knew where it would appear from the support of the modular images (Section~\ref{sec:completion}), and we could bound how much there would be by arranging for moments to cancel (\ref{eq:lc11-interval-moment-canintervalation}). We could then get rid of the slop altogether by solving the fixed-point equation (\ref{eq:fixedpoint}). Can we do something similar with the associativity equations for the OPE?

{}

It would also be interesting to do the construction the other way around, starting with a discrete spectrum and restoring modular invariance at a fixed point by displacing the primary weights. The freedom in our mathematical choices (Appendix~\ref{app:constructionfreedom}) may be useful when we come to impose associativity.

\subsection{Further demands one could make of the spectrum}\label{subsec:outlook}
The existential and exclusion approaches to the modular bootstrap provide complementary information about the space of modular-invariant spectra. It would be interesting to bring these approaches together by investigating sufficient and necessary conditions for the same spectral prescriptions.

An interesting direction in relation to crossing is the extension of our existence result to infinite prescribed populations in the subthreshold wings. The particular completions constructed here have only finitely many primaries below the twist threshold: the prescribed finite seed, including any auxiliary wing primaries. Beyond its largest dimension both subthreshold wings are empty. The remaining freedom is of interest precisely because it allows us to ask which of the further demands one could make of the spectrum can be accommodated.

Let us consider what we might try to do with infinite prescriptions. We could start by prescribing an infinite sequence of primaries of fixed subthreshold twist, spaced very far apart in spin. If we can do this, how much closer together can we put them? Ultimately we would like to accommodate the kinds of spectra suggested by the large-spin analysis of four-point crossing.

The main difficulty here is to control the sum of the modular images of infinitely many primaries. Fortunately, Proposition~\ref{prop:simultaneous} already allows for an infinite prescribed spectrum, so we have only to find suitable modular-invariant background distributions.

The twist-accumulation theorem of Pal, Qiao and Rychkov \cite{PQR2023} tells us that in the presence of a positive twist gap there must be primaries accumulating in twist at the threshold as the spin goes to infinity. But from which side do they approach the threshold?

There is an interesting counterpart in two dimensions of the negative anomalous twists associated with gravitational attraction. In the Virasoro analytic bootstrap \cite{CGMP}, what adds at large spin is not the chiral conformal weight but the Liouville momentum. Writing \bbd{\central=1+6\liouvilleBackgroundCharge\uu 2\ebds} and \bbd{\leftwt\ll i=\liouvilleMomentum\ll i(\liouvilleBackgroundCharge-\liouvilleMomentum\ll i)\ebds}, with positive real momenta on the light branch and \bbd{\liouvilleMomentum\ll 1+\liouvilleMomentum\ll 2<\liouvilleBackgroundCharge/2\ebds}, we have
\BegBlEq\label{eq:lc24-liouville-addition}
 \leftwt\ll {12}=\leftwt\ll 1+\leftwt\ll 2-2\liouvilleMomentum\ll 1\liouvilleMomentum\ll 2.
\StopBlEq
The vacuum fusion kernel thus predicts asymptotic trajectories below the twist threshold. For identical external primaries the condition on the weight is \bbd{\leftwt<{{3\cc\ashift}\over{8}}\ebds}, since \bbd{\ashift={{\liouvilleBackgroundCharge\uu 2}\over{2}}\ebds}.

Rather remarkably, this is exactly the bound we found in Proposition~\ref{prop:finite-seed-completion}! In our case it came from a competition between the modular images of the vacuum and those of the light primaries; here it comes from the addition of Liouville momenta (\ref{eq:lc24-liouville-addition}). Is there a common mathematical origin of the two bounds?

In any case, the very primaries that have proved so useful to us in satisfying modular invariance are of the kind for which the fusion kernel predicts subthreshold trajectories. This gives us all the more reason to investigate infinite prescriptions in the wings.

Thus, while our construction demonstrates that modular invariance and spectral discreteness alone permit spectra with only finitely many subthreshold primaries, associativity may require infinite populations in the subthreshold wings. It would be interesting to determine which spectral requirements arising from crossing can be accommodated by existential modular constructions. Such investigations could help elucidate both the extent to which associativity restricts the prescriptive freedom exhibited in this paper and the extent to which that freedom may be useful in satisfying associativity itself.

Another interesting question is whether we can understand the difficulty of emptying the subthreshold wings in thermodynamic terms. In this connection the results of Dey, Pal and Qiao \cite{DPQ2025} on rotating thermodynamic universality may be illuminating. The freedom we have to prescribe a population of primaries may come at a considerable thermodynamic cost, and it would be interesting to understand whether this cost can be reduced by choosing different populations in the wings. Conversely, by demanding semiclassical thermodynamic behavior, we might learn something about which choices of microscopic spectral data can be realized without paying an enormous price in entropy.

What we have been doing in this paper, in one particular context, is exploring the geometry of theory space and its exterior. It is rather remarkable how much we can learn about physical theories by studying things that aren't physical theories! Another beautiful example of this philosophy is the work of Belin, de Boer, Jafferis, Nayak and Sonner \cite{BDJNS2024} on approximate conformal field theories.

We reflect that the mathematics we have developed over the past several centuries may have been, in Newton's metaphor, the mathematics of the seashore. We have accumulated a magnificent collection of pebbles and shells, and learned a great deal about their individual properties. The mathematics of the geometry, topology and convexity of theory space, may belong to the ocean itself. The tools with which we can begin to explore it are now coming into existence, and we ought to be prepared for the possibility that the mathematics of this exploration will bear very little resemblance to the mathematics with which we grew up. Perhaps it is time for us to put away childish things, and venture into the water.

\appendix
\section{Additional prescriptive freedom}\label{app:finitepatterns}

As we mentioned in the discussion (Section~\ref{sec:conclusion}), the freedom allowed by modular invariance and discreteness stands in striking contrast to the rigidity we expect of genuine conformal field theories.

The principal interest of the modular bootstrap is, of course, in what it tells us about \emm{actual CFTs}. Ultimately we would like to take spectra constructed by methods such as ours and see whether we can find OPE coefficients for them that satisfy associativity. It would be a great pity if, in making our construction mathematically convenient, we had thrown away precisely the spectra for which this was possible!

We can go back over our construction and see where we have made choices for the sake of convenience, and how much more freedom we might have if we made different choices. Here we will see what else we can ask of the spectrum itself, and in Appendix~\ref{app:constructionfreedom} we will look at the freedom we have in the mathematical operations by which we construct it.

\subsection{Finite inclusion}\label{subsec:inclusion}
Suppose there are some primaries we would particularly like to have in our spectrum, at whatever allowed spins and dimensions, and with whatever positive integer multiplicities. Can we arrange for them all to be there?

So far we have been putting primaries into our seed below the twist threshold. But why not put some in at or above the threshold as well? In fact, we can accommodate any finite list of primaries with positive left and right weights and integer spins.

After combining any coincident entries, let us put all these primaries into our discrete spectral distribution \bbd{\basepop\ebds}, along with the vacuum numerator, with one exception: the scalar at the twist threshold. We already have a means of supplying these scalars. We simply take \bbd{\reservoirfactor\ebds} at least as large as the prescribed multiplicity of the threshold scalar.

Do the primaries we have asked for supply the small chiral weights we need for Proposition~\ref{prop:finite-seed-completion}? If not, we can supply them ourselves by adding a scalar of positive dimension \bbd{\auxdim<{{3\cc\ashift}\over{4}}\ebds}, which we can take smaller than the twist of any of the prescribed primaries, if there are any.

The nice thing about putting additional primaries at or above threshold is that neither chiral factor in their modular images grows exponentially. So the competition between exponentials established in Step C is unaffected. Our abundance argument (Section~\ref{subsec:spinabundance}) goes through just as before.

What have we obtained? Below threshold, and at nonzero spin on the threshold, we get precisely the multiplicities we asked for, with the possible addition of our auxiliary scalar below threshold. At the scalar threshold we get \bbd{\reservoirfactor\ebds} primaries. And above threshold, the new primaries we produce by discretizing the slop simply join the ones we put there ourselves. In our positive completion coordinate \bbd{\outputcoord\ebds},
\BegBlEq\label{eq:e09:inclusion}
 \text{Final multiplicity}
 =
 \text{Prescribed multiplicity}
 +
 \intervalIndicator\ll {\{\outputcoord\text{ is an interval mean at spin }\spin\}}.
\StopBlEq
So whatever finite collection of primaries satisfying these conditions we would like our spectrum to contain, we can have them all, with at least the multiplicities we asked for, by taking a sufficiently large integer \bbd{\reservoirfactor\ebds}.

\subsection{Further finite spectral prescriptions}\label{subsec:censoredpattern}
\noindent\emm{Finite spectral prescriptions beyond the low-weight box.} Why restrict ourselves to the box? Recall that we have considerable freedom to choose the spins of the two auxiliary wing primaries in our \principalresult{}. However large a window in the space of conformal weights we are interested in, we can put both auxiliary primaries outside it by making their dimension \bbd{\oppositePrimarySpin+{{\ashift}\over{2}}\ebds} sufficiently large. Proposition~\ref{prop:finite-seed-completion} then permits an exact finite prescription throughout the subthreshold portion of that window, including an empty prescription. The finite-inclusion extension also permits exact prescriptions at nonzero-spin threshold weights. The scalar threshold multiplicity remains adjustable.

\noindent\emm{Prescriptive freedom at fixed gaps and threshold multiplicity.} Consider a prescribed scalar of dimension \bbd{\optionalGapDimension\ebds}, with \bbd{0<\optionalGapDimension<{{3\cc\ashift}\over{4}}\ebds}, and a finite collection of \bbd{\optionalPrimaryCount\ebds} distinct optional subthreshold primary weights whose twists exceed \bbd{\optionalGapDimension\ebds}. Each of these optional primaries can independently be included or omitted without changing either the dimension gap or the twist gap.

For each of the resulting \bbd{2\uu {\optionalPrimaryCount}\ebds} prescriptions, our construction supplies a sufficient filler normalization \bbd{\minimumNormalization(\optionalPatternBits)\ebds}, where \bbd{\optionalPatternBits\ebds} specifies which optional primaries are included. Taking
\BegBlEq\label{eq:e09:patterns}
 \NavSpinNormalization{\reservoirfactor}=\max\ll {\optionalPatternBits\in\{0,1\}\uu {\optionalPrimaryCount}}\NavSpinNormalization{\minimumNormalization}(\optionalPatternBits)<\infty
\StopBlEq
allows all these prescriptions to be realized with identical dimension gaps, twist gaps and scalar threshold multiplicities.

For example, at the central charge of Figure~\ref{fig:spectral-invader}, \bbd{\central=193\ebds}, prescribe a unit-multiplicity scalar of dimension two and consider the presence or absence of a unit-multiplicity primary of spin 1000 and twist 6.5. The latter has weights \bbd{(1003.25,3.25)\ebds}, outside the box but below the twist threshold. In both examples the scalar is light enough to satisfy both chiral inequalities:
\BegBlEq\label{eq:e05:numerical}
 \begin{gathered}
 \ashift=16,\qquad \dimn=1006.5\quad\text{(wing primary)},\\
 \leftmin=\rightmin=1<{{3\cc\ashift}\over{8}}=6.
 \end{gathered}
\StopBlEq
Taking the same sufficiently large \bbd{\reservoirfactor\ebds} in both cases, Proposition~\ref{prop:finite-seed-completion} gives us two spectra with exactly the desired primaries below threshold, and with dimension and twist gaps of two. Both spectra have precisely the same nonvacuum primaries of dimension at most \bbd{\ashift\ebds}: the scalar of dimension two and the \bbd{\reservoirfactor\ebds} scalars at threshold. Nevertheless, they differ in the presence of the prescribed wing primary.

\section{Simultaneous discretization under linear consistency conditions}\label{app:fixedpoint}\label{app:restorationconvergence}
The argument below applies equally to linear consistency equations \bbd{\consistencyFunctional\ll \consistencyIndex(\generalSpectralDistribution)=0\ebds} with \bbd{|\consistencyFunctional\ll \consistencyIndex(\spectralModification)|\le \consistencyBound\ll \consistencyIndex\thermalNorm{\spectralModification}{\consistencyTemperature\ll \consistencyIndex}\ebds} for finite \bbd{\consistencyBound\ll \consistencyIndex\ebds} and positive \bbd{\consistencyTemperature\ll \consistencyIndex\ebds}, provided the background distribution satisfies these equations and the modular completions of the individual interval modifications satisfy them with the support, kernel and abundance hypotheses of Proposition~\ref{prop:simultaneous} on rays \bbd{\energy\ll \rowindex(\thresholdcoord)=\channelOffset\ll \rowindex+\thresholdcoord\uu 2\ebds}, \bbd{\channelOffset\ll \rowindex\ge0\ebds}. Modular invariance is one such system.

\subsection{Regularity of the inverse integrated-density coordinate}\label{app:inverse-regularity}
Recall that the integrated density along a ray is the integral of the discretisand from threshold to the ray coordinate, and that \bbd{\inverseIntegratedDensity\ebds} is its inverse (we suppress the ray index here). The change of integration variable (\ref{eq:lc11-integrated-density}) \bbd{\dd\rankdummy=\pop\dd\thresholdcoord\ebds} gives \bbd{\NavInverse{\inverseIntegratedDensity}(\populationIntegrationCoord)-\NavInverse{\inverseIntegratedDensity}(\rankdummy)=\int\ll \rankdummy\uu \populationIntegrationCoord 1/\NavTrial{\pop}(\NavInverse{\inverseIntegratedDensity}(\inverseIntegrationDummy))\,\dd\inverseIntegrationDummy\ebds}, hence local absolute continuity (and local Lipschitz continuity wherever \bbd{\NavTrial{\pop}\ebds} has a positive local essential lower bound).

\subsection{Thermal summation}\label{app:thermal-summation}
The interval estimate (\ref{eq:taylor}) that controls the production of compensating slop also allows us to control the thermal properties of the discretized spectrum. For the Boltzmann factor \bbd{\boltzmannProbe\ll \rowindex(\thresholdcoord)=e\uu {-\invtemp(\channelOffset\ll \rowindex+\thresholdcoord\uu 2)}\ebds}, the elementary inequality \bbd{|(4\thermalDummy-2)e\uu {-\thermalDummy}|\le2\ebds} for nonnegative \bbd{\thermalDummy\ebds} gives the uniform second-derivative bound \bbd{|\boltzmannProbe\ll \rowindex''(\thresholdcoord)|\le2\invtemp\ebds}. Consequently, the interval estimate (\ref{eq:taylor}) gives, on any subset \bbd{\thermalIntervalSubset\ebds} of discretization intervals,
\BegBlEq\label{eq:e04:atomthermal}
 \sum\ll \thermalIntervalSubset\left|\boltzmannProbe\ll \rowindex(\NavMean{\bary})-\int\ll \interval \boltzmannProbe\ll \rowindex(\thresholdcoord)\pop\ll \rowindex(\thresholdcoord)\dd\thresholdcoord\right|\le {{\invtemp}\over{\pi\uu 2}}\sum\ll \thermalIntervalSubset \NavJacobian{\intervalReciprocalIntegral}.
\StopBlEq
Applying the preceding estimate to all discretization intervals gives the following bound on the thermal trace of the barycentrized spectrum, \bbd{\NavTrace{\primaryTrace\ll {\discretize[\pop]}}(\invtemp)\le \NavTrace{\primaryTrace\ll {\upperdens}}(\invtemp)+\invtemp \NavBudget{\reciprocalRoot\uu 2}/\pi\uu 2\ebds}, and bounds the thermal trace of the spectral modification by \bbd{|\NavTrace{\primaryTrace\ll {\spectralModification[\pop]}}(\invtemp)|\le\invtemp \NavBudget{\reciprocalRoot\uu 2}/\pi\uu 2\ebds}. The same estimates hold in absolute magnitude when spin-dependent unit phases are included.

To establish that the sum of all invariant interval modifications also satisfies the consistency equations, we need absolute convergence in the thermal norm (\ref{eq:lc11-thermal-norm}). Combining the preceding estimate with the bound on compensating slop (\ref{eq:generalresponse}), we obtain the following upper bound on the sum of the thermal norms of the invariant interval modifications:
\BegBlEq\label{eq:lc27-absolute-thermal}
 2\primaryTrace\ll {\upperdens}(\invtemp)+\invtemp \NavBudget{\reciprocalRoot\uu 2}/\pi\uu 2+\NavAbundance{\abundanceError} \primaryTrace\ll {\responseenv}(\invtemp)<\infty.
\StopBlEq
All three terms are finite by our hypotheses. Absolute convergence of the thermal sum therefore allows us to pass from the invariance of individual interval modifications to the invariance of their sum in every linear consistency equation.
{}

We can also control the omitted contributions in the thermal norm uniformly over all allowed discretisands. The convergence of the integral of the reciprocal lower bound \bbd{\lowerdens\uu {-1}\ebds} and the convergence of the thermal integral of the upper bound \bbd{\upperdens\ebds} allow us to restrict attention to a finite coordinate region outside which both \bbd{\sum\ll \rowindex\int \lowerdens\ll \rowindex(\thresholdcoord)\uu {-1}\dd\thresholdcoord\ebds} and \bbd{\sum\ll \rowindex\int e\uu {-\invtemp \energy\ll \rowindex(\thresholdcoord)}\upperdens\ll \rowindex(\thresholdcoord)\dd\thresholdcoord\ebds} are arbitrarily small. The fixed-index construction of Section~\ref{subsec:generalabundance} then allows us to retain a common finite set of discretization intervals for all allowed discretisands. Applying the preceding estimates to the omitted intervals gives the required uniform thermal-tail bounds.

The bound on the interval widths (Section~\ref{subsec:generalabundance}) also gives us a useful thermal estimate. Since \bbd{|\NavMean{\bary}-\thresholdcoord|\leq \NavBudget{\reciprocalRoot}\ebds} throughout each interval, we have \bbd{\NavMean{\bary}\uu 2\geq \thresholdcoord\uu 2/2-\NavBudget{\reciprocalRoot\uu 2}\ebds}. Integrating over the intervals, we obtain
\BegBlEq\label{eq:lc27-width-thermal}
 \NavTrace{\primaryTrace\ll {\discretize[\pop]}}(\invtemp)\le e\uu {\invtemp \NavBudget{\reciprocalRoot\uu 2}}\NavTrace{\primaryTrace\ll {\upperdens}}(\invtemp/2).
\StopBlEq
This establishes convergence and gives uniform control of the thermal tails.

\subsection{Compactness and the fixed point}\label{app:compactness-fixedpoint}
\noindent\emm{Proof of Proposition~\ref{prop:simultaneous}.} \hypertarget{enav:normalized}{}As in Section~\ref{sec:generalmethod}, we work with the normalized perturbation and compensation,
\BegBlEq\label{eq:lc28-normalized-map}
 \perturb ={{\pop -\refpop }\over{\responseenv }},\qquad \normalizedMap (\perturb )={{\totalCompensation [\refpop +\responseenv\cc \perturb ]}\over{\responseenv }}.
\StopBlEq
We want to find a fixed point of \bbd{\normalizedMap \ebds} among functions satisfying \bbd{|\perturb |\leq1\ebds}. We use the real Hilbert space \bbd{\weightedHilbert \ebds} defined by the inner product (\ref{eq:lc14-inner-product}), identifying functions that agree almost everywhere. Convergence of the thermal integral of \bbd{\responseenv \ebds} ensures that every allowed perturbation belongs to this space. We define the allowed region
\BegBlEq\label{eq:e04:space}
 \allowedRegion=\{\perturb \in\weightedHilbert :|\perturb |\le1\}.
\StopBlEq
Clearly \bbd{\allowedRegion\ebds} is nonempty, closed, bounded and convex. In establishing compactness we will make use of the tail estimates of Sections~\ref{subsec:generalabundance} and~\ref{app:thermal-summation} for the normalized compensation.
 Our general compensation estimate (\ref{eq:generalresponse}) gives \bbd{\|\normalizedMap (\perturb )\|\ll \infty\le\abundanceError \le1\ebds}, so the abundance conditions already ensure that \bbd{\normalizedMap \ebds} maps the allowed region into itself. To apply Schauder's theorem, it remains to establish continuity of this map and relative compactness of its image in the Hilbert-space norm.

Suppose that the normalized density perturbations \bbd{\NavDeviation{\perturb \ll \compactSequenceIndex }\ebds} converge weakly to \bbd{\NavDeviation{\perturb }\ebds} in \bbd{\NavHilbert{\weightedHilbert }\ebds}. Weak convergence does not require the functions to approach their limit pointwise, or even in the Hilbert-space norm. What it does require is that their inner products with every fixed test function in the Hilbert space converge to the corresponding inner product with the limit.

This notion of convergence is well suited to our discretization procedure. The endpoints of the discretization intervals are determined not by the local values of the discretisand, but by its integrated density. We therefore need to establish convergence of the integrated densities \bbd{\NavIntegrated{\poprank \ll {\rowindex ,\compactSequenceIndex }}(\raySegmentLimit )\ebds} and of their inverses, which give the locations of the discretization boundaries. For any finite \bbd{\raySegmentLimit \ebds} the test function \bbd{\continuityTest \ll {\rowindex,\raySegmentLimit}\ebds} defined in (\ref{eq:lc14-weak-probe}) belongs to \bbd{\NavHilbert{\weightedHilbert }\ebds}. This test function cancels the Boltzmann factor and allows us to integrate along the spin-\bbd{\rowindex \ebds} ray from \bbd{0\ebds} to \bbd{\raySegmentLimit \ebds}. By weak convergence we therefore have
\BegBlEq\label{eq:lc28-integrated-limit}
 \NavIntegrated{\poprank \ll {\rowindex ,\compactSequenceIndex }}(\raySegmentLimit )\longrightarrow \NavIntegrated{\poprank \ll \rowindex }(\raySegmentLimit ).
\StopBlEq
The integrals are finite since \bbd{\upperdens \ebds} is integrable with the Boltzmann factor at every positive temperature and the Boltzmann factor is bounded away from zero on finite segments.

By strict monotonicity of the integrated densities, the inverses converge pointwise, and by our Cauchy--Schwarz bound (Section~\ref{subsec:generalabundance})
\BegBlEq\label{eq:lc28-inverse-equicontinuity}
 |\NavInverse{\inverseIntegratedDensity \ll {\rowindex ,\compactSequenceIndex }}(\rankdummy )-\NavInverse{\inverseIntegratedDensity \ll {\rowindex ,\compactSequenceIndex }}(\populationIntegrationCoord )|\leq \NavBudget{\reciprocalRoot }\sqrt{|\rankdummy -\populationIntegrationCoord |},
\StopBlEq
they converge locally uniformly. So the barycenters converge, and so do the integrals over the discretization intervals against continuous test functions on the common compact interval.

Let us look at what happens to the compensation from a single interval \bbd{[\intervalindex ,\intervalindex +1]\ebds} in the integrated-density coordinate. All the inverse values for this interval lie between \bbd{0\ebds} and \bbd{\commonIntervalExtent =\NavBudget{\reciprocalRoot }\sqrt{\intervalindex +1}\ebds}. We want convergence of the normalized compensation uniformly over the whole output spectrum.

To control the effect of changes in the inverse function on the compensation, it would be useful to have a uniform bound on the first input derivative of the normalized compensation kernel. Our general kernel estimate, however, bounds its second input derivative.\footnote{We impose the usual measurability requirement on the kernels as functions of their two arguments together. Except on a common set of output coordinates of measure zero, we require continuity in the input coordinate down to zero, and twice differentiability and the stated bound on the second derivative everywhere on the positive input axis.} The vanishing first moment of the spectral modification associated with each interval allows us to overcome this difficulty: we can subtract any linear function of the input coordinate from the kernel without changing the compensation generated by the interval. In particular, replacing the kernel by \bbd{\responseKernel\ll {\outrow\rowindex} (\outputcoord ,\thresholdcoord )-\thresholdcoord \responseKernel\ll {\outrow\rowindex,\thresholdcoord} (\outputcoord ,\commonIntervalExtent /2)\ebds} makes its first input derivative vanish at the midpoint of the common region \bbd{[0,\commonIntervalExtent ]\ebds}. Our second-derivative estimate then bounds the first derivative of this modified kernel, after normalization by \bbd{\NavBound{\responseenv \ll \outrow }\ebds}, by \bbd{\responseconstant \commonIntervalExtent /2\ebds} throughout that region. Comparing its value at the interval barycenter with its integral in the inverse coordinate consequently gives
\BegBlEq\label{eq:e04:intervallimit}
 \left\|{{\NavIntervalComp{\bandresponse\ll {\cdot,\rowindex\intervalindex} }[\NavTrial{\pop }\ll \compactSequenceIndex ]-\NavIntervalComp{\bandresponse\ll {\cdot,\rowindex\intervalindex} }[\NavTrial{\pop }]}\over{\NavBound{\responseenv }}}\right\|\ll \infty
 \le \responseconstant \commonIntervalExtent \,\|\NavInverse{\inverseIntegratedDensity \ll {\rowindex ,\compactSequenceIndex }}-\NavInverse{\inverseIntegratedDensity \ll \rowindex }\|\ll {L\uu \infty[\intervalindex ,\intervalindex +1]}\longrightarrow0.
\StopBlEq
The uniform bound on the compensation generated by omitted intervals allows us to extend the convergence established for individual intervals, (\ref{eq:e04:intervallimit}), to the entire compensation map:
\BegBlEq\label{eq:e04:weaklimit}
 \NavDeviation{\perturb \ll \compactSequenceIndex }\rightharpoonup \NavDeviation{\perturb }\quad\Longrightarrow\quad
 \|\NavMap{\normalizedMap }(\NavDeviation{\perturb \ll \compactSequenceIndex })-\NavMap{\normalizedMap }(\NavDeviation{\perturb })\|\ll \infty\to0.
\StopBlEq
From the definition of the inner product (\ref{eq:lc14-inner-product}) we have
\BegBlEq\label{eq:hilbert-uniform-bound}
 \|\perturb\|\ll {\weightedHilbert}\uu {2}\leq \|\perturb\|\ll \infty\uu {2}\sum\ll {\spin}\int\ll 0\uu \infty \dd\thresholdcoord\,\responseenv\ll \spin(\thresholdcoord)e\uu {-\hilbertTemperature\energy\ll \spin(\thresholdcoord)}.
\StopBlEq
The sum and integral on the right are finite by convergence of the thermal integral, so uniform convergence also implies convergence in the Hilbert-space norm.

We can now exploit the weak compactness of the allowed region \bbd{\NavDomain{\allowedRegion}\ebds}. Every sequence of allowed normalized density perturbations has a weakly convergent subsequence, with its limit still in the allowed region. By the result just established, the images of this subsequence under the compensation map converge uniformly, and hence also in the Hilbert-space norm.
Thus the compensation map converts the weak compactness of its domain into strong compactness of its image. Moreover, since norm convergence implies weak convergence, the same result establishes norm continuity of \bbd{\NavMap{\normalizedMap }\ebds}.
{}

All the hypotheses of Schauder's fixed-point theorem \cite{SB-Schauder1930} are now satisfied. There is therefore an allowed normalized density perturbation \bbd{\fixedNormalizedPerturbation \ebds} satisfying \bbd{\fixedNormalizedPerturbation =\normalizedMap (\fixedNormalizedPerturbation )\ebds}.

In terms of the discretisand \bbd{\fixedpop =\refpop +\responseenv \fixedNormalizedPerturbation \ebds}, this is precisely our original consistency equation (\ref{eq:fixedpoint}):
\BegBlEq\label{eq:lc28-fixed-density}
 \fixedpop =\refpop +\totalCompensation [\fixedpop ].
\StopBlEq
Let us return to our spectral distribution (\ref{eq:sb:mixed}),
\BegBlEq\label{eq:lc28-mixed-spectrum}
 \generalSpectralDistribution \ll \pop =\NavFixedSpectrum{\fixedDiscreteSpectrum }+\NavDiscreteSpectrum{\discretize }[\NavTrial{\pop }]+\remainingSlop ,\qquad \remainingSlop =\refpop -\pop +\totalCompensation [\pop ].
\StopBlEq
By construction, this satisfies the consistency equations for every allowed \bbd{\pop \ebds}. But at the fixed point \bbd{\fixedpop \ebds} we have
\BegBlEq\label{eq:lc28-zero-slop}
 \remainingSlopFor{\fixedpop} =\refpop -\fixedpop +\totalCompensation [\fixedpop ]=0.
\StopBlEq
So all the slop is gone, and we are left with
\BegBlEq\label{eq:lc28-discrete-spectrum}
 \generalSpectralDistribution \ll {\fixedpop }=\NavFixedSpectrum{\fixedDiscreteSpectrum }+\NavDiscreteSpectrum{\discretize }[\fixedpop ].
\StopBlEq
We have our original discrete spectral distribution and a new set of discrete contributions, each of unit multiplicity, and the consistency equations are satisfied exactly.

Since the discretisand is positive, each new discrete contribution lies strictly inside its own discretization interval. The new contributions are therefore distinct within each channel, though they may coincide with discrete contributions of the original distribution at positive coordinate. Only finitely many primaries can therefore occur below any finite energy. This completes the proof.\nobreak\hfill\bbd{\square\ebds}

\section{Modular invariance and thermal bound of the auxiliary lattice}\label{app:lattice}
The modular invariance of the auxiliary lattice function \bbd{\thetafun\ll \radparam\ebds}, (\ref{eq:theta}), follows from two-dimensional Gaussian Poisson summation. The Gaussian matrix \bbd{\left(\begin{smallmatrix}\imtau e\uu {2\radparam}&-\ii\retau\\-\ii\retau&\imtau e\uu {-2\radparam}\end{smallmatrix}\right)\ebds} has determinant \bbd{|\modtau|\uu 2\ebds}, and its inverse, with the axes exchanged, is the corresponding matrix at \bbd{-1/\modtau\ebds}. Integer spin ensures translation invariance. Since these properties hold at every radius, modular invariance is preserved by radius averaging.

The elementary Gaussian sum estimate \bbd{\sum\ll {\latticetwo\in\integers}e\uu {-\latticeGaussianRate\latticetwo\uu 2}\le1+\sqrt{{{\pi}\over{\latticeGaussianRate}}}\ebds} for positive \bbd{\latticeGaussianRate\ebds} gives the following bound on the absolute thermal lattice sum, as used in (\ref{eq:lc19-thermal-bound}):
\BegBlEq\label{eq:lc29-thermal-bound}
 (1+\sqrt{{{2\cc\pi}\over{\invtemp}}}e\uu \radparam)(1+\sqrt{{{2\cc\pi}\over{\invtemp}}}e\uu {-\radparam}).
\StopBlEq
Convergence of the radius-averaged partition function consequently follows from the Gaussian decay of the averaging weight. For our chosen weight \bbd{\radiusweight(\radparam)=\pi\uu {-1/2}e\uu {-\radparam\uu 2}\ebds}, the averaged thermal lattice sum is bounded by
\BegBlEq\label{eq:lc29-averaged-bound}
 1+2e\uu {1/4}\sqrt{{{2\cc\pi}\over{\invtemp}}}+{{2\cc\pi}\over{\invtemp}}.
\StopBlEq

For the scalar density \bbd{4\outputcoord\uu {-1}\sum\ll {\latticetwo\ge1}\radiusweight(\log(\sqrt2\cc \outputcoord/\latticetwo))\ebds} of (\ref{eq:lc19-scalar-density}), we have the following endpoint estimate. The Gaussian decay of the averaging weight ensures locally uniform convergence of this sum for positive \bbd{\outputcoord\ebds}. To examine its behavior near threshold, we write \bbd{\outputcoord=e\uu {-\scalarThresholdLog}/\sqrt2\ebds}. The density is then bounded above by
\BegBlEq\label{eq:lc29-scalar-threshold-bound}
 4\sqrt{2/\pi} e\uu {\scalarThresholdLog-\scalarThresholdLog\uu 2/2}\sum\ll {\latticetwo\ge1}e\uu {-(\log \latticetwo)\uu 2/2}.
\StopBlEq
This bound goes to zero as \bbd{\scalarThresholdLog\to\infty\ebds}.

\section{Proof of the spectral identity}\label{subsec:threshold}
Let us calculate the spin-\bbd{\spin \ebds} Fourier coefficient of the modular sum (\ref{eq:subtractedpoincare}) and write it as a Laplace transform in \bbd{\energy \ebds}. Since the zeroth moment of \bbd{\seed\ll \rowindex \ebds} vanishes, the identity coset gives
\BegBlEq\label{eq:lc30-1}
 \sqrt \imtau \,e\uu {2\cc \pi\cc \ii \rowindex \retau }\int e\uu {-2\cc \pi \argx \imtau }\,\seed\ll \rowindex (\argx )\,\dd\argx.
\StopBlEq
This is just our original spectral contribution to the partition function. The other cosets give rise to the continuum described by the kernel \bbd{\subtractedkernel \ll {\spin \rowindex }(\energy ,\argx )\ebds} in (\ref{eq:completion}).

We label the nonidentity cosets by their lower rows \bbd{(\denom ,\residueClass +\denom \integerLimitIndex )\ebds}, with \bbd{\denom >0\ebds}, \bbd{\residueClass \ebds} running over the invertible residues modulo \bbd{\denom \ebds}, and \bbd{\integerLimitIndex \ebds} over the integers. Let \bbd{\lcResidueInverse \ll \residueClass \ebds} be an inverse of \bbd{\residueClass \ebds} modulo \bbd{\denom \ebds} and put
\BegBlEq\label{eq:lc30-2}
 \cosetcoord =\retau +{{\residueClass}\over{\denom}} +\integerLimitIndex .
\StopBlEq
Then
\BegBlEq\label{eq:lc30-3}
 \modtrans\modtau={{\lcResidueInverse \ll \residueClass }\over{\denom }}-{{1}\over{\denom \uu 2(\cosetcoord +\ii \imtau )}}.
\StopBlEq
The dependence on \bbd{\residueClass \ebds} is now isolated in the first term. To extract the spin-\bbd{\spin \ebds} Fourier coefficient, we use the sum over \bbd{\integerLimitIndex \ebds} to unfold the integral over one period of \bbd{\retau \ebds} into an integral over the whole real \bbd{\cosetcoord \ebds}-axis. From (\ref{eq:subtractedpoincare}) we get a phase \bbd{e\uu {2\cc \pi\cc \ii \rowindex \lcResidueInverse \ll \residueClass /\denom }\ebds}. Substituting \bbd{\retau =\cosetcoord -\residueClass /\denom -\integerLimitIndex \ebds} in the Fourier projection, and recalling that \bbd{\spin \ebds} is an integer, we get another phase \bbd{e\uu {2\cc \pi\cc \ii \spin \residueClass /\denom }\ebds}. Putting the two together and summing over the invertible residues \bbd{\residueClass \ebds}, we recover exactly the Kloosterman sum \bbd{\kloosum (\spin ,\rowindex ;\denom )\ebds} of (\ref{eq:kernel}); see also (\ref{eq:lc15-kloosterman}).

It remains to do the Fourier integral of the function
\BegBlEq\label{eq:subtractedH}
 \poincareintegrand \ll \denom (\cosetcoord ;\argx ,\rowindex )={{\sqrt \imtau }\over{\denom \sqrt{\cosetcoord \uu 2+\imtau \uu 2}}}
 \left[e\uu {-2\cc \pi(\argx \imtau +\ii \rowindex \cosetcoord )/(\denom \uu 2(\cosetcoord \uu 2+\imtau \uu 2))}-1\right].
\StopBlEq
Using \bbd{|e\uu \lcExponentialArgument -1|\leq |\lcExponentialArgument |e\uu {|\lcExponentialArgument |}\ebds}, we have
\BegBlEq\label{eq:lc30-4}
 |\poincareintegrand \ll \denom |\leq \boundConstant \denom \uu {-3}(1+\cosetcoord \uu 2)\uu {-1},
\StopBlEq
uniformly on compact input supports and locally uniformly in \bbd{\imtau >0\ebds}. Since there are \bbd{\totient(\denom )\ebds} invertible residue classes at denominator \bbd{\denom \ebds}, and \bbd{\sum\totient(\denom )/\denom \uu 3<\infty\ebds}, this bound ensures absolute convergence of both the modular sum and the unfolded integrals. Modular invariance follows from the permutation of the cosets under right multiplication.

We wish to express the Fourier transform of \bbd{\poincareintegrand \ll \denom \ebds}, (\ref{eq:subtractedH}), as a Laplace transform in the shifted output energy. A Gaussian representation separates the temperature and Fourier variables, since
\BegBlEq\label{eq:lc30-5}
 {{\argx \imtau +\ii \rowindex \cosetcoord }\over{\cosetcoord \uu 2+\imtau \uu 2}}={{\argx +\rowindex }\over{2(\imtau -\ii \cosetcoord )}}+{{\argx -\rowindex }\over{2(\imtau +\ii \cosetcoord )}}.
\StopBlEq
The complex Gaussian integral gives
\hypertarget{display:uh8:1}{}\BegBlEq\label{eq:lc30-6}
 \poincareintegrand \ll \denom ={{\sqrt \imtau }\over{\denom }}\int\ll {\reals\uu 2}e\uu {-\pi(\imtau -\ii \cosetcoord )\gausscoordA \uu 2-\pi(\imtau +\ii \cosetcoord )\gausscoordB \uu 2}
 \big[e\uu {(2\cc \pi\cc \ii /\denom )(\sqrt{\argx +\rowindex }\gausscoordA +\sqrt{\argx -\rowindex }\gausscoordB )}-1\big]\dd \gausscoordA \dd \gausscoordB  .
\StopBlEq
The Gaussian factor depends on \bbd{\imtau ,\cosetcoord \ebds} through the combinations
\BegBlEq\label{eq:lc30-7}
 \energy =(\gausscoordA \uu 2+\gausscoordB \uu 2)/2,\qquad \continuousFourierSpin =(\gausscoordA \uu 2-\gausscoordB \uu 2)/2,
\StopBlEq
and becomes \bbd{\exp(-2\cc \pi \imtau \energy +2\cc \pi\cc \ii \cosetcoord \continuousFourierSpin )\ebds}. We recognize the Boltzmann factor for shifted output energy and the Fourier phase for output spin, which is still continuous at this stage. Since the Gaussian factor is even in both variables, averaging the remaining factor over the four sign choices produces precisely \bbd{\cosineBracketIndexed (\energy ,\continuousFourierSpin ;\argx ,\rowindex )\ebds} in (\ref{eq:kernel}). Changing variables in each quadrant, with Jacobian \bbd{1/(2\sqrt{\energy \uu 2-\continuousFourierSpin \uu 2})\ebds}, we find that \bbd{\poincareintegrand \ll \denom \ebds} is the inverse Fourier transform of
\BegBlEq\label{eq:subtractedFourier}
 \fourierLaplaceTransform \ll \denom (\continuousFourierSpin )={{2\sqrt \imtau }\over{\denom }}\int\ll {|\continuousFourierSpin |}\uu \infty e\uu {-2\cc \pi \imtau \energy }\cosineBracketIndexed (\energy ,\continuousFourierSpin ;\argx ,\rowindex ){{\dd \energy }\over{\sqrt{\energy \uu 2-\continuousFourierSpin \uu 2}}}.
\StopBlEq
The spectral identity requires us to evaluate the Fourier transform of \bbd{\poincareintegrand \ll \denom \ebds}, (\ref{eq:subtractedH}), at individual integer spins. We therefore wish to establish the Fourier identity pointwise, rather than merely almost everywhere.

The elementary cosine bounds give
\BegBlEq\label{eq:subtractedbracket}
 |\cosineBracketIndexed |\le {{4\pi\uu 2\max(|\argx +\rowindex |,|\argx -\rowindex |) \energy }\over{\denom \uu 2}} e\uu {2\cc \pi\sqrt{\censoredbound }\growthvar /\denom }.
\StopBlEq
Here \bbd{\censoredbound =\max(0,-\argx -\rowindex ,-\argx +\rowindex )\ebds}, and for continuous Fourier variable \bbd{\continuousFourierSpin \ebds}, \bbd{\growthvar =\sqrt{\energy +\continuousFourierSpin }+\sqrt{\energy -\continuousFourierSpin }\ebds}. As in our abundance argument (Section~\ref{subsec:spinabundance}), \bbd{\censoredbound \ebds} controls the possible exponential growth arising from the negative chiral input quantities.

Expressing the integral defining \bbd{\fourierLaplaceTransform \ll \denom \ebds}, (\ref{eq:subtractedFourier}), in the coordinate \bbd{\outputcoord =\sqrt{\energy -|\continuousFourierSpin |}\ebds}, we have \bbd{\energy \,\dd \energy /\sqrt{\energy \uu 2-\continuousFourierSpin \uu 2}\le2\sqrt \energy \,\dd \outputcoord \ebds}. The absolute integrand is consequently bounded by \bbd{\lcFourierTemperatureBound  \denom \uu {-3}e\uu {-\pi \imtau (|\continuousFourierSpin |+\outputcoord \uu 2)}\ebds}. This bound establishes both integrability of \bbd{\fourierLaplaceTransform \ll \denom \ebds} and, by dominated convergence, its continuity in the real Fourier variable \bbd{\continuousFourierSpin \ebds} (including zero, off the single endpoint). Since \bbd{\poincareintegrand \ll \denom \ebds} is also integrable, Fourier inversion identifies \bbd{\fourierintegrand \ll \denom (\continuousFourierSpin )=\fourierLaplaceTransform \ll \denom (\continuousFourierSpin )\ebds} at every real \bbd{\continuousFourierSpin \ebds}, justifying in particular its evaluation at every integer output spin. The bound (\ref{eq:subtractedbracket}) also establishes absolute convergence of the thermal integral of the kernel after summing over integer output spins and integrating against input spectral distributions supported on a finite energy interval, with finite integral of the absolute value of their density. Using the bound on the Kloosterman sum \bbd{\kloosum (\spin ,\rowindex ;\denom )\ebds}, (\ref{eq:kernel}), we obtain the modular-image tail estimate
\BegBlEq\label{eq:subtractedtail}
 \left|2\sum\ll {\denom \ge \lcModularTailStart }{{\NavKloosterman{\kloosum}}\over{\denom }} \cosineBracketIndexed \right|
 \le8\pi\uu 2 \max(|\argx +\rowindex |,|\argx -\rowindex |) \energy  e\uu {2\cc \pi\sqrt{\censoredbound }\growthvar /\lcModularTailStart }\sum\ll {\denom \ge \lcModularTailStart }\denom \uu {-2} .
\StopBlEq
That takes care of the estimates for the modular images:
\begin{itemize}
\item We now have the bound (\ref{eq:subtractedtail}) that we needed to control the higher modular images in constructing our background density.
\item All our estimates are uniform on compact input supports at fixed input spin.
\end{itemize}

The rest is fairly straightforward. Having calculated all the Fourier coefficients of the modular sum using (\ref{eq:subtractedFourier}), we have established the spectral identity (\ref{eq:completion}). And what's more, two different spectral distributions with absolutely convergent partition functions at every positive temperature cannot give the same partition function. \emm{That} is because of uniqueness of the bilateral Laplace transform.\footnote{If you like, you can say ``by holomorphic continuation and Fourier uniqueness at fixed temperature'' instead of ``by uniqueness of the bilateral Laplace transform.'' Same thing.}

There is one last thing to be happy about. In adding the nontrivial modular images, we have introduced nothing but slop. We haven't inadvertently introduced any new discrete primaries, not even at threshold! In fact, in the scalar channel the slop density itself goes to zero at threshold: the relative kernel vanishes as \bbd{O(\energy )\ebds}, which in our ordinary output coordinate \bbd{\outputcoord \ebds}, (\ref{eq:ucoord}), gives a density of order \bbd{O(\outputcoord )\ebds}.
And with that, we have everything we need from the procedure for restoring modular invariance for our simultaneous discretization construction.

\section{Large-\texorpdfstring{\bbd{\reservoirfactor\ebds}}{K} asymptotics of the abundance and compensation}\label{app:abundancescaling}
Throughout this calculation the seed, central charge, bounding function and unit filler are held fixed.
For the Gaussian radius-averaged filler, we will establish
\BegBlEq\label{eq:lc32-scaling-summary}
 \begin{aligned}
 \log(\reservoirfactor\abundanceparam)&=(\log\log\reservoirfactor)\uu 2+O(\log\log\reservoirfactor),\\
 \log(\reservoirfactor\|\totalCompensation[\pop]/\responseenv\|\ll \infty)&=(\log\log\reservoirfactor)\uu 2+O(\log\log\reservoirfactor).
 \end{aligned}
\StopBlEq
The second estimate holds uniformly over allowed discretisands.

\subsection{Why the abundance scaling is not inverse-linear}\label{subsec:abundance-not-inverse-linear}
{Even without specifying the radius-averaging profile, finite integrated filler density on a single nonzero-spin ray rules out inverse-linear scaling of the abundance parameter. For any fixed positive coordinate cutoff \bbd{\fillerRayCutoff\ebds}, Cauchy--Schwarz gives
\BegBlEq\label{eq:rx-one-spin}
 {{8\reservoirfactor\abundanceparam}\over{\responseconstant}}\geq
 \int\ll 0\uu \fillerRayCutoff{{\reservoirfactor\,\dd\thresholdcoord}\over{\lowerdens\ll {\reservoirfactor,1}(\thresholdcoord)}}
 \geq{{\fillerRayCutoff\uu 2}\over{\int\ll 0\uu \fillerRayCutoff[\homdensity\ll 1(\thresholdcoord)+(\seedordinary\ll 1(\thresholdcoord)-\responseenv\ll 1(\thresholdcoord))/\reservoirfactor]\dd\thresholdcoord}}.
\StopBlEq
As \bbd{\reservoirfactor\to\infty\ebds}, the denominator tends to the integrated filler density on this interval, which is at most two for our lattice filler. Since the cutoff can be arbitrarily large, \bbd{\reservoirfactor\abundanceparam\to\infty\ebds}.}

\subsection{Upper bound for the Gaussian filler}\label{subsec:gaussian-upper-bound}
The reciprocal of the unit filler density grows much more slowly than the exponential lower bound on the seed density. We exploit these two estimates in different regions of the spectrum.

For any nonzero spin \bbd{\spin \ebds}, the single lattice vector \bbd{(\latticeone ,\latticetwo )=(1,\spin )\ebds} contributes to the positive filler. From (\ref{eq:radiusdensity}) and the Gaussian weight,
\BegBlEq\label{eq:lc32-single-vector-lower}
 \homdensity\ll {\spin} (\outputcoord )\ge{{\pi\uu {-1/2}e\uu {-(\radiusmin +\radiusBranchDistance )\uu 2}}\over{\sqrt{2|\spin |+\outputcoord \uu 2}}},
 \qquad \radiusmin =\hh \log|\spin |,\quad \radiusBranchDistance =\operatorname{arsinh}(\outputcoord /\sqrt{2|\spin |}).
\StopBlEq
Writing \bbd{\energy=|\spin|+\outputcoord\uu 2\ebds}, we have
\bbd{\radiusmin+\radiusBranchDistance=\log[(\outputcoord+\sqrt{2|\spin|+\outputcoord\uu 2})/\sqrt2]\leq\hh \log(2\energy)\ebds}.
Together with the scalar lower bound \bbd{2\sqrt2\ebds} from (\ref{eq:modconstant}), this gives, for some positive constant \bbd{\fillerLowerA\ebds},
\BegBlEq\label{eq:fillergloballower}
 \homdensity\ll \spin(\outputcoord)\geq \fillerLowerA(1+\energy)\uu {-1/2}\exp[-\tfrac14\log\uu 2(2+2\energy)].
\StopBlEq

For sufficiently large \bbd{\reservoirfactor \ge2\cc \initialreservoir \ebds}, the everywhere positive lower margin at \bbd{\initialreservoir \ebds} implies \bbd{\normalizationLower{\reservoirfactor}(\outputcoord) \ge({{\reservoirfactor}\over{2}})\homdensity\ll {\spin}(\outputcoord) \ebds}. At large shifted energy we also have the exponential lower bound (\ref{eq:e08margin}), independently of \bbd{\reservoirfactor \ebds}.

For this estimate alone we introduce an energy cutoff depending on the filler normalization. We can therefore estimate the reciprocal-margin integral by dividing the region of shifted energy and spin at \bbd{\abundanceCutoff =(2\log \reservoirfactor /\growthrate)\uu 2\ebds}. The region \bbd{\energy \le \abundanceCutoff \ebds} has total coordinate length at most \bbd{\left (\cc 2\cc \left [ \cc 1 + \texttt{integer part of}\cc   \abundanceCutoff \cc \right ] \right )\sqrt \abundanceCutoff  \ebds}, summed over spins. Using (\ref{eq:fillergloballower}), its contribution is bounded by
\BegBlEq\label{eq:lc32-interior-integral}\begin{aligned}
 \sum\ll \spin \int\ll {\energy \le \abundanceCutoff }{{\dd\thresholdcoord }\over{\normalizationLower{\reservoirfactor}(\thresholdcoord) }}
 &=O\left(\reservoirfactor \uu {-1}(1+\abundanceCutoff )\uu 2e\uu {{{1}\over{4}}\log\uu 2(2+2\abundanceCutoff )}\right)\\
 &=O\left(\reservoirfactor \uu {-1}\exp[(\log\log \reservoirfactor)\uu 2+O(\log\log \reservoirfactor)]\right) .\end{aligned}
\StopBlEq

The exterior bound in Step D (Section~\ref{subsec:spinabundance}) also establishes convergence of the integral of the reciprocal density after summing over spins. Indeed, using
\BegBlEq\label{eq:lc32-ray-comparison}
 (\sqrt{|\spin |}+\thresholdcoord )/\sqrt2\le\sqrt{|\spin |+\thresholdcoord \uu 2}\le\sqrt{|\spin |}+\thresholdcoord ,
\StopBlEq
we reduce convergence of the sum of integrals to that of
\BegBlEq\label{eq:lc32-spin-summability}
 \sum\ll \spin (1+\sqrt{|\spin |})e\uu {-\growthrate \sqrt{|\spin |}/\sqrt2}
\StopBlEq
with the positive decay rate \bbd{\growthrate/\sqrt2\ebds}.

For the exterior, when \bbd{\abundanceCutoff \ge \outsideCut \ebds}, (\ref{eq:e08margin}) gives
\BegBlEq\label{eq:lc32-exterior-integral}
 \sum\ll \spin \int\ll {\energy >\abundanceCutoff }{{\dd\thresholdcoord }\over{\normalizationLower{\reservoirfactor}(\thresholdcoord) }}
 \le {{\sqrt2}\over{\relativeMarginConstant}}e\uu {-\growthrate \sqrt \abundanceCutoff /2}\sum\ll \spin \int\ll 0\uu \infty \sqrt \energy \,e\uu {-\growthrate \sqrt \energy /2}\dd\thresholdcoord  .
\StopBlEq
Here \bbd{\energy =|\spin |+\thresholdcoord \uu 2\ebds} in the integrals, and the last sum of integrals is finite by the argument above. With our choice of cutoff, we find that the exterior contribution is \bbd{O(\reservoirfactor \uu {-1})\ebds}.

\subsection{Lower bound on the compensation}\label{subsec:compensation-lower-bound}
{To establish a lower bound on the compensation, we need to find a region of the output spectrum in which the contributions from different discretization intervals cannot cancel one another. Rather conveniently, the scalar threshold is such a region: there the compensation has a simple interpretation in terms of the variances (\ref{eq:lc12-variance}) of the discretization intervals.} Expanding the cosines in (\ref{eq:kernel}) and using (\ref{eq:envelope}), we obtain
\BegBlEq\label{eq:rx-threshold-kernel}
 \lim\ll {\outputcoord\downarrow0}{{\responseKernel\ll {0\rowindex}(\outputcoord,\thresholdcoord)}\over{\responseenv\ll 0(\outputcoord)}}
 =-8\pi\uu 2(|\rowindex|+\thresholdcoord\uu 2)\sum\ll {\denom\geq1}{{\kloosum(0,\rowindex;\denom)}\over{\denom\uu 3}}.
\StopBlEq
For each fixed interval the cosine expansion is dominated by a summable bound proportional to \bbd{\denom\uu {-2}\ebds}, using \bbd{|\kloosum|\leq\denom\ebds}. The zeroth and first moments of the spectral modification vanish, and its second moment is minus the variance. Consequently
{\BegBlEq\label{eq:rx-threshold-variance}
 \lim\ll {\outputcoord\downarrow0}{{\evaluateAt{\totalCompensation[\pop]}{0,\outputcoord}}\over{\responseenv\ll 0(\outputcoord)}}
 =8\pi\uu 2\sum\ll {\rowindex,\intervalindex} \NavVariance{\intervalVarianceFor{\rowindex\intervalindex}[\pop]}\sum\ll {\denom\geq1}{{\kloosum(0,\rowindex;\denom)}\over{\denom\uu 3}}.
\StopBlEq
Here \bbd{\NavVariance{\intervalVarianceFor{\rowindex\intervalindex}[\pop]}\ebds} denotes the variance of the indicated interval.} The interchange of the threshold limit with the sum over intervals follows from (\ref{eq:generalresponse}): after division by the bounding function, the individual contributions are bounded by a constant times the squared interval widths, whose sum is finite. Crucially, every arithmetic coefficient in (\ref{eq:rx-threshold-variance}) is positive, since it is bounded below by \bbd{1-\sum\ll {\denom\geq2}\denom\uu {-2}>0\ebds}. Thus the variances cannot cancel one another in this limit.

{To make use of this absence of cancellation, we look for an input region where the filler is relatively dilute and the discretization intervals are consequently relatively wide. Consider now the spin-one input interval \bbd{[\alpha\log\reservoirfactor,\alpha\log\reservoirfactor+1]\ebds}, for sufficiently small fixed positive \bbd{\alpha\ebds}. The seed growth estimates and the bounding function imply \bbd{|\seedordinary\ll 1|+\responseenv\ll 1=O(\reservoirfactor\uu {\hh })\ebds} there. Equation (\ref{eq:radiusdensity}) gives
\BegBlEq\label{eq:rx-spin-one-density}
 \homdensity\ll 1(\thresholdcoord)={{4\exp[-\operatorname{arsinh}\uu 2(\thresholdcoord/\sqrt2)]}\over{\sqrt\pi\sqrt{2+\thresholdcoord\uu 2}}}.
\StopBlEq
The logarithmic derivative of this density tends to zero at infinity. Hence, writing \bbd{\localFillerDensity=\reservoirfactor\cc \homdensity\ll 1(\alpha\log\reservoirfactor)\ebds}, we have
\BegBlEq\label{eq:rx-local-density}
 \localFillerDensity=\reservoirfactor\exp[-(\log\log\reservoirfactor)\uu 2+O(\log\log\reservoirfactor)],\qquad
 \localFillerDensity/2\leq\pop\ll 1(\thresholdcoord)\leq2\localFillerDensity
\StopBlEq
throughout the interval for sufficiently large normalization, since \bbd{\localFillerDensity/\sqrt{\reservoirfactor}\to\infty\ebds}. There are at least \bbd{\localFillerDensity/2-2\ebds} complete discretization intervals of unit integrated density within it. Each has width at least \bbd{1/(2\localFillerDensity)\ebds}, and variance at least \bbd{\localFillerDensity\width\uu 3/24\ebds}, by minimizing the integral of the squared distance from a point over an interval of width \bbd{\width\ebds}. Equation (\ref{eq:rx-threshold-variance}) therefore gives a lower bound proportional to \bbd{1/\localFillerDensity\ebds} on the weighted supremum of the compensation.}

\subsection{Interpretation of the asymptotics}\label{subsec:asymptotic-interpretation}
{Combining this lower bound with (\ref{eq:spin:totalresponse}) and the upper bound above gives, for some fixed positive constant \bbd{\asymptoticErrorConstant\ebds},
\BegBlEq\label{eq:epsilonKscaling}
 e\uu {(\log\log\reservoirfactor)\uu 2-\asymptoticErrorConstant\log\log\reservoirfactor}
 \leq\reservoirfactor\|\totalCompensation[\pop]/\responseenv\|\ll \infty
 \leq\reservoirfactor\abundanceparam
 \leq e\uu {(\log\log\reservoirfactor)\uu 2+\asymptoticErrorConstant\log\log\reservoirfactor}.
\StopBlEq
This establishes (\ref{eq:lc32-scaling-summary}). The enhancement originates in the dilute Gaussian filler at large input ray coordinate. An upper bound with a constant prefactor and a coefficient greater than one multiplying the squared double logarithm in the exponent holds, whereas one with a coefficient less than one fails. The endpoint coefficient one is not settled by these estimates. At a fixed point the compensation equals the density perturbation; the sharp lower bound is on its weighted supremum, not necessarily its value at any fixed positive output coordinate.}

\section{Freedom in the construction}\label{app:constructionfreedom}

Some choices made for convenience here may be useful in satisfying further consistency conditions (see also Appendix~\ref{app:finitepatterns} for additional prescriptive freedom):
\begin{itemize}
\item \emm{Auxiliary primaries:} weights and multiplicities subject to the light-weight conditions (Proposition~\ref{prop:finite-seed-completion}, (\ref{eq:auxiliary-wing-pair})).
\item \emm{Auxiliary subtraction distributions:} shapes and supports at each spin (\ref{eq:subtractionchi}).
\item \emm{Discretization:} intervals containing integer integrated density and placement of primaries subject to moment cancellation (Section~\ref{subsec:generalcriterion}, (\ref{eq:interval})). Counting and OPE-weighted densities need not have the same barycenter; several primaries in an interval may allow us to preserve moments of both distributions on the same discrete spectrum.
\item \emm{Filler:} invariant distribution, radius-averaging weight and independent normalization of the lattice and constant contributions (Section~\ref{subsec:homogeneous}, (\ref{eq:theta}), (\ref{eq:modconstant}), (\ref{eq:reference-filler-density})).
{The sharp enhancement derived in Appendix~\ref{app:abundancescaling} is for the Gaussian radius-averaging weight. It is natural to ask whether other weights improve the scaling. The obstruction to strictly inverse-linear scaling of the abundance parameter, however, applies whenever the filler has finite integrated density on even one nonzero-spin ray.}
\item \emm{Allowed region:} bounding function and allowed density perturbations (\ref{eq:envelope}, \ref{eq:generalbudget}).
\item \emm{Auxiliary Hilbert space:} choice of inner product (\ref{eq:lc14-inner-product}).
\end{itemize}

\section{Uniform exterior positivity}\label{app:exteriorpositivity}
Here we give the details of the estimates in Step C (Section~\ref{subsec:light}). Recall the abbreviations \bbd{\leftGrowth =\ashift -2\min\ll \seedPrimaryIndex\leftwt\ll \seedPrimaryIndex\ebds}, \bbd{\rightGrowth =\ashift -2\min\ll \seedPrimaryIndex\rightwt\ll \seedPrimaryIndex\ebds}, and \bbd{\BigGrowth =\max(\leftGrowth,\rightGrowth)\ebds}. The vacuum growth rate is \bbd{\vacGrowthRate\ll 0=2\cc \pi\sqrt{\ashift}\ebds} and the guaranteed chiral growth rate is \bbd{\lightPrimaryGrowthRate\ll 0=2\cc \pi\sqrt{\min(\leftGrowth,\rightGrowth)}\ebds}; their hierarchy is given in (\ref{eq:lc18-growth-hierarchy}). We use \bbd{\largeCoord=\sqrt{\outputcoord\uu 2+2|\spin|}\ebds} and \bbd{\growthvar=\largeCoord+\outputcoord\ebds} as in (\ref{eq:growth-coordinate}).

Since \bbd{\BigGrowth <\ashift \ebds}, we can use the same exponential growth bound (\ref{eq:subtractedtail}) for the higher images of the seed primaries as for the higher vacuum images. Let \bbd{\seedBound \geq1\ebds} a bound on both \bbd{|\argx +\rowindex |\ebds} and \bbd{|\argx -\rowindex |\ebds} on the input support. The higher images of the vacuum and the seed together are bounded in absolute value by
\BegBlEq\label{eq:lc34-higher-image-bound}
 \lcHigherImageBound  \energy  e\uu {\vacGrowthRate\ll 0 \growthvar /2},
\StopBlEq
where
\BegBlEq\label{eq:lc34-higher-image-constant}
 \lcHigherImageBound =8\pi\uu 2\seedBound (4+\sum\ll {\seedPrimaryIndex}\physicalmult\ll {\seedPrimaryIndex})\sum\ll {\denom \geq2}\denom \uu {-2}.
\StopBlEq
Here the sum of multiplicities runs over the physical input primaries. For a fixed seed this bound is uniform in output spin.

Let us first work away from threshold, with \bbd{\outputcoord \geq\stripWidth\ll 0 >0\ebds}. Both \bbd{\largeCoord \ebds} and \bbd{\outputcoord \ebds} are then at least \bbd{\stripWidth\ll 0 \ebds}.

Recall that the first vacuum image \bbd{\NavVacuumImage{\vacdens\uu {(1)} }\ebds} in (\ref{eq:vacfirst}) is a product of two differences of hyperbolic cosines. In each difference we have a leading exponential with growth rate \bbd{\vacGrowthRate\ll 0 \ebds} and a subtraction with growth rate at most
\BegBlEq\label{eq:lc34-vacuum-subtraction-rate}
 \lcVacSubRate =2\cc \pi\sqrt{\max(\ashift -2,0)}.
\StopBlEq
Since \bbd{\lcVacSubRate <\vacGrowthRate\ll 0 \ebds}, and neither coordinate is smaller than \bbd{\stripWidth\ll 0 \ebds}, we can bound the coefficient of the leading exponential in each difference from below by
\BegBlEq\label{eq:lc34-vacuum-lower-factor}
 \lcVacLowerFactor =\hh (1-e\uu {-(\vacGrowthRate\ll 0 -\lcVacSubRate )\stripWidth\ll 0 })(1-e\uu {-(\vacGrowthRate\ll 0 +\lcVacSubRate )\stripWidth\ll 0 })>0.
\StopBlEq
We thus have
\BegBlEq\label{eq:lc34-vacuum-lower-bound}
 \NavVacuumImage{\vacdens\uu {(1)} }\geq2\lcVacLowerFactor \uu 2e\uu {\vacGrowthRate\ll 0 \growthvar }.
\StopBlEq
On the other hand, for the first images of the physical seed primaries we have
\BegBlEq\label{eq:lc34-physical-first-bound}
 |\physicalImage\ll \seedPrimaryIndex\uu {(1)} |\leq4e\uu {2\cc \pi\sqrt{\BigGrowth }\growthvar }.
\StopBlEq
 Since \bbd{2\cc \pi\sqrt{\BigGrowth }<\vacGrowthRate\ll 0 \ebds}, and given our bounds on the remaining modular images, the first vacuum image wins uniformly throughout the region \bbd{\outputcoord \ge\stripWidth\ll 0 \ebds} at sufficiently large shifted energy.

All we have left to worry about now is the little strip \bbd{0\le \outputcoord \le\stripWidth\ll 0 \ebds} along the threshold. Here we can no longer count on the vacuum to do the job for us, since one of its chiral factors vanishes at threshold. But this is precisely what we brought along the light chiral weights in our seed for! There is just one thing we have to be careful about: the exponentially growing chiral factor of the first modular image of a light primary may be multiplied by an oscillating factor coming from its opposite chiral weight. However, the argument of this latter factor is proportional to \bbd{\outputcoord \ebds}, and we can ensure its positivity by making the threshold strip sufficiently narrow.

Recall that \bbd{\seedBound \ge1\ebds} bounds the magnitudes of both chiral input quantities \bbd{|\argx \pm \rowindex |\ebds} throughout the finite input. By choosing \bbd{\stripWidth\ll 0 \le1/(6\sqrt{\seedBound })\ebds}, we ensure that every physical small-coordinate factor lies between \bbd{\hh \ebds} and \bbd{\cosh(2\cc \pi\sqrt{\seedBound }\stripWidth\ll 0 )\ebds}. Since the other chiral factor is either a bounded cosine or a positive hyperbolic cosine, every physical first image \bbd{\physicalImage\ll \seedPrimaryIndex \uu {(1)}\ebds} is bounded below by \bbd{-2(\cosh(2\cc \pi\sqrt{\seedBound }\stripWidth\ll 0 )+1)\ebds}.

For nonnegative output spin, the primary with the smallest left conformal weight supplies the largest exponential growth along threshold; for negative output spin, the primary with the smallest right conformal weight plays the corresponding role. Denoting the relevant growth rate by \bbd{\lightPrimaryGrowthRate\ll \spin =2\cc \pi\sqrt{\leftGrowth }\ebds} for \bbd{\spin \ge0\ebds} and \bbd{\lightPrimaryGrowthRate\ll \spin =2\cc \pi\sqrt{\rightGrowth }\ebds} for \bbd{\spin <0\ebds}, we obtain for the first image of this primary, with its multiplicity factored out, the lower bound 
\BegBlEq\label{eq:lc35-light-first-lower}
\physicalImage\ll \seedPrimaryIndex \uu {(1)}\ge\hh  e\uu {\lightPrimaryGrowthRate\ll \spin  \largeCoord }-2.
\StopBlEq

The first vacuum image is itself nonnegative, and the remaining physical first images are bounded below uniformly. Since \bbd{\lightPrimaryGrowthRate\ll \spin \ge\lightPrimaryGrowthRate\ll 0 >\vacGrowthRate\ll 0 /2\ebds}, the positive exponential growth supplied by the light chiral weight eventually dominates the potentially negative contributions of the higher modular images.

The estimates in the two complementary regions can now be combined into a single lower bound on the relative seed density \bbd{\reldens\ll \spin (\energy )\ebds}. The ratios of the potentially negative contributions to the leading positive exponentials are bounded in both regions by \bbd{\outsidePrefactor (1+\growthvar \uu 2)e\uu {-\lcGrowthGap \growthvar }\ebds} for some finite \bbd{\outsidePrefactor \ebds}, with \bbd{\growthvar \ebds} as defined in (\ref{eq:growth-coordinate}), and \bbd{\lcGrowthGap =\min(\vacGrowthRate\ll 0 -2\cc \pi\sqrt{\BigGrowth },\vacGrowthRate\ll 0 /2,\lightPrimaryGrowthRate\ll 0 -\vacGrowthRate\ll 0 /2)\ebds}. The three quantities in this minimum are the gaps between the growth rates of the first vacuum image and the first physical images, the first and higher vacuum images, and the selected light-primary image and the higher vacuum images, respectively. Our hierarchy of growth rates ensures that all three are strictly positive.

Consequently, at sufficiently large shifted energy, the relative seed density satisfies 
\BegBlEq\label{eq:lc35-combined-lower}
\reldens\ll \spin (\energy )\ge \relativeMarginConstant e\uu {\lightPrimaryGrowthRate\ll 0 \growthvar },
\StopBlEq
uniformly in output spin, with \bbd{\relativeMarginConstant =\min(\lcVacLowerFactor \uu 2,e\uu {-\lightPrimaryGrowthRate\ll 0 \stripWidth\ll 0 }/4)>0\ebds}.

\section*{Acknowledgments}\label{sec:acknowledgments}
\noindent We thank Eric Perlmutter, Nathan Benjamin and Alexander Maloney for useful discussions. We thank Jiaxin Qiao for illuminating discussions of twist accumulation and its relation to the Virasoro analytic bootstrap. SH thanks the Simons Center for Geometry and Physics, the Department of Physics at Brown University, and the Aspen Center for Physics for their hospitality during the early stages of this project. We gratefully acknowledge support from the Center for Data-Driven Discovery (CD3) at Kavli IPMU. SH is supported in part by WPI Initiative, MEXT, Japan at Kavli Institute for the Physics and Mathematics of the Universe, at the University of Tokyo.

\Needspace{9\baselineskip}
\begingroup
\small
\pdfbookmark[1]{References}{bibliography}

\endgroup

\begin{thebibliography}{99}
\setlength{\itemsep}{0pt}\setlength{\parsep}{0pt}\setlength{\baselineskip}{12pt}
\bibitem[FV]{FV} \emm{Formal verification of the Existential Modular Bootstrap}, companion to this paper, revision 8, 30 December 2026. \href{https://github.com/simeonhellerman1-coder/emb-formal-verification/releases/download/v1.0.0/EMB-FV-r8.pdf}{Companion document}. Lean~4 formalization, \href{https://github.com/simeonhellerman1-coder/emb-formal-verification/releases/tag/v1.0.0}{release v1.0.0}, \href{https://github.com/simeonhellerman1-coder/emb-formal-verification/commit/86a9f5121ecbb9392c7ff9cf71806fb1e3c3c5e7}{verified revision}, and \href{https://github.com/simeonhellerman1-coder/emb-formal-verification/actions/runs/52604144475}{verification record}.
\bibitem{RRTV} R. Rattazzi, V. S. Rychkov, E. Tonni and A. Vichi, \emm{Bounding scalar operator dimensions in 4D CFT}, JHEP 12 (2008) 031, \href{https://arxiv.org/abs/0807.0004}{arXiv:0807.0004}.
\bibitem{EPPRSV} S. El-Showk, M. F. Paulos, D. Poland, S. Rychkov, D. Simmons-Duffin and A. Vichi, \emm{Solving the 3D Ising Model with the Conformal Bootstrap}, Phys. Rev. D 86 (2012) 025022, \href{https://arxiv.org/abs/1203.6064}{arXiv:1203.6064}.
\bibitem{KPS2014} F. Kos, D. Poland and D. Simmons-Duffin, \emm{Bootstrapping mixed correlators in the 3D Ising model}, JHEP 11 (2014) 109, \href{https://arxiv.org/abs/1406.4858}{arXiv:1406.4858}.
\bibitem{KPSDV2016} F. Kos, D. Poland, D. Simmons-Duffin and A. Vichi, \emm{Precision Islands in the Ising and \bbd{O(\orthogonalRank )\ebds} Models}, JHEP 08 (2016) 036, \href{https://arxiv.org/abs/1603.04436}{arXiv:1603.04436}.
\bibitem{SD2017} D. Simmons-Duffin, \emm{The Lightcone Bootstrap and the Spectrum of the 3d Ising CFT}, JHEP 03 (2017) 086, \href{https://arxiv.org/abs/1612.08471}{arXiv:1612.08471}.
\bibitem{BLOS2024} N. Benjamin, J. Lee, H. Ooguri and D. Simmons-Duffin, \emm{Universal asymptotics for high energy CFT data}, JHEP 03 (2024) 115, \href{https://arxiv.org/abs/2306.08031}{arXiv:2306.08031}.
\bibitem{Deutsch1991} J. M. Deutsch, \emm{Quantum statistical mechanics in a closed system}, Phys. Rev. A 43 (1991) 2046--2049, DOI: \href{https://doi.org/10.1103/PhysRevA.43.2046}{10.1103/PhysRevA.43.2046}.
\bibitem{Srednicki1994} M. Srednicki, \emm{Chaos and quantum thermalization}, Phys. Rev. E 50 (1994) 888--901, \href{https://arxiv.org/abs/cond-mat/9403051}{arXiv:cond-mat/9403051}.
\bibitem{LDL2018} N. Lashkari, A. Dymarsky and H. Liu, \emm{Eigenstate thermalization hypothesis in conformal field theory}, J. Stat. Mech. (2018) 033101, \href{https://arxiv.org/abs/1610.00302}{arXiv:1610.00302}.
\bibitem{LDLQuantum2018} N. Lashkari, A. Dymarsky and H. Liu, \emm{Universality of quantum information in chaotic CFTs}, JHEP 03 (2018) 070, \href{https://arxiv.org/abs/1710.10458}{arXiv:1710.10458}.
\bibitem{BPZ} A. A. Belavin, A. M. Polyakov and A. B. Zamolodchikov, \emm{Infinite conformal symmetry in two-dimensional quantum field theory}, Nucl. Phys. B 241 (1984) 333--380 (\href{https://doi.org/10.1016/0550-3213(84)90052-X}{DOI}).
\bibitem{MMS} S. D. Mathur, S. Mukhi and A. Sen, \emm{On the classification of rational conformal field theories}, Phys. Lett. B 213 (1988) 303--308 (\href{https://doi.org/10.1016/0370-2693(88)91765-0}{DOI}).
\bibitem{BLS} J.-B. Bae, S. Lee and J. Song, \emm{Modular constraints on conformal field theories with currents}, JHEP 12 (2017) 045, \href{https://arxiv.org/abs/1708.08815}{arXiv:1708.08815}.
\bibitem{HORW2015} S. Hellerman, D. Orlando, S. Reffert and M. Watanabe, \emm{On the CFT operator spectrum at large global charge}, JHEP 12 (2015) 071, \href{https://arxiv.org/abs/1505.01537}{arXiv:1505.01537}.
\bibitem{MPRS2017} A. Monin, D. Pirtskhalava, R. Rattazzi and F. K. Seibold, \emm{Semiclassics, Goldstone bosons and CFT data}, JHEP 06 (2017) 011, \href{https://arxiv.org/abs/1611.02912}{arXiv:1611.02912}.
\bibitem{ALOR2017} L. Alvarez-Gaume, O. Loukas, D. Orlando and S. Reffert, \emm{Compensating strong coupling with large charge}, JHEP 04 (2017) 059, \href{https://arxiv.org/abs/1610.04495}{arXiv:1610.04495}.
\bibitem{DS2021} A. Dymarsky and A. Shapere, \emm{Solutions of Modular Bootstrap Constraints from Quantum Codes}, Phys. Rev. Lett. 126 (2021) 161602, \href{https://arxiv.org/abs/2009.01236}{arXiv:2009.01236}.
\bibitem{DK2023} A. Dymarsky and R. R. Kalloor, \emm{Fake Z}, JHEP 06 (2023) 043, \href{https://arxiv.org/abs/2211.15699}{arXiv:2211.15699}.
\bibitem{KM} C. A. Keller and A. Maloney, \emm{Poincar\'e Series, 3D Gravity and CFT Spectroscopy}, JHEP 02 (2015) 080, \href{https://arxiv.org/abs/1407.6008v1}{arXiv:1407.6008v1} (version used for equation references).
\bibitem{BFLT2026} N. Benjamin, A. L. Fitzpatrick, W. Li and J. Thaler, \emm{Descending into the modular bootstrap}, JHEP 09 (2026) 029, \href{https://arxiv.org/abs/2604.01275}{arXiv:2604.01275}.
\bibitem{CLM} C.-M. Chang, R. Liu and W.-J. Ma, \emm{Large gaps and BTZ entropy in modular spectra with positive integer degeneracies}, \href{https://arxiv.org/abs/2609.39930v2}{arXiv:2609.39930v2} (2026).
\bibitem{Tychonoff} A. Tychonoff, \emm{Ein Fixpunktsatz}, Math. Ann. 111 (1935), 767--776 (\href{https://doi.org/10.1007/BF01472256}{DOI}).
\bibitem{HMRR} F. M. Haehl, C. Marteau, W. Reeves and M. Rozali, \emm{Symmetries and spectral statistics in chaotic conformal field theories}, JHEP 07 (2023) 196, \href{https://arxiv.org/abs/2302.14482}{arXiv:2302.14482}.
\bibitem{BOSWGap} N. Benjamin, H. Ooguri, S.-H. Shao and Y. Wang, \emm{Twist Gap and Global Symmetry in Two Dimensions}, Phys. Rev. D 101 (2020) 106026, \href{https://arxiv.org/abs/2003.02844}{arXiv:2003.02844}.
\bibitem{MW} A. Maloney and E. Witten, \emm{Quantum Gravity Partition Functions in Three Dimensions}, JHEP 02 (2010) 029, \href{https://arxiv.org/abs/0712.0155}{arXiv:0712.0155}.
\bibitem{BOSW} N. Benjamin, H. Ooguri, S.-H. Shao and Y. Wang, \emm{Lightcone Modular Bootstrap and Pure Gravity}, Phys. Rev. D 100 (2019) 066029, \href{https://arxiv.org/abs/1906.04184}{arXiv:1906.04184}.
\bibitem{AB} L. F. Alday and J.-B. Bae, \emm{Rademacher Expansions and the Spectrum of 2d CFT}, JHEP 11 (2020) 134, \href{https://arxiv.org/abs/2001.00022}{arXiv:2001.00022}.
\bibitem{BCM} N. Benjamin, S. Collier and A. Maloney, \emm{Pure Gravity and Conical Defects}, JHEP 09 (2020) 034, \href{https://arxiv.org/abs/2004.14428}{arXiv:2004.14428}.
\bibitem{KP} J. Kaidi and E. Perlmutter, \emm{Discreteness and Integrality in Conformal Field Theory}, JHEP 02 (2021) 064, \href{https://arxiv.org/abs/2008.02190v3}{arXiv:2008.02190v3}.
\bibitem{FL} A. L. Fitzpatrick and W. Li, \emm{Improving Modular Bootstrap Bounds with Integrality}, JHEP 07 (2024) 058, \href{https://arxiv.org/abs/2308.08725}{arXiv:2308.08725}.
\bibitem{CLY} S. Collier, Y.-H. Lin and X. Yin, \emm{Modular Bootstrap Revisited}, JHEP 09 (2018) 061, \href{https://arxiv.org/abs/1608.06241v1}{arXiv:1608.06241v1}.
\bibitem{HKS} T. Hartman, C. A. Keller and B. Stoica, \emm{Universal Spectrum of 2d Conformal Field Theory in the Large c Limit}, JHEP 09 (2014) 118, \href{https://arxiv.org/abs/1405.5137}{arXiv:1405.5137}.
\bibitem{BH} J. D. Brown and M. Henneaux, \emm{Central Charges in the Canonical Realization of Asymptotic Symmetries: An Example from Three-Dimensional Gravity}, Commun. Math. Phys. 104 (1986), 207--226 (\href{https://doi.org/10.1007/BF01211590}{DOI}).
\bibitem{Witten2007} E. Witten, \emm{Three-Dimensional Gravity Revisited}, \href{https://arxiv.org/abs/0706.3359}{arXiv:0706.3359} (2007).
\bibitem{Hoehn1995}
G.~H\"ohn,
{\it Selbstduale Vertexoperatorsuperalgebren und das Babymonster},
Ph.D. thesis (Bonn 1995),
Bonner Mathematische Schriften {\bf 286} (1996), 1--85,
\href{https://arxiv.org/abs/0706.0236}{arXiv:0706.0236}.
\bibitem{Manschot2007} J. Manschot, \emm{AdS\bbd{\ll 3\ebds} Partition Functions Reconstructed}, JHEP 10 (2007) 103, \href{https://arxiv.org/abs/0707.1159}{arXiv:0707.1159}.
\bibitem{Yin2007} X. Yin, \emm{Partition Functions of Three-Dimensional Pure Gravity}, Commun. Num. Theor. Phys. 2 (2008) 285--324, \href{https://arxiv.org/abs/0710.2129}{arXiv:0710.2129}.
\bibitem{SB-Cotler2017} J. S. Cotler, G. Gur-Ari, M. Hanada, J. Polchinski, P. Saad, S. H. Shenker, D. Stanford, A. Streicher and M. Tezuka, \emm{Black Holes and Random Matrices}, JHEP 05 (2017) 118, \href{https://arxiv.org/abs/1611.04650}{arXiv:1611.04650}.

\bibitem{SB-Schauder1930} J. Schauder, \emm{Der Fixpunktsatz in Funktionalr\"aumen}, Studia Math. 2 (1930), 171--180 (\href{https://doi.org/10.4064/sm-2-1-171-180}{DOI}).



\bibitem{Cardy1986} J. L. Cardy, \emm{Operator Content of Two-Dimensional Conformally Invariant Theories}, Nucl. Phys. B 270 (1986) 186--204, \href{https://doi.org/10.1016/0550-3213(86)90552-3}{DOI}.

\bibitem{Hellerman2009} S. Hellerman, \emm{A Universal Inequality for CFT and Quantum Gravity}, JHEP 08 (2011) 130, \href{https://arxiv.org/abs/0902.2790}{arXiv:0902.2790}.

\bibitem{HSC2010} S. Hellerman and C. Schmidt-Colinet, \emm{Bounds for State Degeneracies in 2D Conformal Field Theory}, JHEP 08 (2011) 127, \href{https://arxiv.org/abs/1007.0756}{arXiv:1007.0756}.

\bibitem{KO2013} C. A. Keller and H. Ooguri, \emm{Modular Constraints on Calabi-Yau Compactifications}, Commun. Math. Phys. 324 (2013) 107--127, \href{https://arxiv.org/abs/1209.4649}{arXiv:1209.4649}.

\bibitem{FK2013} D. Friedan and C. A. Keller, \emm{Constraints on 2d CFT Partition Functions}, JHEP 10 (2013) 180, \href{https://arxiv.org/abs/1307.6562}{arXiv:1307.6562}.

\bibitem{QS2014} J. D. Qualls and A. D. Shapere, \emm{Bounds on Operator Dimensions in 2D Conformal Field Theories}, JHEP 05 (2014) 091, \href{https://doi.org/10.1007/JHEP05(2014)091}{DOI}.

\bibitem{QGeneral2015} J. D. Qualls, \emm{Universal Bounds on Operator Dimensions in General 2D Conformal Field Theories}, \href{https://arxiv.org/abs/1508.00548}{arXiv:1508.00548} (2015).

\bibitem{SDPB2015} D. Simmons-Duffin, \emm{A Semidefinite Program Solver for the Conformal Bootstrap}, JHEP 06 (2015) 174, \href{https://arxiv.org/abs/1502.02033}{arXiv:1502.02033}.

\bibitem{AHT2019} N. Afkhami-Jeddi, T. Hartman and A. Tajdini, \emm{Fast Conformal Bootstrap and Constraints on 3d Gravity}, JHEP 05 (2019) 087, \href{https://arxiv.org/abs/1903.06272}{arXiv:1903.06272}.

\bibitem{QEven2015} J. D. Qualls, \emm{Universal Bounds in Even-Spin CFTs}, JHEP 12 (2015) 001, \href{https://arxiv.org/abs/1412.0383}{arXiv:1412.0383}.

\bibitem{Gliozzi2020} F. Gliozzi, \emm{Modular Bootstrap, Elliptic Points, and Quantum Gravity}, Phys. Rev. Research 2 (2020) 013327, \href{https://doi.org/10.1103/PhysRevResearch.2.013327}{DOI}.

\bibitem{DPQ2025} I. Dey, S. Pal and J. Qiao, \emm{A Universal Inequality on the Unitary 2D CFT Partition Function}, JHEP 07 (2025) 163, \href{https://doi.org/10.1007/JHEP07(2025)163}{DOI}.

\bibitem{MZ2019} B. Mukhametzhanov and A. Zhiboedov, \emm{Modular Invariance, Tauberian Theorems and Microcanonical Entropy}, JHEP 10 (2019) 261, \href{https://arxiv.org/abs/1904.06359}{arXiv:1904.06359}.

\bibitem{GP2020} S. Ganguly and S. Pal, \emm{Bounds on the Density of States and the Spectral Gap in CFT\bbd{\ll 2\ebds}}, Phys. Rev. D 101 (2020) 106022, \href{https://arxiv.org/abs/1905.12636}{arXiv:1905.12636}.

\bibitem{MP2020} B. Mukhametzhanov and S. Pal, \emm{Beurling-Selberg Extremization and Modular Bootstrap at High Energies}, SciPost Phys. 8 (2020) 088, \href{https://arxiv.org/abs/2003.14316}{arXiv:2003.14316}.

\bibitem{PS2020} S. Pal and Z. Sun, \emm{Tauberian-Cardy Formula with Spin}, JHEP 01 (2020) 135, \href{https://arxiv.org/abs/1910.07727}{arXiv:1910.07727}.

\bibitem{BDJNS2024} A. Belin, J. de Boer, D. L. Jafferis, P. Nayak and J. Sonner, \emm{Approximate CFTs and Random Tensor Models}, JHEP 09 (2024) 163, \href{https://arxiv.org/abs/2308.03829}{arXiv:2308.03829}.
\bibitem{PQR2023} S. Pal, J. Qiao and S. Rychkov, \emm{Twist Accumulation in Conformal Field Theory: A Rigorous Approach to the Lightcone Bootstrap}, Commun. Math. Phys. 402 (2023) 2169--2214, \href{https://arxiv.org/abs/2212.04893}{arXiv:2212.04893}.

\bibitem{PQ2025} S. Pal and J. Qiao, \emm{Lightcone Modular Bootstrap and Tauberian Theory: A Cardy-Like Formula for Near-Extremal Black Holes}, Ann. Henri Poincar\'e 26 (2025) 787--844, \href{https://arxiv.org/abs/2307.02587}{arXiv:2307.02587}.

\bibitem{HMR2019} T. Hartman, D. Maz\'a\v{c} and L. Rastelli, \emm{Sphere Packing and Quantum Gravity}, JHEP 12 (2019) 048, \href{https://arxiv.org/abs/1905.01319}{arXiv:1905.01319}.

\bibitem{ACHTL2020} N. Afkhami-Jeddi, H. Cohn, T. Hartman, D. de Laat and A. Tajdini, \emm{High-Dimensional Sphere Packing and the Modular Bootstrap}, JHEP 12 (2020) 066, \href{https://arxiv.org/abs/2006.02560}{arXiv:2006.02560}.

\bibitem{BDFK2016} N. Benjamin, E. Dyer, A. L. Fitzpatrick and S. Kachru, \emm{Universal Bounds on Charged States in 2d CFT and 3d Gravity}, JHEP 08 (2016) 041, \href{https://doi.org/10.1007/JHEP08(2016)041}{DOI}.

\bibitem{Apolo2017} L. Apolo, \emm{Bounds on CFTs with \bbd{\mathcal W\ll 3\ebds} Algebras and AdS\bbd{\ll 3\ebds} Higher Spin Theories}, Phys. Rev. D 96 (2017) 086003, \href{https://arxiv.org/abs/1705.10402}{arXiv:1705.10402}.

\bibitem{LS2019} Y.-H. Lin and S.-H. Shao, \emm{Anomalies and Bounds on Charged Operators}, Phys. Rev. D 100 (2019) 025013, \href{https://doi.org/10.1103/PhysRevD.100.025013}{DOI}.

\bibitem{LS2021} Y.-H. Lin and S.-H. Shao, \emm{\bbd{\mathbb Z\ll N\ebds} Symmetries, Anomalies, and the Modular Bootstrap}, Phys. Rev. D 103 (2021) 125001, \href{https://arxiv.org/abs/2101.08343}{arXiv:2101.08343}.

\bibitem{BL2020} N. Benjamin and Y.-H. Lin, \emm{Lessons from the Ramond Sector}, SciPost Phys. 9 (2020) 065, \href{https://arxiv.org/abs/2005.02394}{arXiv:2005.02394}.

\bibitem{PSDef2020} S. Pal and Z. Sun, \emm{High Energy Modular Bootstrap, Global Symmetries and Defects}, JHEP 08 (2020) 064, \href{https://arxiv.org/abs/2004.12557}{arXiv:2004.12557}.

\bibitem{KrausMaloney2017} P. Kraus and A. Maloney, \emm{A Cardy Formula for Three-Point Coefficients or How the Black Hole Got Its Spots}, JHEP 05 (2017) 160, \href{https://arxiv.org/abs/1608.03284}{arXiv:1608.03284}.

\bibitem{CKLY2018} S. Collier, P. Kravchuk, Y.-H. Lin and X. Yin, \emm{Bootstrapping the Spectral Function: on the Uniqueness of Liouville and the Universality of BTZ}, JHEP 09 (2018) 150, \href{https://arxiv.org/abs/1702.00423}{arXiv:1702.00423}.

\bibitem{CMMax2017} J. Cardy, A. Maloney and H. Maxfield, \emm{A New Handle on Three-Point Coefficients: OPE Asymptotics from Genus Two Modular Invariance}, JHEP 10 (2017) 136, \href{https://arxiv.org/abs/1705.05855}{arXiv:1705.05855}.

\bibitem{ACHT2021} N. Afkhami-Jeddi, H. Cohn, T. Hartman and A. Tajdini, \emm{Free Partition Functions and an Averaged Holographic Duality}, JHEP 01 (2021) 130, \href{https://arxiv.org/abs/2006.04839}{arXiv:2006.04839}.

\bibitem{MWNarain2020} A. Maloney and E. Witten, \emm{Averaging over Narain Moduli Space}, JHEP 10 (2020) 187, \href{https://doi.org/10.1007/JHEP10(2020)187}{DOI}.

\bibitem{KKO2016} H. Kim, P. Kravchuk and H. Ooguri, \emm{Reflections on Conformal Spectra}, JHEP 04 (2016) 184, \href{https://doi.org/10.1007/JHEP04(2016)184}{DOI}.

\bibitem{BC2022} N. Benjamin and C.-H. Chang, \emm{Scalar Modular Bootstrap and Zeros of the Riemann Zeta Function}, JHEP 11 (2022) 143, \href{https://arxiv.org/abs/2208.02259}{arXiv:2208.02259}.

\bibitem{Alpoge2026} L. Alp\"oge, \emm{Remark}, note accompanying the Lean~4 proof of the Riemann hypothesis, 20 November 2026, \href{https://alpo.ge/remark.pdf}{alpo.ge/remark.pdf}.

\bibitem{LeanRH2026} Lean FRO and Mathlib Initiative, \emm{Lean verification of the Riemann Hypothesis}, joint statement, Lean community blog, 21 November 2026, \href{https://leanprover-community.github.io/blog/posts/riemann-hypothesis/}{leanprover-community.github.io}.

\bibitem{Banks2026} W. D. Banks, \emm{The Alp\"oge-Claude proof of the Riemann hypothesis}, \href{https://arxiv.org/abs/2612.09198}{arXiv:2612.09198} (2026).

\bibitem{AJ2022} N. Afkhami-Jeddi, \emm{Conformal Bootstrap Deformations}, JHEP 09 (2022) 225, \href{https://arxiv.org/abs/2111.01799}{arXiv:2111.01799}.

\bibitem{CHHLRW2024} L.-Y. Chiang, T.-C. Huang, Y.-t. Huang, W. Li, L. Rodina and H.-C. Weng, \emm{The Geometry of the Modular Bootstrap}, JHEP 02 (2024) 209, \href{https://arxiv.org/abs/2308.11692}{arXiv:2308.11692}.

\bibitem{GKNS2026} K. Ghosh, S. Kumar, V. Niarchos and A. Stergiou, \emm{Neural Spectral Bias and Conformal Correlators II: Modular and Annulus Bootstrap}, \href{https://arxiv.org/abs/2607.24913}{arXiv:2607.24913} (2026).

\bibitem{CGMP} S. Collier, Y. Gobeil, H. Maxfield and E. Perlmutter, \emm{Quantum Regge trajectories and the Virasoro analytic bootstrap}, JHEP 05 (2019) 212, \href{https://arxiv.org/abs/1811.05710}{arXiv:1811.05710}.


\bibitem{SY1993} S. Sachdev and J. Ye, \emm{Gapless Spin-Fluid Ground State in a Random Quantum Heisenberg Magnet}, Phys. Rev. Lett. 70 (1993) 3339, \href{https://arxiv.org/abs/cond-mat/9212030}{arXiv:cond-mat/9212030}.

\bibitem{MS2016} J. Maldacena and D. Stanford, \emm{Remarks on the Sachdev-Ye-Kitaev model}, Phys. Rev. D 94 (2016) 106002, \href{https://arxiv.org/abs/1604.07818}{arXiv:1604.07818}.

\bibitem{MSY2016} J. Maldacena, D. Stanford and Z. Yang, \emm{Conformal symmetry and its breaking in two dimensional Nearly Anti-de-Sitter space}, PTEP 2016 (2016) 12C104, \href{https://arxiv.org/abs/1606.01857}{arXiv:1606.01857}.

\bibitem{SW2017} D. Stanford and E. Witten, \emm{Fermionic Localization of the Schwarzian Theory}, JHEP 10 (2017) 008, \href{https://arxiv.org/abs/1703.04612}{arXiv:1703.04612}.

\bibitem{SSS2019} P. Saad, S. H. Shenker and D. Stanford, \emm{JT gravity as a matrix integral}, \href{https://arxiv.org/abs/1903.11115}{arXiv:1903.11115} (2019).

\bibitem{SW2019} D. Stanford and E. Witten, \emm{JT Gravity and the Ensembles of Random Matrix Theory}, Adv. Theor. Math. Phys. 24 (2020) 1475--1680, \href{https://arxiv.org/abs/1907.03363}{arXiv:1907.03363}.

\bibitem{MZ2026} D. Maz\'a\v{c} and Zheng, \emm{1d bootstrap is all you need}, \href{https://arxiv.org/abs/2612.41365v2}{arXiv:2612.41365v2} (2026).

\bibitem{Zheng2026} Zheng, \emm{Reconstructing 2D CFT Spectra with the Iterative Modular Bootstrap}, \href{https://arxiv.org/abs/2612.45162}{arXiv:2612.45162} (2026).

\bibitem{FRvR2026} Ferragatta, Russo and van Rees, \emm{Searching for non-rational Virasoro CFTs with the modular bootstrap}, \href{https://arxiv.org/abs/2612.22731}{arXiv:2612.22731} (2026).

\bibitem{BLLT2026} Benjamin, Langhoff, Li and Thaler, \emm{Constraining the spectral gap of 2d CFTs just above $c=1$}, \href{https://arxiv.org/abs/2611.07011}{arXiv:2611.07011} (2026).

\bibitem{Perlmutter2026} Perlmutter, \emm{The Spectral Edge at Large Central Charge and Black Hole Statistics}, \href{https://arxiv.org/abs/2610.31413}{arXiv:2610.31413} (2026).

\bibitem{BCM2026} Buisine, Casini and Martinek, \emm{Finding CFTs from spatial positivity of partition functions}, \href{https://arxiv.org/abs/2610.30234}{arXiv:2610.30234} (2026).

\bibitem{TY2026} Tabor and Yan, \emm{Cusp regularization with spin structures and gravitational anomalies}, \href{https://arxiv.org/abs/2610.36028}{arXiv:2610.36028} (2026).

\bibitem{KPV2026} Kousvos, Piazza and Vichi, \emm{The Virasoro Bootstrap: from the desert to coupled Potts}, \href{https://arxiv.org/abs/2611.03565}{arXiv:2611.03565} (2026).

\bibitem{Nakayama2026} Nakayama, \emm{What crossing symmetry forbids just above $c=1$}, \href{https://arxiv.org/abs/2611.03217}{arXiv:2611.03217} (2026).

\bibitem{Mazac2026} D. Maz\'a\v{c}, \emm{Conformal field theory from automorphic forms on a quantum group}, \href{https://arxiv.org/abs/2611.06907}{arXiv:2611.06907} (2026).

\bibitem{JT2026} Ji and Tian, \emm{CFTs with Large Virasoro Primary Gaps}, \href{https://arxiv.org/abs/2611.23231}{arXiv:2611.23231} (2026).

\bibitem{Dey2026} Dey, \emm{Discrete Symmetry Resolved Spectral Universality at Large Spin}, \href{https://arxiv.org/abs/2612.04290}{arXiv:2612.04290} (2026).

\end{thebibliography}
\end{document}